\documentclass[a4paper,11pt]{article}
\usepackage[normalem]{ulem}
\usepackage{jheppub} 
\usepackage{graphicx,array}
\usepackage[dvipsnames]{xcolor}
\usepackage{amstext}
\usepackage{amssymb}
\usepackage{slashed}
\usepackage{cancel}
\usepackage{subcaption}
\usepackage{booktabs}
\usepackage[skins,theorems]{tcolorbox}
\usepackage{tikz}
\usepackage{tikz-3dplot}
\usepackage{multirow}
\usetikzlibrary{calc}
\usetikzlibrary{decorations} %
\usepackage[UKenglish]{babel}
\usepackage[toc,page]{appendix}
\usepackage{amsmath}
\usepackage{amssymb}
\usepackage{graphicx}
\usepackage{caption}
\usepackage[vcentermath]{youngtab}
\usepackage{slashed}
\usepackage{color}
\usepackage{stackrel}
\usepackage{tikz-cd} 
\usepackage{cancel, makecell, multirow}

\usetikzlibrary{shapes,matrix}

\title{Jet Charge Classifiers}
\author[a,b]{Katherine Fraser}
\author[c]{, Rabia Husain}
\author[c]{, Noah McNeal}
\author[c]{, and Rashmish K.~Mishra}

\affiliation[a]{Leinweber Institute for Theoretical Physics and Miller Institute, University of California, \\ Berkeley, CA 94720}
\affiliation[b]{Theoretical Physics Group, Lawrence Berkeley National Laboratory, Berkeley, CA 94720}
\affiliation[c]{Jefferson Physical Laboratory, Harvard University, Cambridge, MA 02138, USA}

\abstract{There has been tremendous progress on jet classification in the last decade. However, classifying samples which are very similar, such as up vs. down-quark initiated jets or $W^+$ vs. $W^-$ initiated jets, remains difficult using existing techniques. Previous work has shown that machine learning improves upon older observable-based methods featuring $p_T$-weighted jet charge, despite retaining sensitivity to input parameterization. In this work, we show that Lorentz-equivariant networks and transformers improve upon earlier methods in both classification performance and robustness to input parameterization, with comparable performance between the two architecture classes, and these improvements require access to per-particle charge-correlated information. We observe these gains both before and after DELPHES detector simulation. }
 
\begin{document}

\maketitle
\flushbottom

\section{Introduction}
\label{Sec: Intro}

While machine learning (ML) has been used in particle physics for decades, advances since the mid-2010s have made ML indispensable to modern analyses \cite{hepmllivingreview}. One of the first problems in high-energy physics to be revolutionized by modern ML was jet tagging. Jet tagging is a challenging inverse problem -- the quark or gluon which initiated a jet must be determined from detector output after hadronization, amid complications such as initial- and final-state radiation, detector effects, and pileup. Prior to the widespread adoption of modern ML methods, state-of-the-art jet taggers at the Large Hadron Collider (LHC) relied on combinations of hand-crafted physics motivated substructure observables (see \cite{Shelton:2013an, Marzani:2019hun, Salam:2010nqg} for reviews). Many different types of observables were needed to characterize the various properties of jets. For example, observables such as jet broadening \cite{Rakow:1981qn, Catani:1992jc}, angularities \cite{Berger:2004xf, Berger:2003iw}, event isotropy \cite{Cesarotti:2020hwb}, thrust \cite{Farhi:1977sg}, and girth \cite{Giele:1997hd} were used to characterize angular distributions; jet pull \cite{Gallicchio:2010sw} and dipolarity \cite{Hook:2011cq} were used to understand color flow; and planar flow \cite{Almeida:2008yp}, N-subjettiness \cite{Thaler:2010tr,Thaler:2011gf}, and energy correlation functions \cite{Larkoski:2013eya} were used to study jet shapes from boosted decays. Designing an effective tagger from these observables required astute physicists to pick task-dependent combinations of them.

Within the last decade, modern ML methods have replaced taggers constructed out of handcrafted observables. ML methods substantially outperform older methods due to their ability to exploit minute differences between jet constituents. Many different types of networks have been explored, each utilizing a specialized input representation. Early ML based taggers obtained substantial gains by deploying architectures already developed for other problems. For example, convolutional neural networks (CNNs) used jet images \cite{Pumplin:1991kc, Cogan:2014oua, deOliveira:2015xxd, Almeida:2015jua, Baldi:2016fql, ATLAS:2017dfg, Komiske:2016rsd, Fraser:2018ieu} as inputs to perform quark-gluon discrimination and top tagging, and recurrent neural networks (RNNs) \cite{Fraser:2018ieu, Guest:2016iqz, ATLAS:2017gpy} used list-based inputs for flavor tagging. Considerable improvement in tagging following these early examples has relied on both more sophisticated ML techniques and better adaptation of existing techniques to particle physics. Among these advances are the deployment of more advanced architectures \cite{Komiske:2018cqr, Henrion:2017dlps, Bogatskiy:2023fug, Mikuni:2020wpr, Mastrapasqua:2026lmz, Breso-Pla:2026tlz, Petitjean:2025zjf, Islam:2025kjf, Hammad:2024cae, Qureshi:2026gwb, Gouskos:2026ydu, Subba:2026opu, Gambhir:2024dtf, Sahu:2024sts, Ma:2022bvt, Semlani:2023kzf, Shen:2023ofd, Konar:2023ptv, Choi:2023slq, Lange:2023gbe, Khot:2022aky, Batson:2023ohn, Zhang:2024bld, ATLAS:2024rua, Kats:2024eaq, Geuskens:2024tfo, Ntounis:2025itg, Li:2025hbv, Bardhan:2025pmn, Li:2025tsy, Pang:2025lbs, Patel:2026zbq, Vicenik:2026biy,  Pierini:2026smp, Napolitano:2026otw,  Budhraja:2026ubv, Hart:2026dvw, Huang:2026znd, Kumari:2026uly, Jobilal:2026iue, GhasemiBostanabad:2026uxi, Rakib:2026ero, Seeba:2026jyf, Suehara:2026evt, Mikuni:2021pou, Castillo:2026vdc,VasquezPlaza:2026vjg,  Toffolin:2026zyd, CMS:2026uph, Wang:2025dky, ATLAS:2025ycg, Rai:2025cog, Fuks:2025qgh, Zheng:2026juf, CMS:2025dzl, Esmail:2025kii, Jahin:2025plg, Wang:2026lqb, Usman:2024hxz, Blekman:2024wyf, Legge:2025cnm, Rai:2026uzm, Guo_2021, He:2023cfc, ATLAS:2023nwp, Qiu:2022xvr, Ngairangbam:2023cps, Hammad:2023sbd, Wang:2024rup, Kato:2026txd, Cheng:2026ynh,  Li:2026zwl, Bhattacharyya:2026cbu, Bhardwaj:2026nas, Coccaro:2026sqp, Baruah:2026rtx, Laatu:2026quw, Caron:2026sbp, Bhattacharya:2026otu, Qu:2022mxj,  Wu:2024thh, Abasov:2025dak, Spinner:2024hjm,  Hao:2026qbz, Brehmer:2024yqw, Hermansen:2026xlq,Favaro:2026amj,  Gong:2022lye, Favaro:2025pgz, Spinner:2025prg, GarciaSatorras:2021sfe, Agarwal:2026uqw, Murnane:2023kfm, Shimmin:2021pkm, Li:2022xfc, Hao:2022zns, Shimmin:2023cfw, Batatia:2023atr, Dolan:2020qkr, Bogatskiy:2020tje, Forestano:2023lnb, Dong:2023oqb, Chatterjee:2024pbp, Bhardwaj:2024djv, Li:2024qva, Cruz:2024grk, Ngairangbam:2024cxc, Bahl:2024meb, Maitre:2024hzp, Li:2024qfq, Nabat:2024nce, Petitjean:2025tgk, Bogorad:2026oxa, Bahl:2026kig, Bogatskiy:2023nnw, Bogatskiy:2022czk, Qu:2019gqs, Dreyer:2020brq, Sahu:2025uop}, such as transformers~\cite{Seeba:2026jyf, Suehara:2026evt, Mikuni:2021pou, Castillo:2026vdc, VasquezPlaza:2026vjg, Toffolin:2026zyd, CMS:2026uph, Wang:2025dky, ATLAS:2025ycg, Rai:2025cog, Fuks:2025qgh, Zheng:2026juf, CMS:2025dzl, Esmail:2025kii, Jahin:2025plg, Wang:2026lqb, Usman:2024hxz, Blekman:2024wyf, Legge:2025cnm, Rai:2026uzm, Guo_2021, He:2023cfc, ATLAS:2023nwp, Qiu:2022xvr, Ngairangbam:2023cps, Hammad:2023sbd, Wang:2024rup, Kato:2026txd, Cheng:2026ynh, Li:2026zwl, Bhattacharyya:2026cbu, Bhardwaj:2026nas, Coccaro:2026sqp, Baruah:2026rtx, Laatu:2026quw, Caron:2026sbp, Bhattacharya:2026otu, Qu:2022mxj, Wu:2024thh, Abasov:2025dak, Spinner:2024hjm} or symmetry equivariance preserving designs~\cite{Spinner:2024hjm, Hao:2026qbz, Brehmer:2024yqw, Hermansen:2026xlq, Favaro:2026amj, Gong:2022lye, Favaro:2025pgz, Spinner:2025prg, GarciaSatorras:2021sfe, Agarwal:2026uqw, Murnane:2023kfm, Shimmin:2021pkm, Li:2022xfc, Hao:2022zns, Shimmin:2023cfw, Batatia:2023atr, Dolan:2020qkr, Bogatskiy:2020tje, Forestano:2023lnb, Dong:2023oqb, Chatterjee:2024pbp, Bhardwaj:2024djv, Li:2024qva, Cruz:2024grk, Ngairangbam:2024cxc, Bahl:2024meb, Maitre:2024hzp, Li:2024qfq, Nabat:2024nce, Petitjean:2025tgk, Bogorad:2026oxa, Bahl:2026kig, Bogatskiy:2023nnw}; improved input representations \cite{Qu:2019gqs, Dreyer:2020brq, Sahu:2025uop, Dreyer:2018nbf, Zaheer:2017wmg, Wang:2018nkf, Chen:2021gapointnet, Dreyer:2021hhr, Munoz:2022gjq, Das:2022cjl, Huang:2023ssr, Athanasakos:2023fhq, Mondal:2023law, Diaz:2023otq, Birk:2023efj, Gaertner:2023tzv, Furuichi:2023vdx, Larkoski:2024hfe, Bhattacharyya:2025kvl, Furuichi:2025sib, Sanz:2025sld, Araz:2025oax, Bahl:2026lsa, Kakati:2026tca, Cai:2026gza, Genovese:2026khg, Rai:2026cga, Fuks:2026onk}, such as particle clouds and graphs; and enhanced training methods \cite{Bhattacharya:2026otu, Qu:2022mxj, Wu:2024thh, Abasov:2025dak, Spinner:2024hjm, Hao:2026qbz, Brehmer:2024yqw, Dreyer:2022yom, Tsoi:2026rnt, Li:2026azw, Bhimji:2025isp, Birk:2025fbs, Chen:2025nei, Schott:2026czu, Mikuni:2025tar, Vigl:2024lat, Li:2024htp, Mikuni:2024qsr, Butter:2022xyj, Dillon:2021gag, Witkowski:2023xmx, Dolan:2023abg, Odagiu:2024bkp, Matos:2024ggs, Rothen:2024vro, Katel:2024ygn, Khot:2025kqg, Bardhan:2025icr, Mokhtar:2025zqs, Rieck:2025xnh, Klein:2025lbj, Tani:2025osu, Benevedes:2025nzr, Zhang:2025wqc, Letellier:2026wha, Elsharkawy:2026mev, Gao:2026sgn, Cheng:2026iiu, Uslu:2026nln, Huang:2026jlv, Stamenkovic:2026lvv, Benyas:2026ngp, Athanasakos:2026cap, Vigl:2026bah, Agarwal:2026lnb, Rankin:2026ixj, Ramos:2026jmi, ATLAS:2026gtb, delaFuente:2026thj}, such as self-supervision, pretraining and fine-tuning.

While jet tagging overall has seen tremendous progress, some classification problems have seen more progress than others. In particular, motivated both by experimental necessity and by public challenges and datasets, substantial progress has been made on top tagging \cite{Kasieczka:2019dbj, e5bfb5f0f6d442189ba00ced3e7aec23}, quark vs gluon tagging \cite{Komiske:2018cqr, QGtagging}, and multiclass tagging \cite{Qu:2022mxj, JetClasstagging}. 
Despite these advances, classification tasks involving highly similar or strongly overlapping classes remain difficult and are topics of active research \cite{Jobilal:2026iue,GhasemiBostanabad:2026uxi,Rakib:2026ero,Seeba:2026jyf,Suehara:2026evt, Bhattacharya:2026otu, delaFuente:2026thj,Liao:2026edf,CMS-DP-2024-044}. These cases are compelling from both a physics perspective and a broader machine learning perspective. Physically, many sets of interesting classification tasks fall into this category -- for example, separating events amid substantial pile-up or distinguishing pure background samples from samples with a small signal admixture. More generally, this class of physics problem offers a compelling extension to the literature on class overlap. In computer science, most curated datasets are inherently separable, with class overlap primarily due to data quality or model capacity. In contrast, in physical datasets  sizable overlap is intrinsic to the probabilistic nature of particle production and decay, rendering class overlap irreducible.

In this paper, we focus on a particular class of examples with significant class overlap: jets which are kinematically nearly identical, differing primarily by their charge. We consider two representative cases, the first involving up vs down-quark initiated jets, which have very similar kinematics due to their comparable light masses, and the second involving electroweak boson initiated jets, where $W^{+}$ and $W^{-}$ are kinematically identical and differ only by their charge. These systems are of interest both as challenging classification problems and for their potential applications to Standard Model measurements and searches for new physics. For example, they could be useful for measuring the forward backward asymmetry in $Z \rightarrow q \bar{q}$ decay, the coupling of the $Z$ boson or a new $Z'$ boson to $u\bar{u}$ and $d\bar{d}$ separately, or for detecting BSM scenarios where a new particle has flavor-dependent couplings to light quarks.\enlargethispage{\baselineskip}{\interfootnotelinepenalty=10000\relax
\footnote{For example, a recent study of QCD axions~\cite{Murayama:2026ioh} considers a UV completion in which fermions can be pair produced at the LHC and decay preferentially to final states containing an up quark.}}

The first method developed for separating events which differ predominantly by charge was the observable $p_T$-weighted jet charge~\cite{Field:1977fa, Krohn:2012fg, Waalewijn:2012sv}
\begin{align}
    \mathcal{Q}_{\kappa} 
    =\sum_{i \in \rm{jet}}q_i\left(p^i_T/p_T^\text{jet}\right)^{\kappa} \equiv \sum_{i \in \rm{jet}}\mathcal{Q}^i_{\kappa}.
\label{eq:jc}
\end{align}
Here, $p_T^\text{jet}$ is the total transverse momentum of the jet, $q_i$, $p_T^i$, and $\mathcal{Q}_\kappa^i$ are the electric charge, transverse momentum and per-particle jet charge, respectively, of the $i^\text{th}$ constituent of the jet, and $\kappa$ is a positive tunable parameter. As shown in ref.~\cite{Krohn:2012fg}, when $p_T$-weighted jet charge is computed for a given jet, the location of the peak of the distribution depends on both the electric charge of the particle which initiated the jet and $\kappa$. Tuning the value of $\kappa$ affects the separation between the jet charge distributions initiated by different particles, thereby making $\kappa$ an effective handle for controlling tagging efficiencies. Qualitatively, the value of $\kappa$ determines the sensitivity to soft radiation, with low $\kappa$ enhancing the relative contributions from soft particles and higher $\kappa$ enhancing the relative contributions from harder ones. In the case of $\kappa=0$, $\mathcal{Q}_\kappa$ reduces to the sum of the charges of the jet constituents. $\mathcal{Q}_\kappa$ has been measured at experiments including CMS and ATLAS \cite{ATLAS-CONF-2013-086, Nachman:2014qma, ATLAS:2015rlw, CMS-PAS-SMP-15-003, CMS:2017yer, Tokar:2017syr}.

Subsequently, the observable $\mathcal{Q}_\kappa$ was incorporated into ML approaches to improve classification~\cite{Fraser:2018ieu, Chen:2019uar}. First ref.~\cite{Fraser:2018ieu} incorporated jet charge as an input to a variety of networks---including CNNs, RNNs, and Recursive NNs---in order to classify up-vs-down quark initiated jets. The resulting ML-based classifiers outperformed both direct use of the $\mathcal{Q}_\kappa$ distribution and a BDT combining $\mathcal{Q}_\kappa$ evaluated at different $\kappa$ values, although the performance depended on the chosen input parameterization (for example, the value of $\kappa$ used to define the per-pixel jet charge input for the CNN). Ref.~\cite{Chen:2019uar} later extended this approach to $W^{\pm}$-vs-$Z$ classification using several CNN architectures with jet charge inputs, again finding improved performance relative to cut-based taggers and BDTs, with results that also depended on the input parameterization. More recent work has further explored the role of charge information in light-quark jet discrimination, finding dependence of graph convolutional network performance on input parameterization and investigating simplified transformer models and quantum neural networks~\cite{Jobilal:2026iue,GhasemiBostanabad:2026uxi}.

In this work, we systematically investigate the performance and input dependence of equivariant and transformer architectures for up-vs-down quark and vector boson classification (\(W^+\) vs.~\(W^-\) and \(W^+\) vs.~\(Z\)), comparing them with earlier CNN- and RNN-based approaches. Our goals are both to understand the performance gains from more modern taggers as well as to understand whether modern taggers still retain the input parameterization dependence of older ones. We study a range of input representations which encode charge information, considering ParT \cite{Qu:2022mxj} and MIParT \cite{Wu:2024thh} as examples of transformer networks, and LorentzNet \cite{Gong:2022lye} and PELICAN \cite{Bogatskiy:2023nnw, Bogatskiy:2022czk} as examples of equivariant ones. While many other high-performing classifiers have been developed, we restrict our study to these choices for concreteness, selecting two representative architectures from each class to balance breadth with scope.

We test several ways of incorporating observables used for charge discrimination into the four networks, both as per-particle inputs and as per-jet quantities. The additional per-particle inputs include an encoding of particle identification code (PID), particle charge $q_i$ (where not already present), and per-particle jet charge $\mathcal{Q}_\kappa^i$ (see
Eq.~\eqref{eq:jc}). The per-jet observables we incorporate are $p_T$-weighted jet charge $\mathcal{Q}_{\kappa}$, distance-dependent jet charge $\mathcal{Q}_{\kappa, \lambda}$ (see Eq.~\eqref{eqn:ddjc}), multiplicity of the jet $\mathcal{N}$, and the observable $\mathcal{O}_\kappa$, which is defined as a specific combination of $\mathcal{Q}_\kappa$ and $\mathcal{N}$ (see Eq.~\eqref{eqn:ok}).  While some of these networks have incorporated some charge-correlated scalars in certain cases, we perform the first comprehensive study on the impact of including them as inputs to modern networks. We also assess the robustness of our conclusions to variations in dataset and network parameters, including detector effects through fast detector simulation via DELPHES, jet constituent $p_T$ cuts, jet $p_T$, and various hyperparameters. 

Another motivation for this comparison is to understand more about the advantages and disadvantages of equivariant architectures. It has been hypothesized that because equivariant architectures are constrained in a similar way to the datasets they are trained on, their inductive bias may allow them to achieve the same performance as other architectures with less training data. However, detector acceptance and reconstruction depend on the laboratory frame, raising the question of whether exact Lorentz equivariance is always an appropriate inductive bias for learning from collider data. This has motivated several studies on the advantages and disadvantages of equivariant networks \cite{Hermansen:2026xlq,Favaro:2026amj}. Our study adds to this literature by testing whether inputs which break the exact symmetries preserved by network operations can encode additional information beyond the capabilities of a perfectly equivariant network. We probe this possibility by varying how charge information enters the networks. Particle identity and electric charge are Lorentz scalars, whereas the jet-charge inputs \(\mathcal{Q}_{\kappa}\), \(\mathcal{Q}_{\kappa}^i\), and \(\mathcal{Q}_{\kappa,\lambda}\) combine charge with constituent kinematics defined relative to the beam. Supplying these observables as scalars therefore breaks the full Lorentz symmetry, but does so in a controlled and physically motivated way, preserving invariance under longitudinal boosts which vary according to the momentum fractions carried by the incoming partons. We can therefore test whether charge information improves discrimination without requiring the network to learn the same charge pattern separately at every rapidity.

This paper is organized as follows. In Section~\ref{Sec: Obs+Arch}, we start by reviewing the observables and architectures considered in this work. Next, we briefly summarize event generation in Section~\ref{Sec: EventGen}. Our results are presented for up-vs-down quark classification in Section~\ref{sec:ud} and for $W^{\pm}$-vs-$Z$ classification in Section~\ref{sec:wz}. Finally, we conclude in Sec~\ref{sec:conclusion}. Additional studies of $\kappa$ independence and $p_T$ cut dependence are presented in Appendices~\ref{app:kappa_dep} and~\ref{app:pT_dep}, respectively.

\section{Observables and Architectures}
\label{Sec: Obs+Arch}

We begin by briefly describing the observables and network architectures used in this work. We focus on four modern classifiers: LorentzNet \cite{Gong:2022lye}, PELICAN \cite{Bogatskiy:2023nnw, Bogatskiy:2022czk}, ParT \cite{Qu:2022mxj}, and MIParT \cite{Wu:2024thh}. These networks have been benchmarked on top tagging, quark vs gluon tagging, and in some cases also on multi-class tagging, but have not been fully utilized for charge-based classification. LorentzNet and PELICAN are permutation-equivariant graph neural networks that are Lorentz-equivariant and Lorentz-invariant, respectively, whereas ParT and MIParT are transformer architectures. These two classes of architectures offer distinct advantages. Lorentz equivariant networks can be easier to interpret or train with smaller datasets, while transformers encode interactions between particles extremely efficiently through pairwise attention. Given the breadth of available classifiers, we limited this study to a benchmark set of two of each type of classifier, but it would also be interesting to examine other networks in follow-up studies. We vary the inputs to each network to investigate how it uses charge information in classification tasks where charge is a key discriminant.

We also define several benchmarks for comparison, including taggers based on the observables $p_T$ weighted jet charge $\mathcal{Q}_\kappa$, distance-dependent jet charge $\mathcal{Q}_{\kappa, \lambda}$, jet multiplicity $\mathcal{N}$, the composite observable $\mathcal{O}_{\kappa}$ built from $\mathcal{Q}_\kappa$ and multiplicity following ref.~\cite{Kang:2023ptt}, as well as older CNN and RNN based architectures studied in \cite{Fraser:2018ieu,Chen:2019uar}. 
Specifically, we use the best performing convolutional neural network (CNN) and recurrent neural network (RNN) architectures from ref.~\cite{Fraser:2018ieu} as benchmarks for $u$-vs-$d$ classification, and the CNN and CNN$^2$ from ref.~\cite{Chen:2019uar} for $W^+$-vs-$W^-$ and $W^+$-vs-$Z$ classification.

\subsection{Observables \label{sec:observables}}
As our first baseline, we consider observables which have been engineered by hand to separate jets which differ primarily by their charge. Our first example is $p_T$-weighted jet charge $\mathcal{Q}_{\kappa}$, as defined in eq.~\eqref{eq:jc} and repeated here for completeness,
\begin{align*}
    \mathcal{Q}_{\kappa} 
    =\sum_{i \in \rm{jet}}q_i\left(p^i_T/p_T^\text{jet}\right)^{\kappa} \equiv \sum_{i \in \text{jet} } \mathcal{Q}_\kappa^i \:.
\end{align*}
Here, $p_T^\text{jet}$ is the total transverse momentum of the jet relative to the beam axis, $q_i$ is the electric charge of the $i^\text{th}$ constituent of the jet which has transverse momentum $p_T^i$ relative to the beam axis, and $\kappa$ is a tunable parameter. 
As shown in \cite{Krohn:2012fg}, when this observable is computed for a given jet, the location of the peak of the distribution depends on both the electric charge of the particle which initiated the jet and the tunable parameter $\kappa$. Tuning $\kappa$ changes the importance of soft radiation, with $\kappa = 0$ reducing to a simple sum of the constituent charges.

The next observable we consider is similar to $p_T$-weighted jet charge, but also includes distance information within the jet. Specifically, we consider the observable
\begin{equation}
    \mathcal{Q}_{\kappa, \lambda} = \sum_{i \in \text{jet}} q_i \left(p^i_T/p_T^\text{jet}\right)^{\kappa} (\Delta R_i)^\lambda
    \label{eqn:ddjc}
\end{equation}
 where $\Delta R_i$ is the Cambridge-Aachen distance between the jet constituent and the jet axis and $\lambda$ is a second tunable parameter. This observable was first defined in ref.~\cite{Fraser:2018ieu}, where it was found to contain additional information relevant for up-vs-down quark jet classification compared to $p_T$-weighted jet charge alone. We will refer to this observable as distance-dependent jet charge.

The third observable which we consider is $\mathcal{O}_{\kappa}$, which utilizes a combination of $p_T$-weighted jet charge $\mathcal{Q}_{\kappa}$ and the multiplicity $\mathcal{N}$ of a jet~\cite{Kang:2023ptt}, and takes the form
\begin{equation}
    \mathcal{O}_{\kappa} = \frac{3}{2} \mathcal{N}^{\left(-1+\kappa\right)} \mathcal{Q}_{\kappa}  - \frac{\mathcal{N}^{-1}}{4}.
    \label{eqn:ok}
\end{equation} 
The authors of ref.~\cite{Kang:2023ptt} claim that this observable is optimal for binary discrimination under the assumptions that particles in jets are produced through identical, independent processes, $\mathcal{N}$ is large, the only particles in jets are pions, and the SU(2) isospin symmetry of pions is exact. Because these assumptions are not satisfied in practice, the observable is not truly optimal, though it remains a useful benchmark.

In addition to using each of these observables as an independent benchmark for classification, we also consider Histogram-based Gradient Boosting Classification Trees (HGBs) and dense neural networks (DNNs) which combine several of them. Boosted decision trees combine many sets of simple decision rules, such as whether a jet’s $\mathcal{Q}_\kappa$ exceeds a particular value. The trees are trained one after another, with each new tree helping to correct mistakes in the combined predictions of the earlier trees. We use scikit-learn’s histogram-based gradient boosting classifier, which speeds up training by binning the values of each input before evaluating possible splits. We train each ensemble for 10 boosting iterations with a learning rate of 0.1, a minimum of 500 training jets per leaf, and early stopping disabled. We repeat the training with six random seeds, each defining a stratified 90/10 train–test split. For the dense network we use the fully connected implementation from~\cite{Fraser:2018ieu}.

\subsection{Convolutional and Recurrent Networks}
\label{sec:old_arch}
The first networks we consider are older architectures, included to facilitate comparison with existing work. Specifically, we consider CNNs and RNNs. CNNs apply shared filters across image based input, enabling efficient feature extraction at different scales. RNNs apply a shared set of weights to a sequence of vectors, effectively allowing variable sized input. We will consider three different CNNs and one RNN from Refs.~\cite{Fraser:2018ieu,Chen:2019uar} as benchmarks for our analyses in this paper.

For $u$-vs-$d$ classification, we use the RNN and 2-channel CNN from ref.~\cite{Fraser:2018ieu}, along with their training parameters, as they were the top-performing architectures for 100 GeV and 1000 GeV $p_T$ jets, respectively. The initial input to the RNN is a sequence of vectors with each vector corresponding to a jet constituent. The jet constituents are sorted by decreasing $p_T$, and each is characterized by the input features $(\eta, \phi, p_T, q, d)$, where $d$ is the distance to the jet axis using Cambridge-Aachen distance. The inputs are zero padded and all particles are kept for each event. The RNN comprises 11 GRU layers followed by a 64-node dense layer and a 2-node output layer. The first GRU contains 100 nodes, and each subsequent layer decreases by 10 nodes, with the final GRU layer containing 5 nodes. The network was trained using the Adam optimizer with initial step size of 0.0005 for up to 100 epochs using an early stopping patience of 10, a batch size of 6000, and categorical cross entropy loss. 

The CNN used for $u$-vs-$d$ classification has 2 input channels, with one channel containing $p_T$ per pixel, and the other containing $\kappa = 0.15$ $p_T$-weighted jet charge per pixel. The input images are 33 $\times$ 33 pixel images in $\Delta\eta\times\Delta\phi$ constructed following \cite{Komiske:2016rsd}. Specifically, the images are centered, and the $p_T$ channel is normalized, zero-centered, and divided by its standard deviation. The data is also augmented with reflections and translations by one pixel in each direction.
The architecture consists of three convolutional layers, each followed by max pooling and dropout, then a 64-neuron dense layer, an additional dropout layer, and a final dense layer with 2 output neurons. Convolutional layers use ELU activation, and all dense layers use ReLU activations, except for the final layer, which employs a softmax activation. The first convolutional layer uses an $8 \times 8$ filter and dropout of 0.18, while the other two use $4 \times 4$ filters and dropout of 0.35. The first dense layer also uses dropout of 0.35. This CNN was trained using the Adam optimizer for 35 epochs with an early stopping patience of 5 epochs, a batch size of 512, and categorical cross entropy loss.

For $W^+$-vs-$W^-$ and $W^+$-vs-$Z$ classification, we choose benchmark architectures (and training parameters) from \cite{Chen:2019uar}: a 2-channel CNN, and a composite of two single channel CNNs of asymmetrical depth, referred to as CNN$^2$. Like the $u$-vs-$d$ case, both models use $p_T$ per pixel and $\kappa = 0.15$ $p_T$-weighted jet charge per pixel as inputs. In this case, however, the input images are $75 \times 75$ pixels and preprocessing follows ref.~\cite{Macaluso:2018tck}, which includes only centralization, rotations, and reflections. Batch normalization is applied instead of normalizing input pixels. The 2-channel CNN consists of three sets of convolutional blocks, each including a maxpooling layer, followed by three fully connected dense layers after. The first and third convolutional filters are $6 \times 6$, while the second convolutional filter is $4 \times 4$. Dropout of $0.5$ is used after the last convolutional block and after the first two dense layers. All layers use ReLU activation except for the final layer, which uses a softmax. The CNN$^2$ architecture is designed to reduce overfitting by enabling CNNs of different depths to learn channel-specific features. It consists of two single-channel CNNs with asymmetric depths that are concatenated immediately before the final output layer. The $p_T$ branch includes six convolutional layers with $3\times3$ filters, two with $5\times5$ filters, and three dense layers of $256$ nodes each; max-pooling follows the second, third, and fourth convolutional layers. The jet charge branch includes two convolutional layers with $3\times3$ filters, two with $4\times4$ filters, one with a $6\times6$ filter, and a single dense layer with $256$ nodes, with max-pooling applied after the second, fourth, and fifth convolutional layers. Dropout layers with dropout of $0.5$ are used after the final convolutional layer and after each dense layer. Both models are trained using the Adam optimizer for up to 200 epochs with an early stopping patience of 12 epochs, batch size of $512$, label smoothing of 0.05 and categorical cross entropy loss. They are trained using an initial learning rate of $10^{-4}$; the CNN uses L2 regularization of $0.005$ while the CNN$^2$ uses L2 regularization of $0.001$.

\subsection{LorentzNet}
\label{sec:LN}
Next we describe LorentzNet \cite{Gong:2022lye}, a more modern architecture which we apply to both $u$-vs-$d$ and $W^{\pm}$-vs-$Z$ jet classification. LorentzNet is a Lorentz equivariant graph neural network (GNN), which builds Lorentz symmetry directly into its architecture. This design is motivated by the idea that enforcing known symmetries of the data restricts the space of functions the network can learn, providing an inductive bias that may improve classification performance, particularly when training data are limited. While LorentzNet is not the first network to utilize this philosophy,  
its message-passing scheme is more computationally tractable than previous implementations, though it remains more computationally expensive than standard transformer architectures.

LorentzNet is constructed from a series of Lorentz Group Equivariant Blocks (LGEBs), which are custom message passing layers. Each block takes a fully connected graph with scalar node and vector node features as input, and outputs a different graph with updated scalar and vector features. The input to the first layer is $G^{(0)}$, which consists of vertex features $f_0 = x_0 \oplus h_0$ (with $x_0$ the 4-momentum of a particle in the jet and $h_0$ a linear embedding of a corresponding set of scalar attributes for that particle), and edges $e_{ij}$, which represent the shared information between particles $i$ and $j$ learned through message passing. The message is designed to enforce Lorentz equivariance by depending solely on scalar features and Minkowski inner products of vector features, with the explicit form
\begin{equation}
    m_{ij}^{l} = \phi_e\left(h_i^l,h_j^l,\psi(||x_i^l-x_j^l||^2),\psi(\langle x_i^l,x_j^l\rangle)\right)
\end{equation}
for layer $l$. Here, $||x||$ is the Minkowski norm, $\langle, \rangle$ is the Minkowski inner product, $h_i^0 = f_i$, $\phi_e(\cdot)$ is a neural network, and $\psi(\cdot)$ is a function which normalizes large numbers.  
Through this mechanism, the edges and features of each node $i$ are updated as information propagates through the network.
Specifically, after the $l$-th LGEB, the coordinate embeddings are 
\begin{equation}
   x_i^{l+1} = x_i^{l} + c\sum_{j\in [N]} \phi_x(m_{ij}^l)\cdot x_j^l
\end{equation}
and the scalar features are
\begin{equation}
   h_i^{l+1} = h_i^{l} +  \phi_h(h_i^l,\sum_{j\in [N]}\phi_m(m_{ij}^l) m^l_{ij}).
\end{equation}
In these expressions, $c$ is a hyperparameter; $\phi_h(\cdot)$, $\phi_x(\cdot)$, $\phi_m(\cdot)$ are neural networks, with $\phi_m(m_{ij}^l) \in [0,1]$; and [N] is the set of neighbors which are connected to a given particle by edges.
After $L$ successive LGEBs, the resulting node embedding $h^L$ undergoes a decoding layer which includes average pooling, dropout, and two fully connected layers, followed by a softmax function which returns the binary classification output. 

Motivated by studying particles which differ primarily by electric charge, we focus on  modifying the set of scalars provided to the network. Building on the one-hot PID representation used for quark--gluon tagging in the original LorentzNet study~\cite{Gong:2022lye}, we systematically explore a broader range of scalar inputs and PID encodings. We retain the constituent mass, as in ref.~\cite{Gong:2022lye}, and add new scalars for both individual particles and the jet as a whole. The $p_T$-weighted jet charge $\mathcal{Q}_{\kappa}$ (see Eq.~\eqref{eq:jc}), $\mathcal{O}_{\kappa}$ (see Eq.~\eqref{eqn:ok}), and particle multiplicity $\mathcal{N}$ describe the jet as a whole and are included by assigning their values to every constituent. For each particle, we also include its charge $q_i$, per-particle jet charge $\mathcal{Q}_i^\kappa$ (see Eq.~\eqref{eq:jc}), and, for truth samples only, several embeddings of its particle identity (PID). The PID encodings distinguish 14 classes ($\gamma$, $\pi^\pm$, $K^\pm$, $K_L^0$, $n$, $\bar{n}$, $p$, $\bar{p}$, $e^\pm$, and $\mu^\pm$) using three different embeddings: a one-hot encoding, the numerical PID code used by MadGraph, and an $\mathcal{O}(1)$ scalar encoding that assigns small integer codes to particle species.

The hyperparameters used in this paper follow the defaults from \cite{Gong:2022lye} for top tagging. Most of our results use $L = 6$ LGEB layers each with 72 hidden features per node, a dropout rate of 0.2, and hyperparameter $c=0.005$, though we also tested smaller and larger networks to verify robustness and found similar performance. Training was performed for 35 epochs using the AdamW optimizer, a batch size of 32 per GPU, and weight decay of 0.01. The learning rate was linearly warmed up over five epochs, followed by cosine annealing with warm restarts using \(T_0=4\) and \(T_{\mathrm{mult}}=2\); during the final three epochs it was reduced by a factor \(\gamma=0.5\) per epoch, following that from \cite{Gong:2022lye} except for the use of 5 warm-up epochs.

\subsection{PELICAN} 
Next we consider PELICAN, a permutation equivariant and Lorentz invariant GNN \cite{Bogatskiy:2022czk, Bogatskiy:2023nnw}. Similar to LorentzNet, PELICAN seeks to incorporate Lorentz symmetry into its architecture in order to improve performance and interpretability while reducing complexity. However, the details of PELICAN are different from LorentzNet, particularly through the use of different equivariant blocks and inputs.

The core components of the PELICAN architecture are equivariant blocks \cite{maron2019invariantequivariantgraphnetworks, pmlr-v151-pan22a}. These blocks are a combination of a message passing portion with a node-wise nonlinear map which is the same for all nodes, and an aggregation portion where a sum is performed over tensor indices. Specifically, the message block uses a multilayer perceptron (MLP) with LeakyReLU activation and BatchNorm2D, followed by a dropout layer. The aggregation block transforms an array of rank $r$ into one of rank $s$ by summing over a set of aggregation tensors corresponding to representations of the permutation group. Each aggregation value is then multiplied by $N^\alpha/\bar{N}^\alpha$ with $\alpha \in [0,1]$ a trainable exponent, $N$ the number of particles in the event, and $\bar{N}$ a fixed reference value, and followed by an additional linear layer and a LeakyReLU activation. These blocks are denoted by ${\rm Eq}_{r\rightarrow s}$. $L$ ${\rm Eq}_{2\rightarrow 2}$ blocks, each containing 15 aggregators, form the backbone of PELICAN. An ${\rm Eq}_{1\rightarrow 2}$ block embeds scalar inputs into pairwise features, which are concatenated with the embedded Minkowski inner products before entering this backbone; an ${\rm Eq}_{2\rightarrow 0}$ block then reduces the output of this backbone to permutation-invariant scalars for classification by a final MLP.

Unlike LorentzNet, PELICAN only processes scalars as input, including both Lorentz scalars constructed out of kinematic invariants and non-kinematic scalars. Specifically, these kinematic invariants consist of the complete set of pairwise dot products, $d_{ij}$, computed between all input particles and two auxiliary beam particles. The beam particles are introduced to account for the breaking of Lorentz invariance by the detector geometry. To mitigate the heavy tails of the $d_{ij}$ distributions, each is passed through an embedding layer that applies the transformation $f_{\beta}(x) = ((1+x)^{\beta^2} - 1)/\beta^2$, where $\beta$ is a trainable parameter initialized in $[0.05, 0.5]$, before being supplied to the network. The scalar input features $s_i$---such as PID and charge---are embedded into a two-dimensional array via an $\mathrm{Eq}_{1\rightarrow 2}$ block. In the original quark-gluon classification implementation, the only scalars which are considered are five PID classes (electrons, muons, photons, charged scalars, and neutral scalars). In our implementation, we use the same set of added scalars as for LorentzNet, see Sec.~\ref{sec:LN} for details. As for LorentzNet, the inclusion of these scalar features, some of which depend on $p_T$, introduces charge-sensitive information that is not invariant under the full Lorentz group, providing a useful test of whether the network can extract additional discriminating power from explicitly Lorentz-violating inputs.

Our PELICAN implementation follows the architecture of ref.~\cite{Bogatskiy:2023nnw}, using $L=5$ ${\rm Eq}_{2\rightarrow 2}$ blocks with 25 input and 15 output channels in each messaging layer for $u/d$ classification, and 60 input and 35 output channels for $W^+/W^-$ and $W^+/Z$ classification. In each case, a final single-layer MLP produces two classification weights. To investigate robustness, we also tested larger and smaller networks for $u/d$ classification, finding noticeably worse performance for smaller networks and minimal improvement with slower training for larger ones. For $W^+/W^-$ and $W^+/Z$ classification, smaller networks likewise performed worse, while GPU memory constraints prevented us from testing larger networks. We do not limit the maximum number of constituents in each jet. The network was trained with the AdamW optimizer and a batch size of 200 for 35 epochs with a cross entropy loss and weight decay of 0.005. Following the initial code implementation of PELICAN, the learning rate is increased linearly to $10^{-3}$ over the first four epochs, followed by 28 epochs of cosine annealing with warm restarts, using an initial restart period of eight epochs that doubles after each restart. During the final three epochs, the learning rate is multiplied by $0.5$ after each minibatch.

\subsection{ParT}

The next network we study is ParT, a permutation invariant transformer designed for jet classification \cite{Qu:2022mxj}. Unlike LorentzNet and PELICAN, it is neither Lorentz invariant nor equivariant. ParT is a transformer architecture which is customized to incorporate pairwise particle interaction variables into its attention mechanism, thus achieving higher classification performance.
 
ParT takes in two sets of inputs: particle inputs consisting of an $(N,C)$ array for a jet with $N$ particles and $C$ features per particle, and interaction inputs consisting of a matrix of $C'$ features for every pair of  particles in a jet. The particle inputs are the kinematic input features $\Delta \eta$, $\Delta \phi$, $\log p_T$, $\log E$, $\log (p_T/p_T^\text{jet})$, $\log (E/E^\text{jet})$, $\Delta R$, as well as an additional set of scalars related to charge and PID which were previously described in Sec.~\ref{sec:LN}. Note that we do not consider the trajectory displacement variables because we do not expect them to be important for the samples of interest. The interaction features considered are $\log \Delta$, where $\Delta$ is the distance in the rapidity/$\phi$ plane, $\log k_T = \log[\min(p_{T,a}, p_{T,b})\Delta$], $\log z = \log[\min(p_{T,a}, p_{T,b})/(p_{T,a} + p_{T,b})]$, and $\log m^2$, where m is the invariant mass of the pair. Each of these is then embedded using a NN into ${\bf{x}}^0 \in \mathbb{R}^{N\times d}$ and ${\bf{U}} \in \mathbb{R}^{N\times N \times d'}$, respectively. The embedding of the particle features is provided only to the first particle attention block, while the interaction embedding is provided to every particle attention block.

The bulk of ParT is formed by a set of L particle attention blocks followed by 2 class attention blocks. Each particle attention block consists of two stages, including a multi-head attention portion (MHA) and an MLP portion. The multi-head attention portion uses particle-MHA (pMHA), computing the output \begin{equation}
    {\rm {P\text{-}MHA}}(Q,K,V) = {\rm SoftMax}(QK^T/\sqrt{d_k} + {\bf U})V
    \label{eq: pMHA}
\end{equation}
where $Q$, $K$, and $V$ are linear projections of the particle embedding ${\bf{x}}^l$, and $\bf{U}$ is the interaction matrix which acts as a bias to the weights prior to the softmax and remains unchanged across the particle attention blocks. This pMHA layer is both preceded by and followed by a LayerNorm layer which normalizes the inputs for a particular sample. The MLP portion is a 2-layer MLP with a LayerNorm layer preceding each and a GELU activation between them. Each class attention block has a similar structure, except using MHA instead of pMHA. This applies a similar structure to Eq.~\eqref{eq: pMHA}, except there is no interaction feature matrix $\bf{U}$ and $Q, K, V$ are defined in terms of a global class token $x_{\rm class}$ as
\begin{align}
    Q &= W_q x_{\rm class} + b_q \\
    K &= W_k{\bf z} + b_k \\
    V &= W_v{\bf z} + b_v
\end{align}
where $x_{\rm class}$ is a set of learnable parameters and ${\bf z} = [x_{\rm class}, {\bf x}^L$] concatenates the global class token with the final particle embedding after the last particle attention block. For class attention blocks, the class token is what is updated by the block, with the feature embedding $x^L$ passed unchanged as input to every class attention block. The output of each particle attention block is a new embedding ${\bf{x}}^i$, while the output of each class attention block is a new class token $x'_{\rm{class}}$. The final class attention block is followed by a single MLP and a softmax function to give classification scores. 

We utilize the baseline ParT architecture and hyperparameters of \cite{Qu:2022mxj}. Particle inputs are first batch-normalized and then embedded by a three-layer MLP with output widths $(128,512,128)$, with layer normalization before each linear transformation and GELU activation afterward. Interaction features are first batch-normalized and then encoded by four pointwise 1D convolutional layers with $(64,64,64,8)$ output channels, each followed by batch normalization and GELU activation. The model has $L=8$ particle attention blocks (embedding dimension $d=128$, dropout 0.1); the two class attention blocks don't use dropout. All attention blocks use $d'=8$ heads with query dimension 16 and an MLP expansion factor of 4. Training is performed for up to 40 epochs with Lookahead ($k=6$, $\alpha=0.5$) \cite{zhang2019lookaheadoptimizerksteps} using RAdam \cite{liu2021varianceadaptivelearningrate} as the inner optimizer ($\beta_1=0.95$, $\beta_2=0.999$, $\epsilon=10^{-5}$, weight decay 0.01). We also studied additional larger configurations with 10 particle attention blocks and 4 class attention blocks, but did not find notably improved results.

\subsection{MIParT}

The final network we analyze is MIParT, a transformer architecture which is a modification of ParT \cite{Wu:2024thh}. It supplements the ParT architecture by an additional set of new More-Interaction Attention (MIA) blocks, which only learn interactions explicitly from the interaction features instead of through the standard key and query. The advantage of these blocks is that they allow increased dimensionality of the particle interaction embeddings without substantial computation costs, which improves performance when combined with the pMHA blocks. 

The backbone of MIParT consists of $K$ MIA blocks, $L$ pMHA blocks, and 2 class attention blocks. Like the pMHA blocks, MIA blocks receive embeddings of both the interaction features and particle features as inputs. The particle embedding is updated with each MIA block, while the interaction embedding is passed unchanged to all of them. The MIA mechanism used by the new MIA blocks is defined as 
\begin{equation}
    {\rm MIA}({\bf U},V) = {\rm SoftMax}({\bf U})V,
\end{equation}
where $V$ is a linear projection of the particle embedding ${\bf x}$  and $\textbf{U}$ is the interaction embedding. After K MIA blocks, a one dimensional CNN is applied to interaction features to reduce their size before they and the particle embedding are fed to the pMHA blocks. Except for the MIA blocks, the rest of MIParT is the same as ParT.

We utilize the MIParT architecture and hyperparameters from \cite{Wu:2024thh}. Most of our results use $K = 5$ MIA blocks and $L = 5$ pMHA blocks, though we also tested a larger network with similar results. Particle inputs are embedded with a 3-layer MLP of size (128, 512, 64), which is smaller than for ParT. Interaction features are encoded using a three-layer, 64-channel pointwise 1D convolution. MIA blocks use 64 heads while pMHA and class attention blocks use 8 heads. All MIA and pMHA blocks use a dropout rate of 0.1. We train for up to 40 epochs with weight decay of 0.01, an initial learning rate of $10^{-3}$, and a batch size of 512. Other parameters as well as the input features match those for ParT.

\section{Event Generation}
\label{Sec: EventGen}

To facilitate comparison with previous results, we generate samples following the setup of Refs.~\cite{Fraser:2018ieu, Chen:2019uar}. For up- and down-quark jets, we use PYTHIA 8.311 \cite{Bierlich:2022pfr} to simulate $pp$ collisions at $\sqrt{s} = 13$ TeV, producing $u u \rightarrow u u$ and $d d \rightarrow d d$ events in transverse momentum bins of $100–120, 250–300, 500–600, 750–900,$ and $1000–1200 \text{ GeV}$. Jets are clustered with FastJet 3.4.2 \cite{Cacciari:2011ma} using $R = 0.4$, retaining only the leading jet per event. Particles with $|\eta| > 2.5$ and neutrinos are removed. Fast detector simulation is performed with DELPHES 3.5.0 \cite{deFavereau:2013fsa}, using the default CMS card with the exception of the jet radius parameter.

$W^\pm$ and $Z$ jets were simulated from the decays of doubly charged and neutral $H_5$ resonances in the Georgi-Machacek model \cite{Georgi:1985nv, Chanowitz:1985ug}, produced through the processes $pp \rightarrow H_5^{\pm\pm}jj$ and $pp \rightarrow H_5jj$, with subsequent decays $H_5^{\pm\pm} \rightarrow W^\pm W^\pm \rightarrow 4j$ and $H_5 \rightarrow ZZ \rightarrow 4j$. The spectrum was computed using the EFTLO parameter card generated by GMCALC 1.5.3 \cite{Hartling:2014xma}, with parameters chosen such that the heavy Higgs states have masses of 800 GeV. Events were generated with MadGraph 3.5.3 \cite{Alwall:2014hca}, showered and hadronized with PYTHIA, and passed through detector simulation with DELPHES using the default CMS card, with the jet radius parameter modified to $R=0.7$. Jets were required to satisfy $|\eta| < 1$ and to have $350 < p_T < 450~\mathrm{GeV}$. Additionally, truth partons were required to satisfy $\Delta R \geq 0.6$. Events were required to contain exactly two jets passing the kinematic and boson-matching requirements, and the jet with the higher \(p_T\) was retained.

\section{Up versus Down Classification \label{sec:ud}}

We next turn to our first detailed performance study of $u$-vs-$d$ quark classification. Three primary conclusions arise. First, consistent with results from other jet classification tasks, modern networks significantly outperform older architectures. Second, these improvements are only realized when information correlated with the individual particle charges is included directly as a network input. Third, unlike earlier models—which exhibited strong parameterization dependence (e.g., a pronounced dependence on the $\kappa$ value used for per-pixel jet charge input in CNN-based classifiers)—modern networks are generally more robust to the choice of input parameterization. In particular, networks tend to be robust to the value of $\kappa$ chosen for the per-particle jet charge inputs, though there is still a small dependence on the PID embedding for smaller dataset sizes. These three conclusions generically persist at detector level, albeit with diminished statistical significance. 

\begin{figure}[t!]
    \centering
    \includegraphics[width=\linewidth]{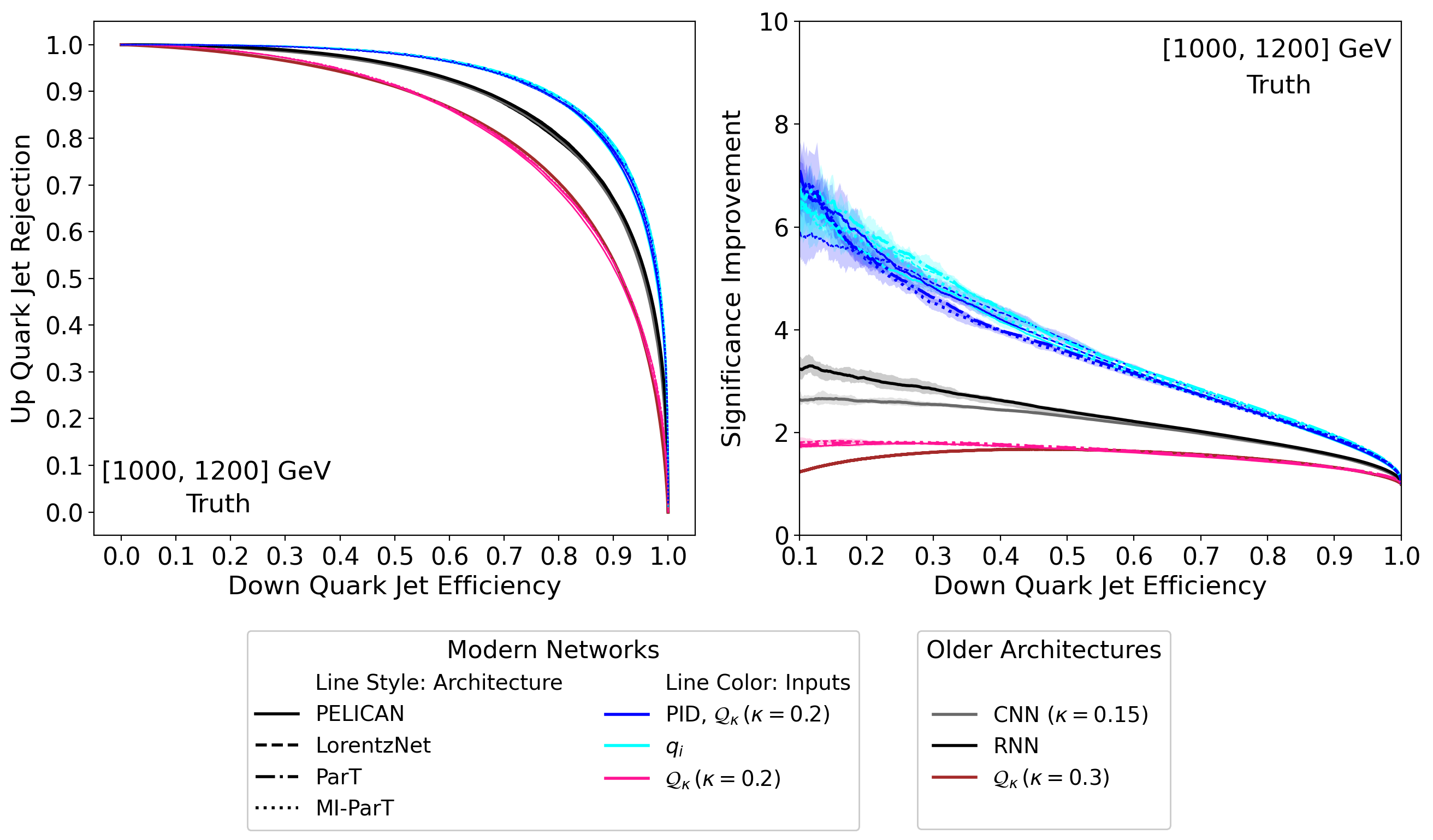}
    \caption{\small{ROC and SIC curves for networks trained on 2M MC truth jets with $p_T \in [1000,1200]$ GeV. Both show that modern networks with per-particle charge-correlated information perform better than older CNNs and RNNs.} \label{fig:1000GeVROCSIC1}}
\end{figure}

In the following, we substantiate these findings through tables and comparison plots showing Receiver Operating Characteristic (ROC) and Significance Improvement Characteristic (SIC) curves for various combinations of per-particle and per-jet inputs. Here SIC is defined as $\epsilon_S/\sqrt{\epsilon_B}$, where $\epsilon_B, \epsilon_S$ are the background and signal efficiencies respectively. For each plot, we show curves corresponding to the averages of six independently trained initializations of each configuration with $d$ as the signal class, with the envelope of the six initializations shown shaded. Balanced training samples are used in all cases. Additional studies involving robustness and interpretability are also provided in subsections~\ref{sec:robustness} and~\ref{sec:interp}, respectively.

We begin with the first conclusion—the improved performance of modern networks relative to earlier CNN and RNN architectures—illustrated in Figure~\ref{fig:1000GeVROCSIC1}. The figure compares $u$-vs-$d$ classification performance for the architectures described in Sec.~\ref{Sec: Obs+Arch}, showing ROC (left) and SIC (right) curves for 2M Monte Carlo (MC) truth jets with $p_T \in [1000,1200]$ GeV.
In the figure, line style distinguishes the modern architectures, with colors indicating which scalar inputs are used for training. For clarity, the plot includes only a subset of scalar inputs: PID and jet charge $\mathcal{Q}_{\kappa}$, per-particle charge $q_{i}$, and jet charge $\mathcal{Q}_{\kappa}$. The value of $\kappa$ for each set of inputs is chosen independently to be optimal for that case. We have verified that our conclusions are unchanged for the additional scalar inputs described in Sec~\ref{Sec: Obs+Arch}. Older methods, including a CNN, an RNN, and cuts on the observable $\mathcal{Q}_{\kappa}$, are shown for comparison in grey, black, and brown, respectively. The superiority of modern architectures is evident from the substantial gap between the blue lines and the gray/black ones, corresponding to a significance improvement by a factor of 2-3 across a range of efficiencies. Among these high-performing models (the blue curves), classification performance is broadly consistent. We refrain from drawing general conclusions about the relative performance of these networks, however, since no exhaustive hyperparameter scan is performed and efficacy appears to depend on the specific task; see, e.g., Section~\ref{sec:wz}.

Turning to the second conclusion, we find that the observed performance gains require per-particle charge-correlated information. This is manifest in Figure~\ref{fig:1000GeVROCSIC1} in the separation between the blue curves, which include PID or per-particle charge information, and the pink curves, which utilize only the observable jet charge. The blue curves demonstrate notable improvement compared to the CNN and RNN baselines; in contrast, the pink curves yield only minimal improvement over single-variable cuts and fail to even match the CNN and RNN results. 
Together, these comparisons demonstrate that per-particle information correlated with charge is essential for classification performance.

\begin{figure}[t]
    \centering
    \begin{subfigure}[b]{0.48\linewidth}
        \centering
        \includegraphics[width=\linewidth]{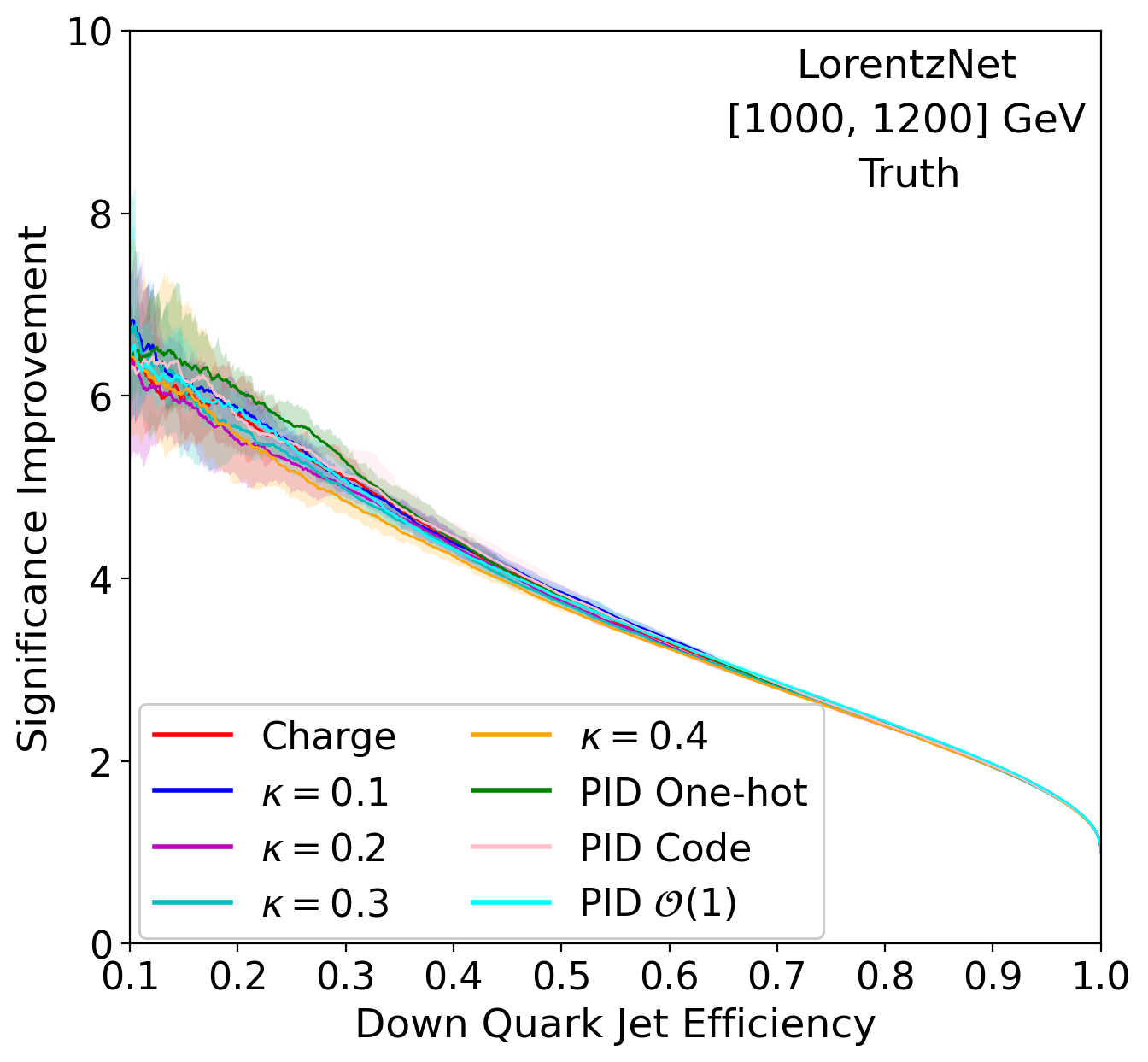}
        \caption{}
        \label{fig:1000GeVSIC_LN}
    \end{subfigure}
    \hfill
    \begin{subfigure}[b]{0.48\linewidth}
        \centering
        \includegraphics[width=\linewidth]{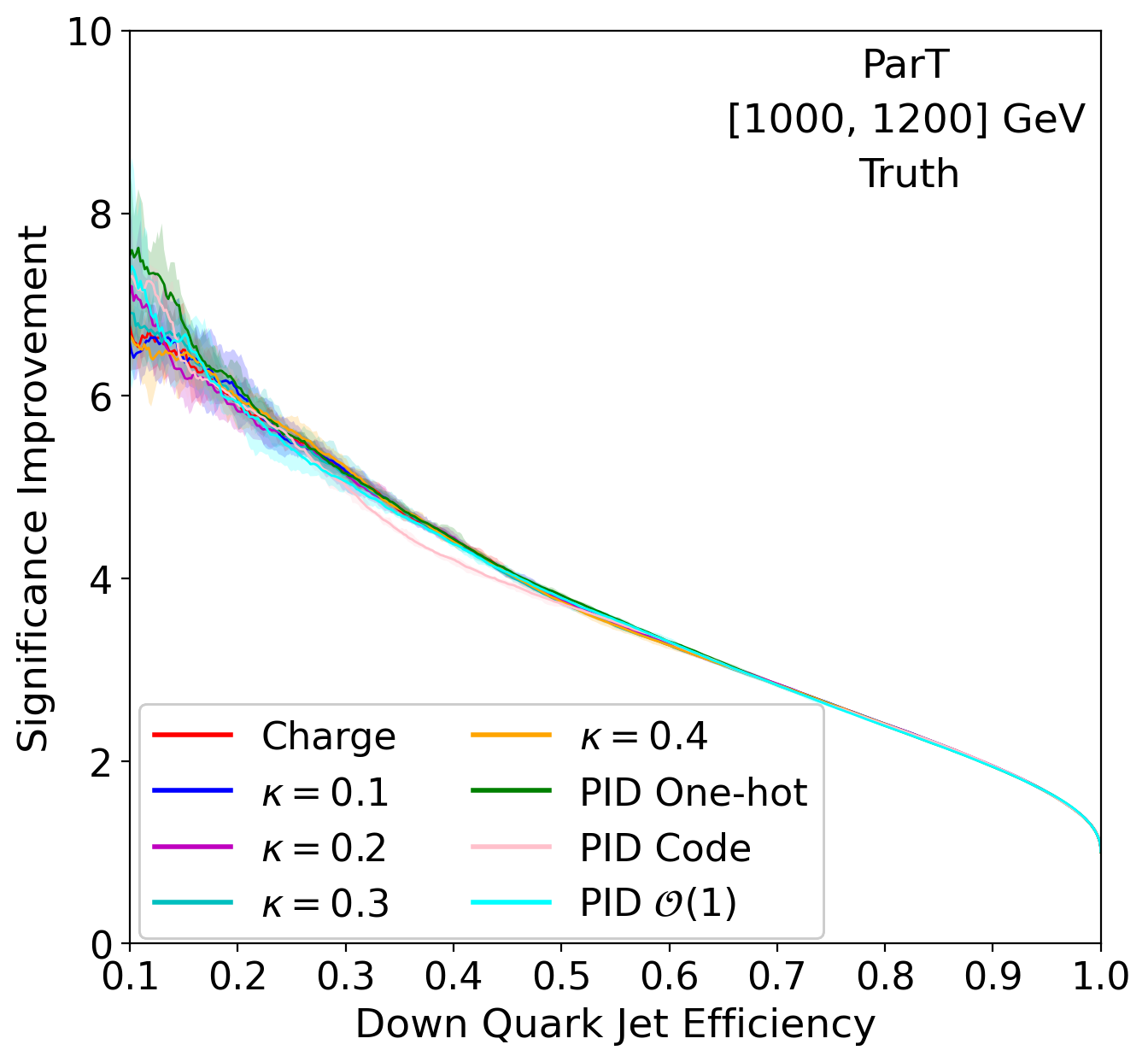}
        \caption{}
        \label{fig:1000GeVSIC_ParT}
    \end{subfigure}

    \caption{\small{Comparison of $u$-vs-$d$ classification performance for LorentzNet (left) and ParT (right) using different per-particle charge-correlated inputs, including both PID and $\mathcal{Q}_\kappa^i$ for various $\kappa$ values. Networks are trained on 2M MC truth jets with $p_T \in [1000,1200]$ GeV.}}
    \label{fig:1000GeVROCSICkappa}
\end{figure}

To substantiate our third conclusion, we show Figure~\ref{fig:1000GeVROCSICkappa}, which establishes that modern networks exhibit significantly reduced dependence on input parameterization relative to earlier models. The figure compares the SIC curves for classification of 2M MC truth jets with $p_T \in [1000,1200]$ GeV for LorentzNet (left) and ParT (right) using different per-particle charge inputs. The inputs are denoted by curve color and consist of either a PID representation or per-particle jet charge computed for a particular $\kappa$ value. The overlap of the different shaded regions demonstrates insensitivity to the exact parameterization of the charge-correlated inputs. While seemingly intuitive, such robustness was absent in earlier CNN and RNN architectures, which exhibited pronounced sensitivity to input parameterization and extraneous input information in both \cite{Fraser:2018ieu} and \cite{Chen:2019uar}. The same robustness to input parameterization persists for PELICAN and MIParT,  as shown in Appendix~\ref{app:kappa_dep}. This parameterization independence reflects the capacity of modern architectures to learn an effective representation provided all relevant input information is present.

\begin{table}[!tbp]
\begin{center}
\begin{tabular*}{\textwidth}{c|ccc|ccc}
\bottomrule
  &   \multicolumn{3}{c|}{MC Truth} 
  &  \multicolumn{3}{c}{DELPHES Detector Simulation} 
\\
          
           & \hspace{-2mm} \multirow{2}{1.5cm}{\centering Charge \\ Inputs}
           &\hspace{-2mm}\multirow{2}{2cm}{\centering $R_{50}$} &\hspace{-2mm} \multirow{2}{*}{AUC}  
           & \hspace{-2mm}\multirow{2}{1.5cm}{\centering Charge \\ Inputs}
           & \hspace{-2mm}\multirow{2}{2cm}{\centering $R_{50}$}
           & \hspace{-2mm}\multirow{2}{*}{AUC} 
           \\
           & & & & & & 
           \\

           \hline
Cut-based & $\mathcal{Q}_{\kappa=0.3}$ & 11.20   & 0.8313 & $\mathcal{Q}_{\kappa=0.4}$ & 6.739  & 0.7697\\
HGB & $\mathcal{Q}_{\kappa}$ &  11.59  & 0.8344 & $\mathcal{Q}_{\kappa}$ & 6.850 & 0.7723\\
CNN & $\sum\limits_{i \in \text{pixel}} \mathcal{Q}_{\kappa=0.15}^{i}$ & 21.43  & 0.8836 & 
$\sum\limits_{i \in \text{pixel}} \mathcal{Q}_{\kappa=0.15}^{i}$ & 8.368  & 0.7999  \\
RNN & $q_i$ & 23.27 &  0.8885& $q_i$ & 8.731&0.8031  \\
LorentzNet & $q_i$ & 57.85 & 0.9306 & $q_i$ & 11.20   &  0.8335\\
PELICAN & $q_i$ & 52.07   &  0.9236 & $q_i$& 11.22  &  0.8281\\
ParT & $q_i$ & 56.49 &    0.9304& $q_i$ & 11.22  & 0.8314 \\
MIParT & $q_i$ & 53.95&  0.9286& $q_i$ & 11.31  & 0.8328 \\
\toprule 
\end{tabular*} 
\caption{\small{Up quark rejection at 50\% down quark efficiency ($R_{50}$) and area under the curve (AUC) for $u$-vs-$d$ quark classification, with datasets of 2M MC truth and 1M DELPHES-simulated jets with $p_T \in [1000,1200]$ GeV. $\kappa$ values are chosen to optimize classification performance.}}
\label{tab:ud-metrics}
\end{center}
\end{table}

For completeness and reproducibility, we conclude this subsection with numerical results in Table~\ref{tab:ud-metrics}. The table shows a comparison of metrics including area under the curve (AUC) and the background rejection factor at 50\% signal efficiency, $R_{50} = \left.\frac{1}{\epsilon_B}\right|_{\epsilon_S=0.5}$, for MC truth and DELPHES detector simulation. For brevity, only one input configuration is shown for each network, chosen to match Figures~\ref{fig:1000GeVROCSIC1} and~\ref{fig:1000GeVROCSICkappa}. The table further emphasizes that LorentzNet, PELICAN, ParT, and MIParT achieve broadly comparable performance, with all four architectures providing a clear improvement over earlier methods.

\subsection{Robustness}
\label{sec:robustness}

Although many classifiers have been developed in recent years, translating these advances into scientific impact ultimately requires deploying them in experimental settings. Because the apparent gains of complex architectures are often driven by sensitivity to extremely subtle differences between samples, some of which may be unphysical, domain adaptation from simulation to real data remains a significant challenge. Even when such differences are physical, reliance on finely resolved distinctions can be undesirable, as it introduces sensitivity to small variations that may be difficult to model or may complicate downstream analyses. Classifiers that are resilient to such effects are therefore advantageous, and their development requires extensive robustness and systematics studies, including an understanding of the impact of detector simulation.

While full detector simulation is beyond the scope of this study, we investigate the robustness of our main conclusions to the inclusion of DELPHES fast detector simulation, as well as to several other variations in the data samples, including the total jet $p_T$, training dataset size,\enlargethispage{\baselineskip}{\interfootnotelinepenalty=10000\relax\footnote{See also Ref.~\cite{Vigl:2026ppx} for a more general investigation of dataset-size effects in the context of machine-learning scaling laws.}} and per-particle $p_T$ thresholds. We additionally examine a range of network hyperparameters, though we do not present explicit results for those studies, since the corresponding variations do not qualitatively affect our conclusions.

\begin{figure}[t]
    \centering
    \includegraphics[width=\linewidth]{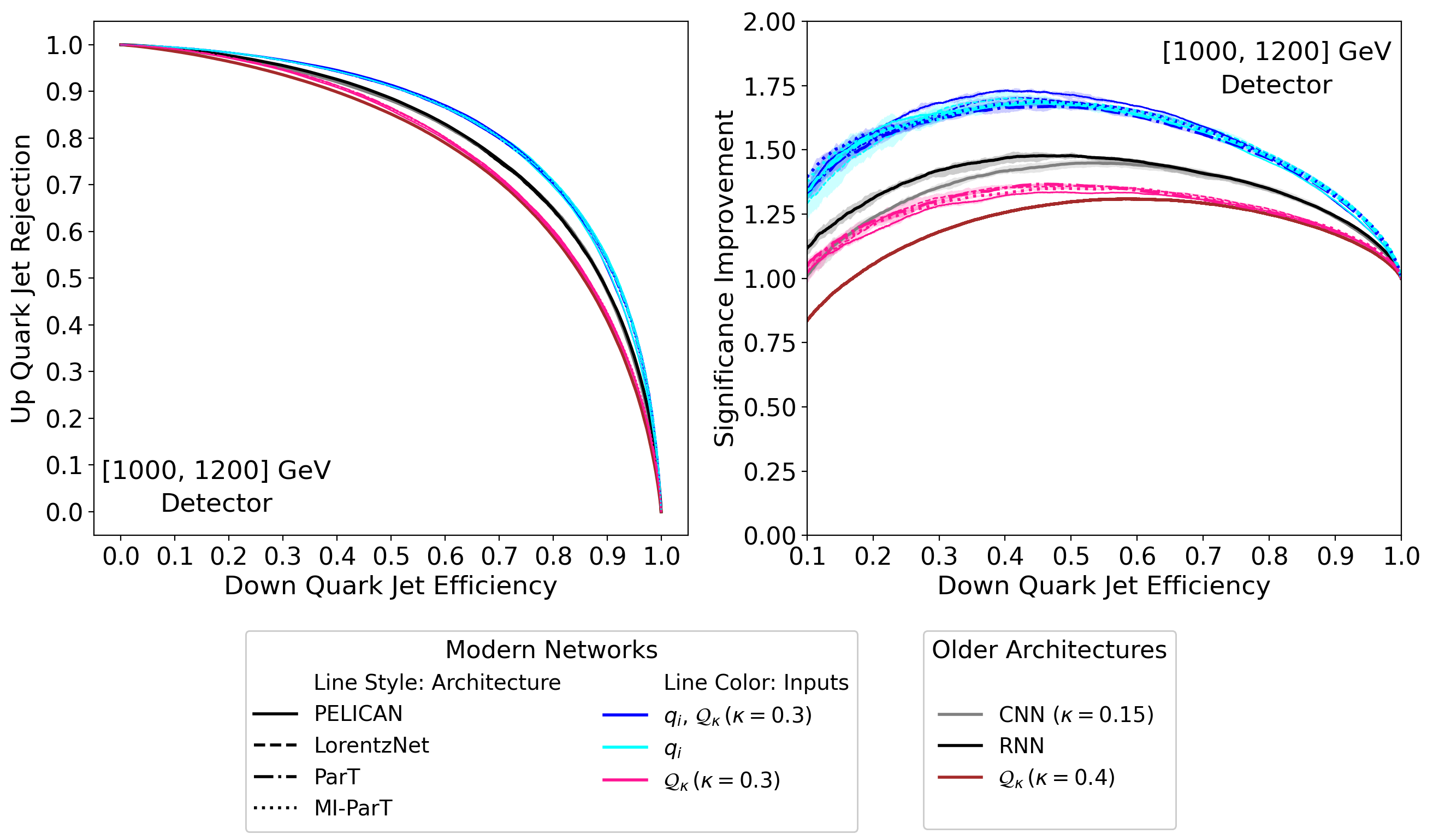}
    \caption{\small{Similar to Figure~\ref{fig:1000GeVROCSIC1}, but using DELPHES detector simulation. For the scalar inputs, particle charge replaces PID, and the $\kappa$ values are optimized separately for the detector-level analysis. The qualitative trends remain unchanged, although the overall significance improvement is reduced relative to MC truth.} \label{fig:1000GeVROCSIC1_delphes}}
\end{figure}

We begin by examining the impact of detector effects through the inclusion of DELPHES fast detector simulation, finding that the three primary conclusions of the previous subsection remain valid. Figure~\ref{fig:1000GeVROCSIC1_delphes} presents the detector analog of Figure~\ref{fig:1000GeVROCSIC1}, with particle charge used in place of PID, since full PID information is not recoverable after detector simulation. The figure displays ROC (left) and SIC (right) curves for 1M jets with $p_T \in [1000, 1200]$ GeV. Again, line style denotes the modern network and line color denotes the modern network input, while gray, black, and brown indicate older architectures and $\mathcal{Q}_\kappa$ which are included for comparison. Here, the $\kappa$ values are re-optimized independently for the DELPHES detector simulation, rather than being fixed to the MC truth–optimized values. We see that while the significance improvement is much smaller for DELPHES detector simulation than for MC truth (with a maximum of $\sim 1.75$ compared to $\sim 6-8$), the modern architectures nevertheless retain a clear advantage, provided they are given access to per-particle charge-correlated information. 

\begin{figure}[t]
    \centering
    \begin{subfigure}[b]{0.49\linewidth}
        \centering
        \includegraphics[width=\linewidth]{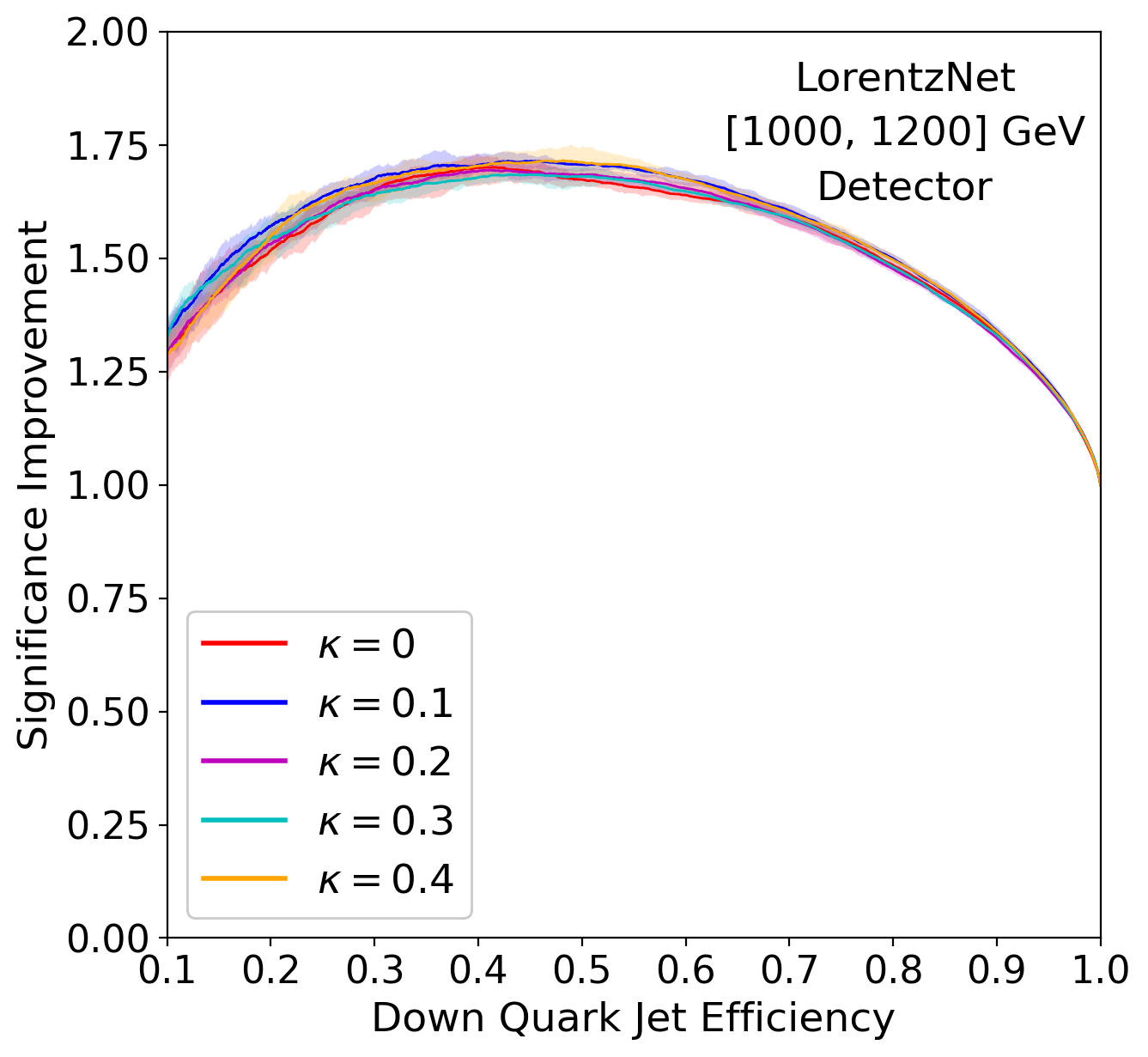}
        \caption{}
        \label{fig:1000GeVSIC_LN}
    \end{subfigure}
    \hfill
    \begin{subfigure}[b]{0.49\linewidth}
        \centering
        \includegraphics[width=\linewidth]{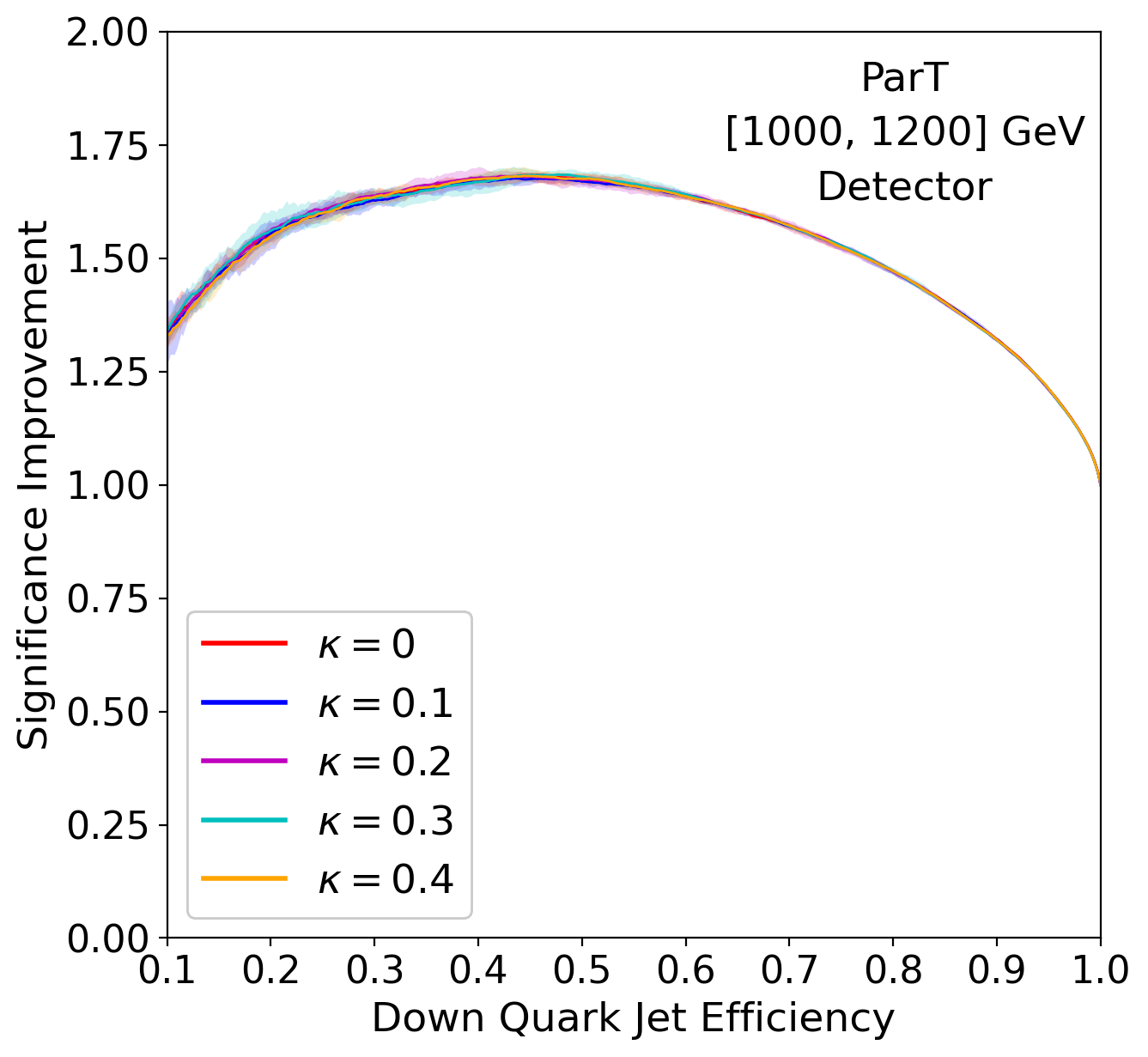}
        \caption{}
        \label{fig:1000GeVSIC_ParT}
    \end{subfigure}

    \caption{\small{Similar to Figure~\ref{fig:1000GeVROCSICkappa}, but using DELPHES detector simulation. As with MC truth, the choice of $\kappa$ has only a minimal impact on network performance.} \label{fig:1000GeV_ROC_SIC_cjc_delphes_1M}}
\end{figure}

\begin{figure}[p]
  \centering

  \includegraphics[width=0.48\textwidth]{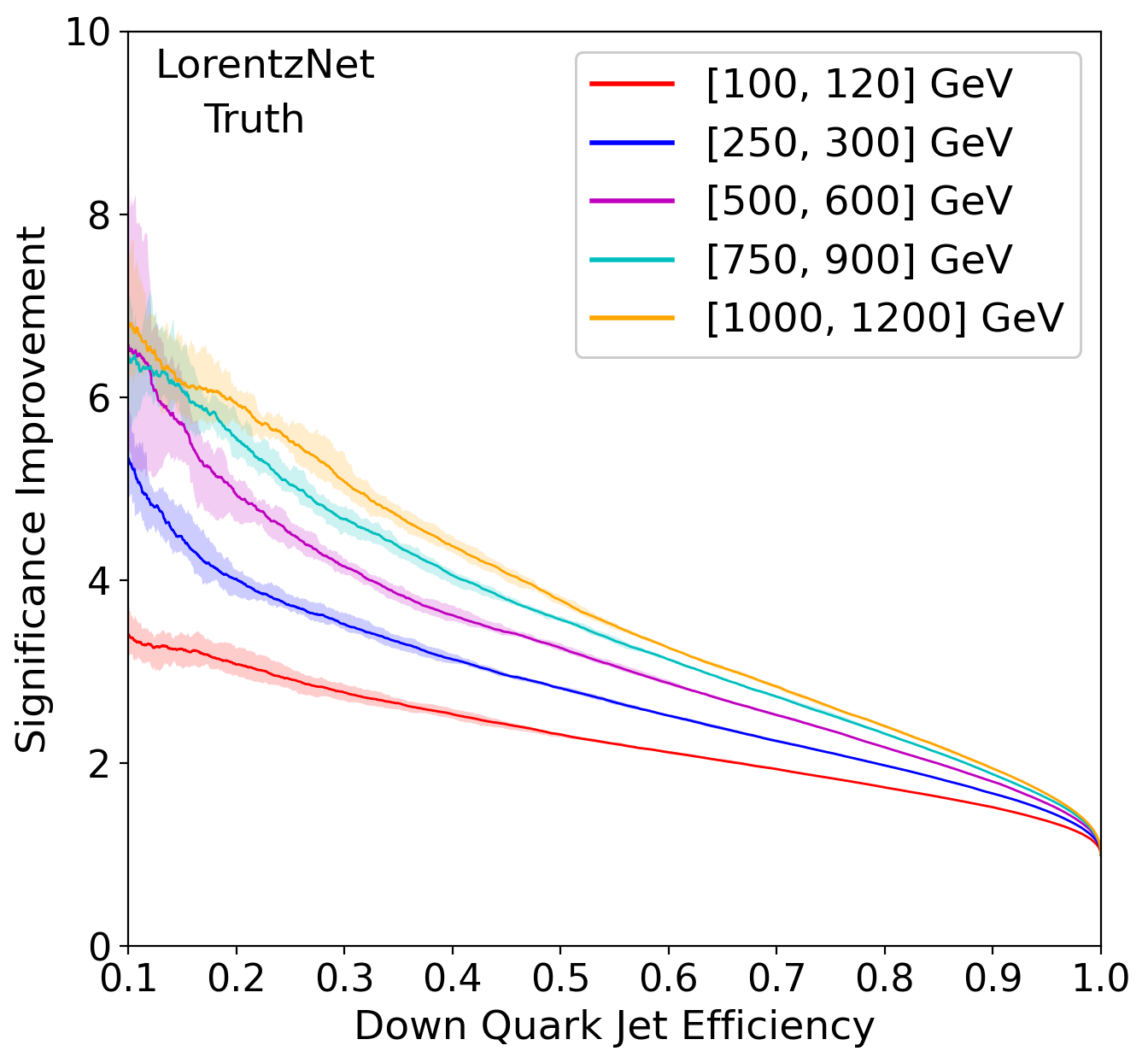}
  \hfill
  \includegraphics[width=0.48\textwidth]{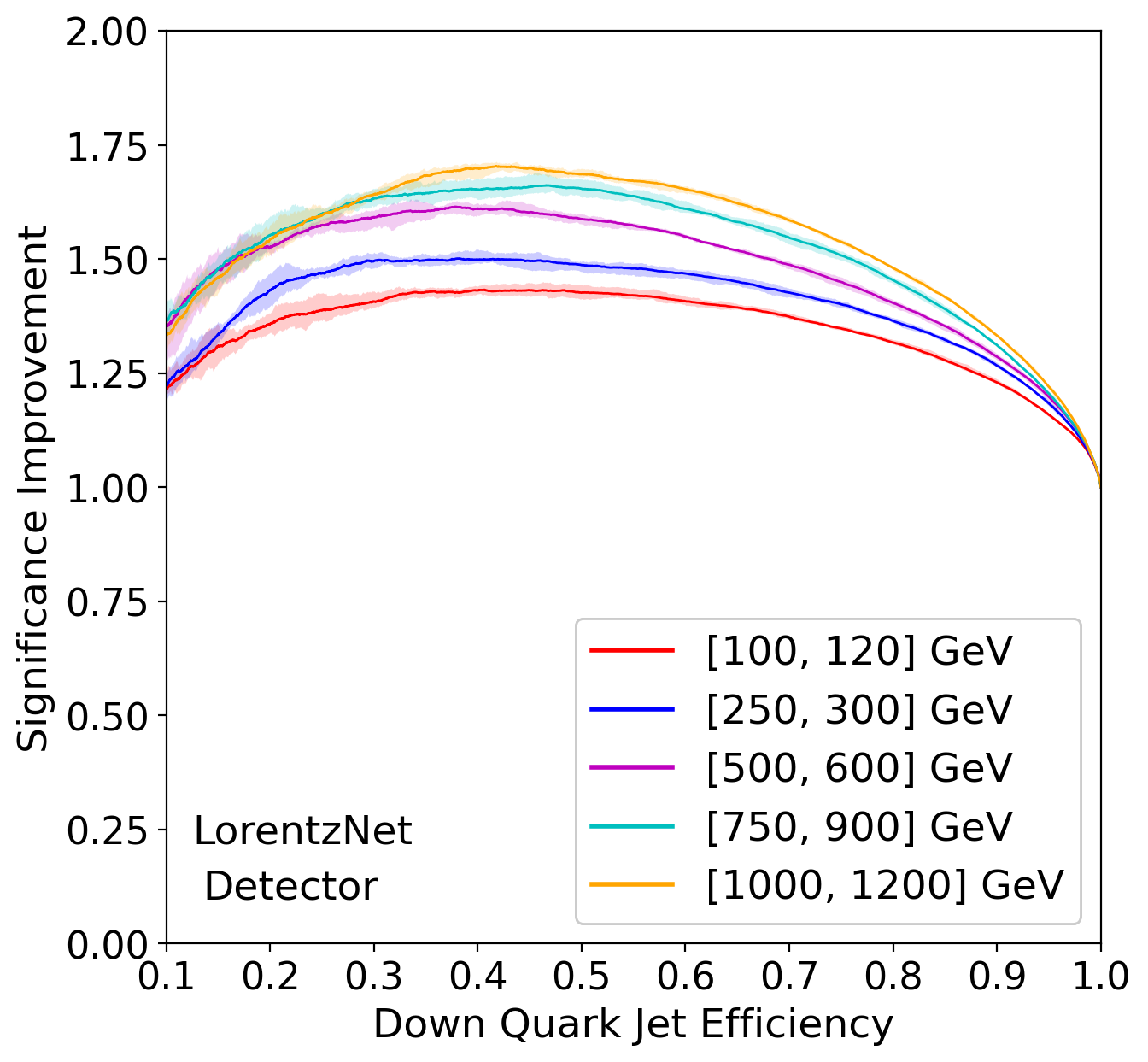}

  \caption{\small{SIC curves for MC truth (left) and DELPHES detector simulation (right) for LorentzNet across several jet $p_T$ ranges, using PID, particle charge $q_i$, and the observable jet charge $\mathcal{Q}_{\kappa = 0.3}$ as input in the truth case and $q_i$ and $\mathcal{Q}_{\kappa = 0.3}$ for detector inputs.}}
  \label{fig:top_energy}
\end{figure}

\begin{figure}[p]
  \centering

  \includegraphics[width=0.48\textwidth]{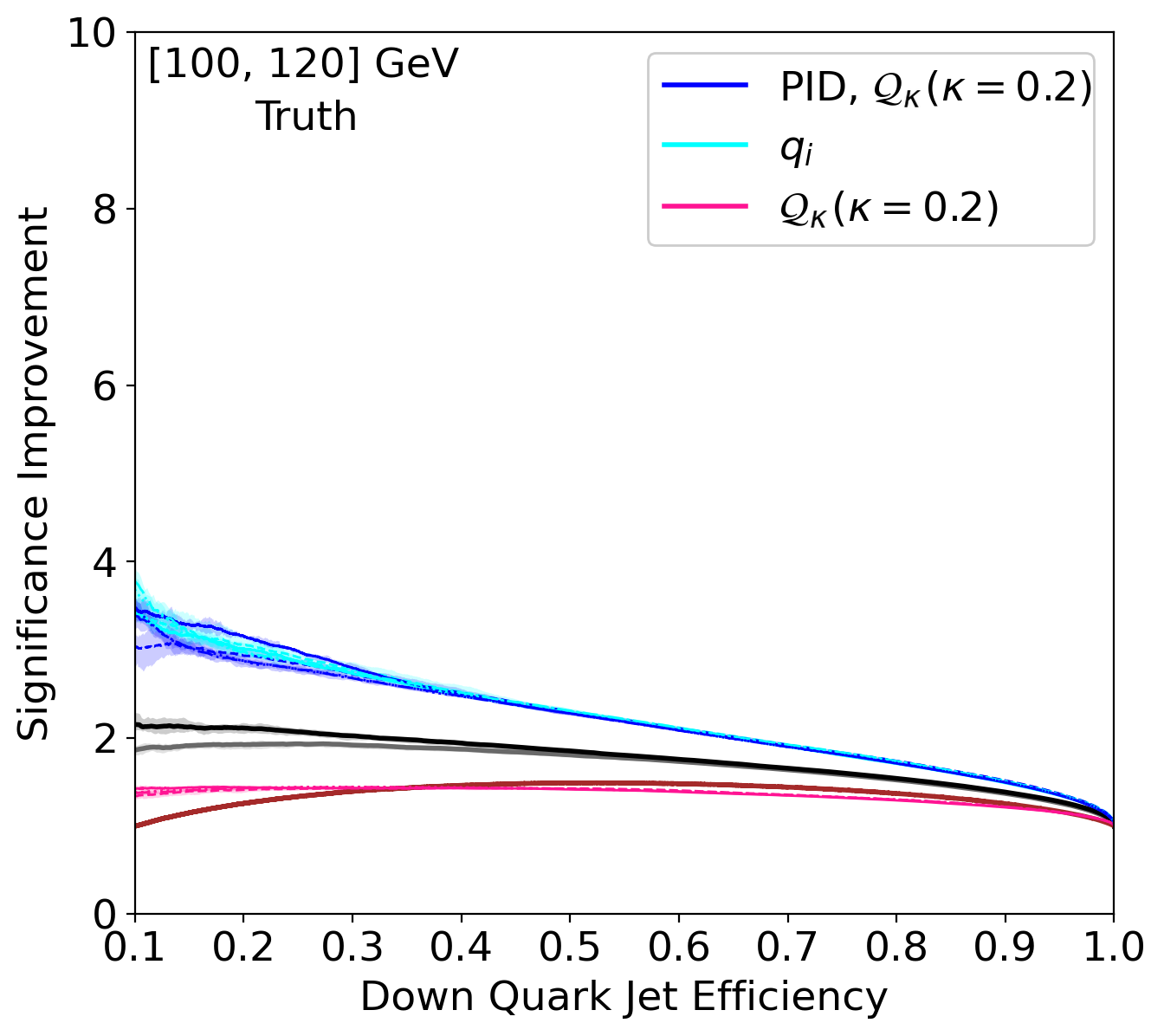}
  \hfill
  \includegraphics[width=0.48\textwidth]{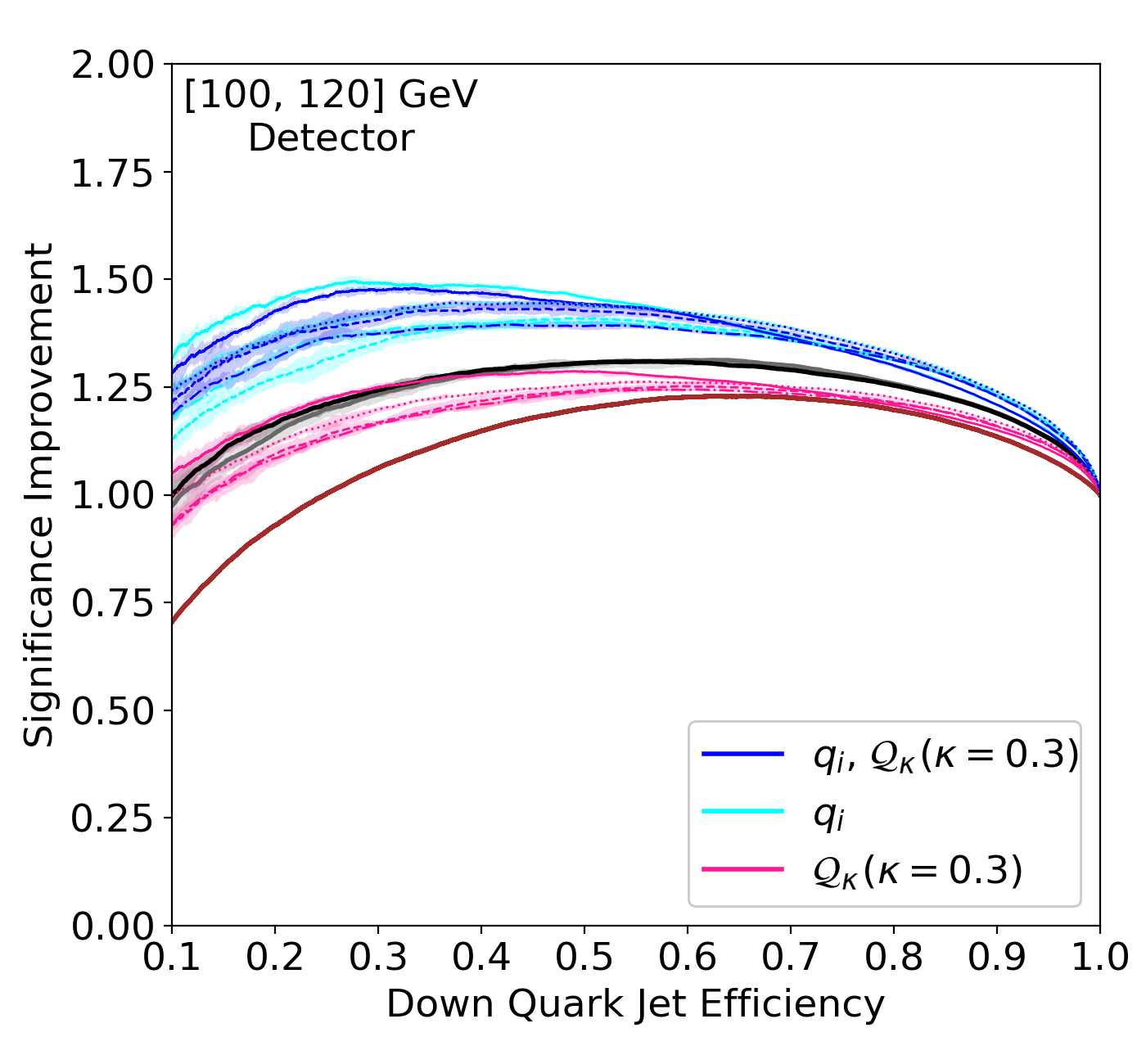}

  \vspace{0.5em}
  \includegraphics[width=0.53\textwidth]{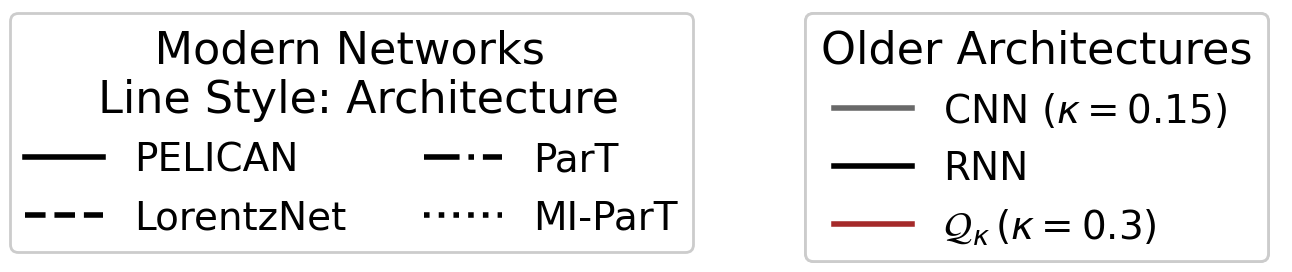}

  \caption{\small{SIC curves for jets with $p_T \in [100,120]$~GeV for MC truth (left) and DELPHES detector simulation (right). The same network architectures and input types were previously shown for higher jet $p_T$ in Figures~\ref{fig:1000GeVROCSIC1} and~\ref{fig:1000GeVROCSIC1_delphes}.}}
  \label{fig:bottom_100GeV}
\end{figure}

Our third main conclusion—that performance is largely insensitive to the choice of input parameterization, in particular the value of $\kappa$—is illustrated in Figure~\ref{fig:1000GeV_ROC_SIC_cjc_delphes_1M}. This figure presents the detector-level counterpart to Figure~\ref{fig:1000GeVROCSICkappa}, showing that classification performance is largely insensitive to $\kappa$ for LorentzNet and ParT when trained on 1M DELPHES-simulated jets with $p_T \in [1000,1200]$ GeV. 

Next, we turn to the dependence of classifier performance on jet kinematics, focusing first on the total jet transverse momentum $p_T$. The motivation for these kinematics studies is to help choose classifiers whose response remains stable to differences between calibration or control regions and signal regions or across various signal regions. Figures~\ref{fig:top_energy} and~\ref{fig:bottom_100GeV} present the results of our study of classifier dependence on total jet $p_T$. Figure~\ref{fig:top_energy} illustrates jet $p_T$ dependence for LorentzNet, showing classification performance across a range of jet $p_T$ bins, with MC truth on the left and DELPHES detector simulation on the right. As in earlier studies, we observe a clear increase in performance with increasing jet energy, consistent with the intuition that higher-$p_T$ jets contain more reconstructed constituents and thus provide richer structure for the network to exploit. For clarity, we present LorentzNet alone here, though the same trend is observed across all architectures (see Appendix~\ref{app:pT_dep}). Despite this overall scaling of performance with jet $p_T$, in Figure~\ref{fig:bottom_100GeV} we see that the key conclusions of this study remain stable even in the low-energy regime. Figure~\ref{fig:bottom_100GeV} compares classification performance of 2M MC truth (left) and 1M DELPHES detector (right) jets with $p_T \in [100,120]$ GeV for the same set of networks and input configurations considered previously. These distributions correspond directly to the 1000~GeV results in Figures~\ref{fig:1000GeVROCSIC1} and~\ref{fig:1000GeVROCSIC1_delphes}, enabling a direct comparison across energy scales. While the absolute significance improvement is reduced at lower $p_T$, the qualitative hierarchy between models and input choices is preserved, with our first two conclusions continuing to hold. Finally, extending the $\kappa$-dependence studies to this lower-energy regime (not shown for brevity) yields consistent behavior. The insensitivity of modern architectures to the choice of $\kappa$ persists across the full range of jet $p_T$ considered, reinforcing the robustness of this conclusion beyond a single kinematic scale.

\begin{figure}[t!]
  \centering

  \includegraphics[width=0.48\textwidth]{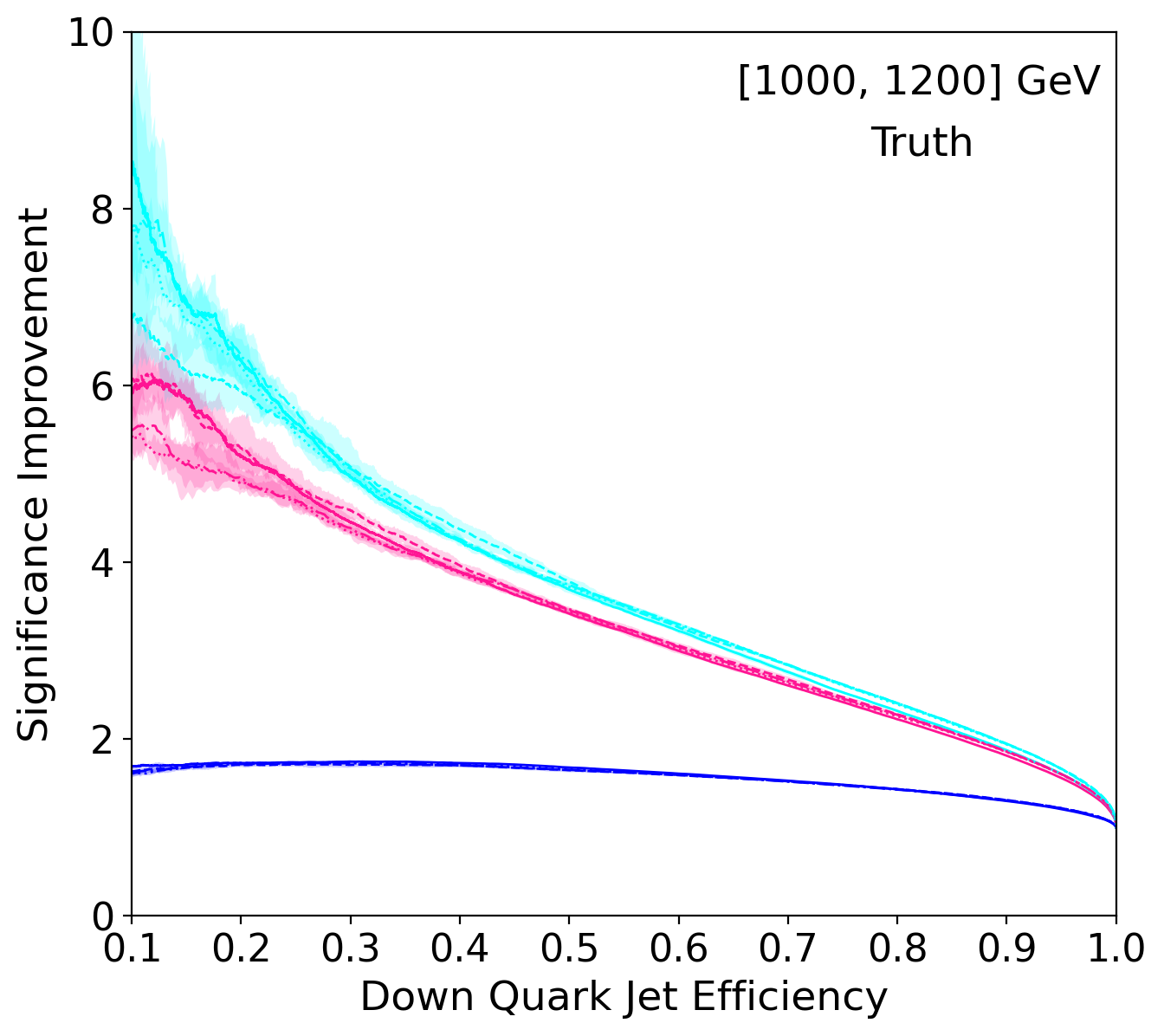}
  \hfill
  \includegraphics[width=0.48\textwidth]{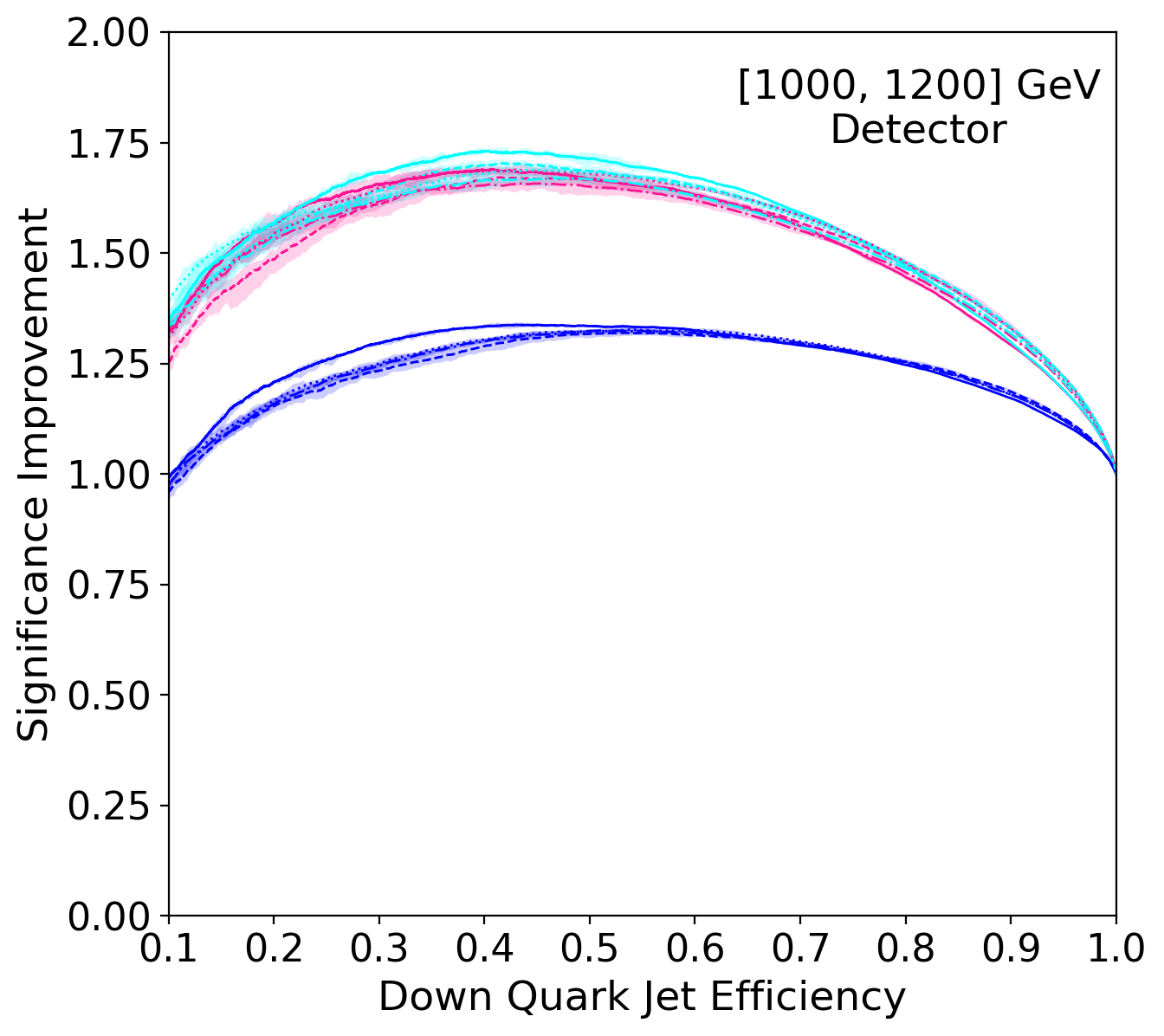}

  \vspace{0.5em}
  \includegraphics[width=0.5\textwidth]{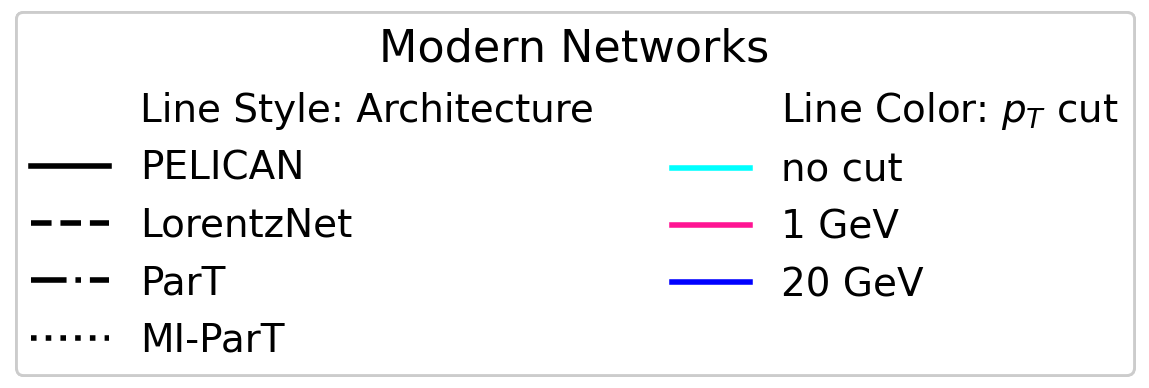}

  \caption{\small{SIC curves obtained with constituent-level $p_T$ cuts applied for MC truth (left) and after including detector effects through DELPHES (right). All networks use constituent electric charges $q_i$ and the $p_T$-weighted jet charge $\mathcal{Q}_{\kappa}(\kappa=0.3)$, in addition to their standard kinematic inputs. The MC-truth networks additionally receive PID information.}}
  \label{fig:1000GeV_datsize_1}
\end{figure}

Our second kinematic study examines the dependence of classifier performance on minimum constituent $p_T$ requirements applied to the particles from which jets are clustered, shown in Figure~\ref{fig:1000GeV_datsize_1}. As before, line style denotes the network architecture, while color now indicates the minimum constituent $p_T$ threshold. For the DELPHES samples, a detector-level track threshold of $0.5 - 1$ GeV (depending on the particle) is already imposed by the default reconstruction settings, so the displayed cuts represent additional requirements beyond those inherent to the detector simulation. For MC truth, we find that imposing a modest 1~GeV constituent $p_T$ cut produces only a small reduction in performance relative to the fully inclusive case. In contrast, increasing the threshold to 20~GeV leads to a substantial degradation in classification power, indicating that a significant fraction of the discriminating information resides in relatively soft constituents. Interestingly, after such an aggressive cut, the MC truth performance becomes comparable to that obtained from DELPHES detector samples across all considered thresholds, suggesting that detector effects effectively remove much of the same low-$p_T$ information. Despite these changes in overall performance, the qualitative behaviour of the different architectures remains largely unchanged, with the networks continuing to exhibit similar relative performance across the full range of constituent $p_T$ cuts considered.

\begin{figure}[t!]
    \centering
    \begin{subfigure}[b]{0.48\linewidth}
        \centering
        \includegraphics[width=\linewidth]{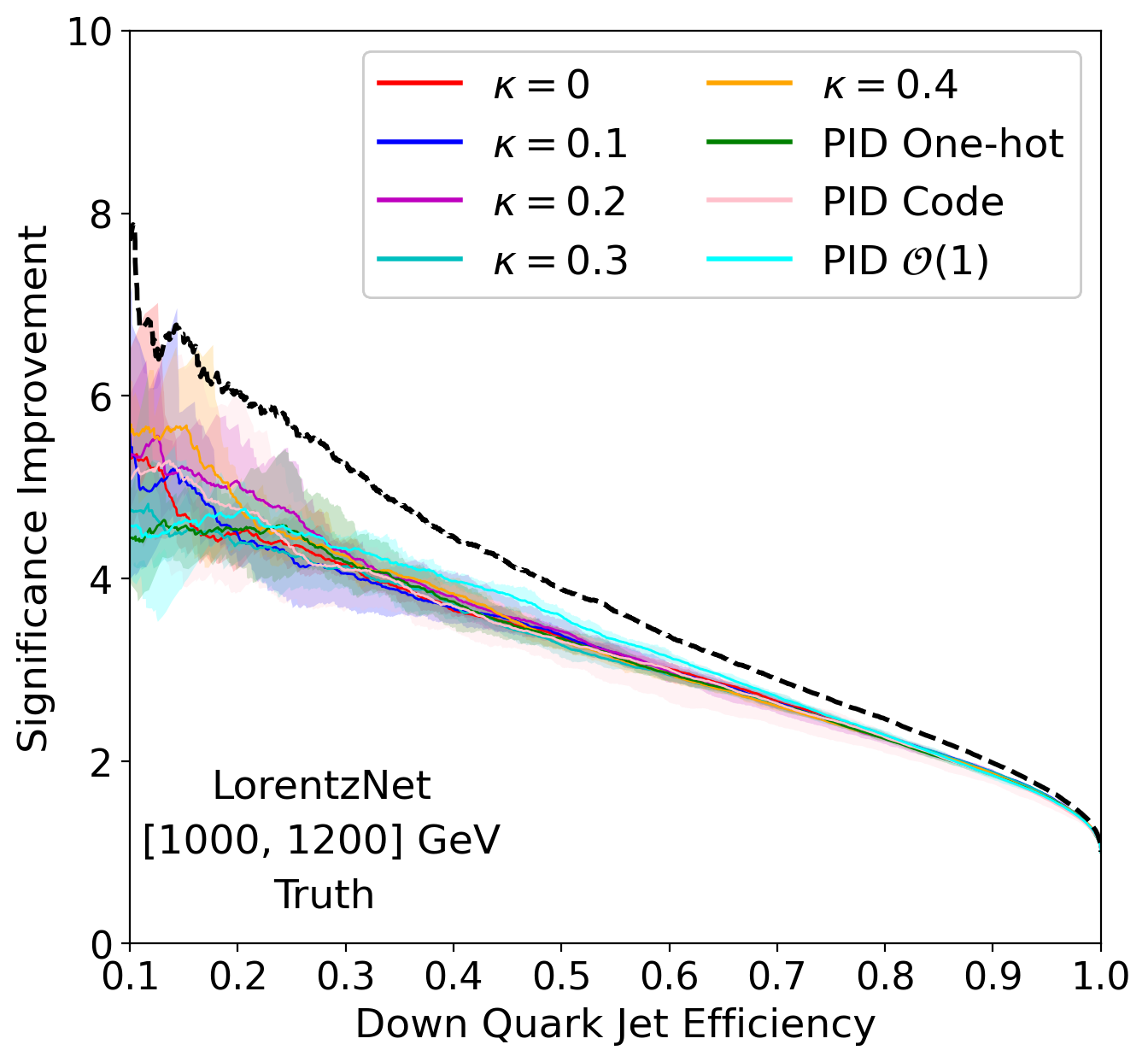}
        \caption{}
        \label{fig:small_LN_kappa}
    \end{subfigure}
    \hfill
    \begin{subfigure}[b]{0.48\linewidth}
        \centering
        \includegraphics[width=\linewidth]{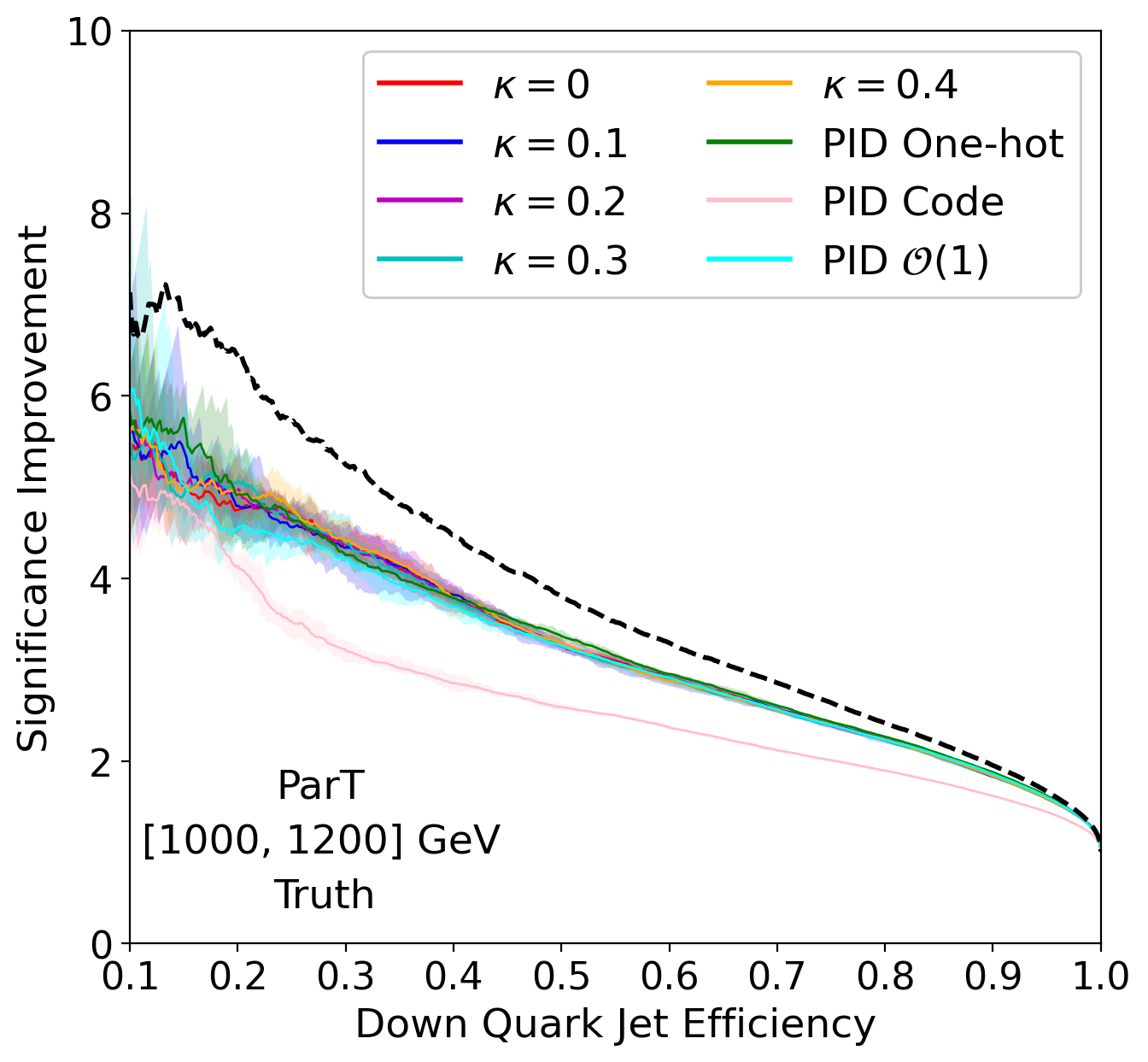}
        \caption{}
        \label{fig:small_ParT_kappa}
    \end{subfigure}

    \caption{\small{SIC curves for MC truth jets with $p_T \in [1000,1200]$~GeV for LorentzNet and ParT using the per-particle charge-correlated inputs. Similar to Figure~\ref{fig:1000GeVROCSICkappa}, but trained with only 400,000 jets. The black dashed line indicates the best-performing network trained on the larger dataset and is included for comparison.\label{fig:ud_kappadep_small_LN}} }
\end{figure}

Finally, we examine the robustness of our conclusions with respect to training dataset size. We see from Figures~\ref{fig:small_LN_kappa} and Figure~\ref{fig:small_ParT_kappa} the well-established behavior that overall classification performance improves with increasing training statistics. Additionally, the networks remain robust to the choice of \(\kappa\). For every architecture except LorentzNet, however, performance shows some sensitivity to the PID encoding when trained on a smaller dataset size (also see Appendix~\ref{app:kappa_dep}). This suggests that some encodings are harder to learn than others, requiring more training data to achieve comparable discrimination. The same qualitative behaviour is also observed for DELPHES detector simulation, as shown in Appendix~\ref{app:kappa_dep}.

\subsection{Interpretability \label{sec:interp}}

We now turn to understanding what information the networks are actually learning, and how it relates to more traditional, physically-motivated observables. A key question is whether the performance of modern architectures genuinely reflects new learned structure, or whether it can instead be reproduced—at least in large part—by suitably chosen combinations of well-understood jet observables. Answering this is important for interpretability, since it helps clarify what aspects of the classification problem are truly being exploited, and whether simpler, more transparent constructions can achieve comparable performance.

To this end, we compare the network outputs to a set of established observables designed to capture charge-sensitive structure within jets. While \cite{Kang:2023ptt} showed that, under certain idealized assumptions (that jets only contain pions, that SU(2) isospin is exact, that the jet multiplicity $\mathcal{N}$ is large, and that hadrons are produced through identical, independent processes), an optimal observable $\mathcal{O}_{\kappa}$  for jet charge discrimination can be constructed (see eq.~\eqref{eqn:ok}), our goal here is more practical. Specifically, our goal is to determine how much of the network performance can be reproduced by interpretable observables once these assumptions are relaxed. We therefore compare the network results both to individual observables and to simple combinations of them. For simplicity, we restrict to MC truth results.

The two classes of observables we consider are the distance-dependent jet charge $\mathcal{Q}_{\kappa,\lambda}$ (defined in Equation~\eqref{eqn:ddjc}) and $\mathcal{O}_{\kappa}$. Similarly to the $\mathcal{Q}_\kappa$ case, the parameter $\kappa$ controls the relative weighting of soft and hard constituents. The parameter $\lambda$ in $\mathcal{Q}_{\kappa,\lambda}$ introduces sensitivity to angular correlations between constituents, allowing the observable to probe the spatial distribution of charged radiation within the jet. For $\mathcal{Q}_{\kappa,\lambda}$, we scan $\kappa$ between 0 and 0.55 in increments of 0.05, while $\lambda$ is varied between 0 and 0.6 in increments of 0.1, with $\lambda=0$ reducing to the ordinary $p_T$-weighted jet charge $\mathcal{Q}_{\kappa}$. For $\mathcal{O}_{\kappa}$, we similarly consider $\kappa$ values between 0 and 0.55 in increments of 0.05. In the plots below, we display the best-performing parameter choices for each observable. In addition to studying individual observables, we combine multiple values of $\kappa$ and $\lambda$ using Histogram-based Gradient Boosting Decision Trees (HGBs) and Dense Neural Networks (DNNs), as described in Section~\ref{sec:observables}.

\begin{figure}[tbp!]
  \begin{subfigure}[b]{0.5\textwidth}
    \includegraphics[width=\textwidth]{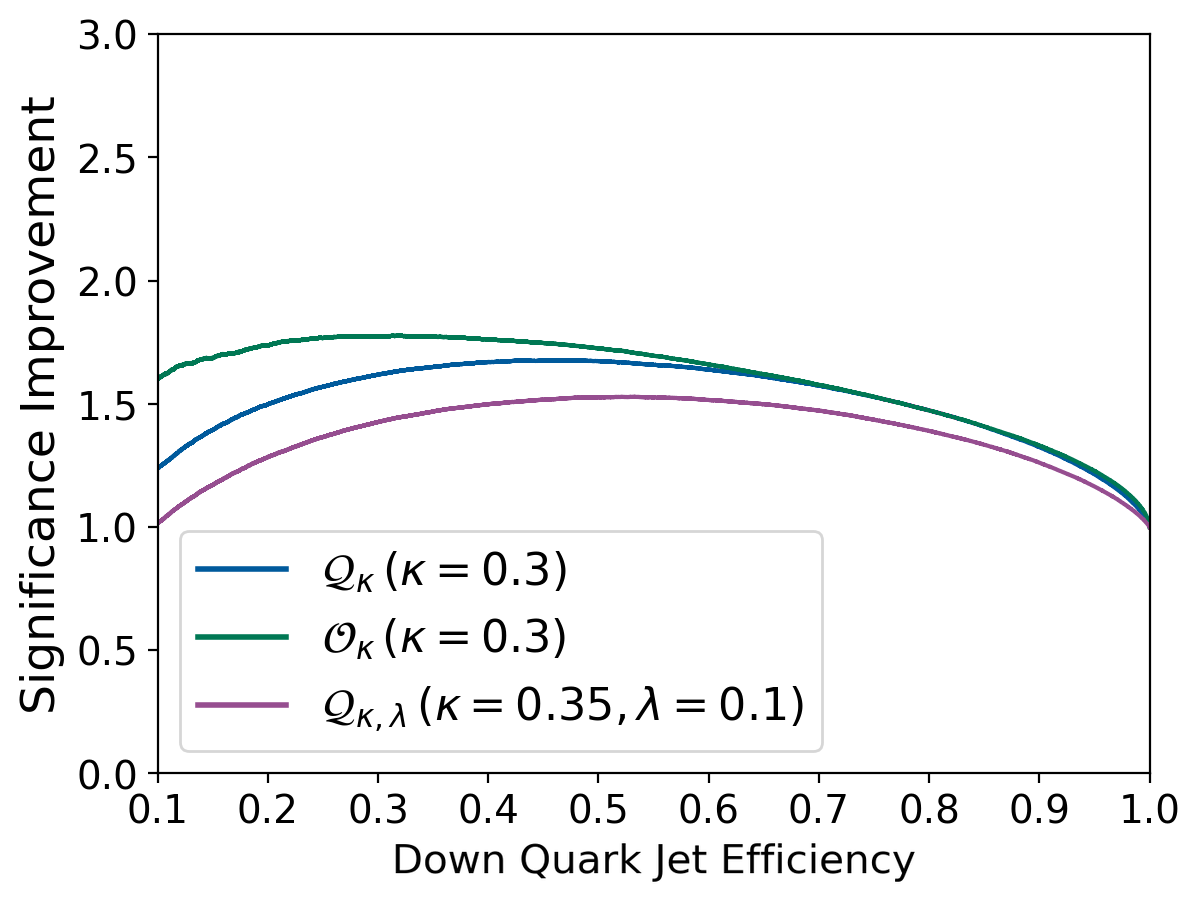}
    \label{fig:f3}
  \end{subfigure}
  \hfill
  \begin{subfigure}[b]{0.5\textwidth}
    \includegraphics[width=\textwidth]{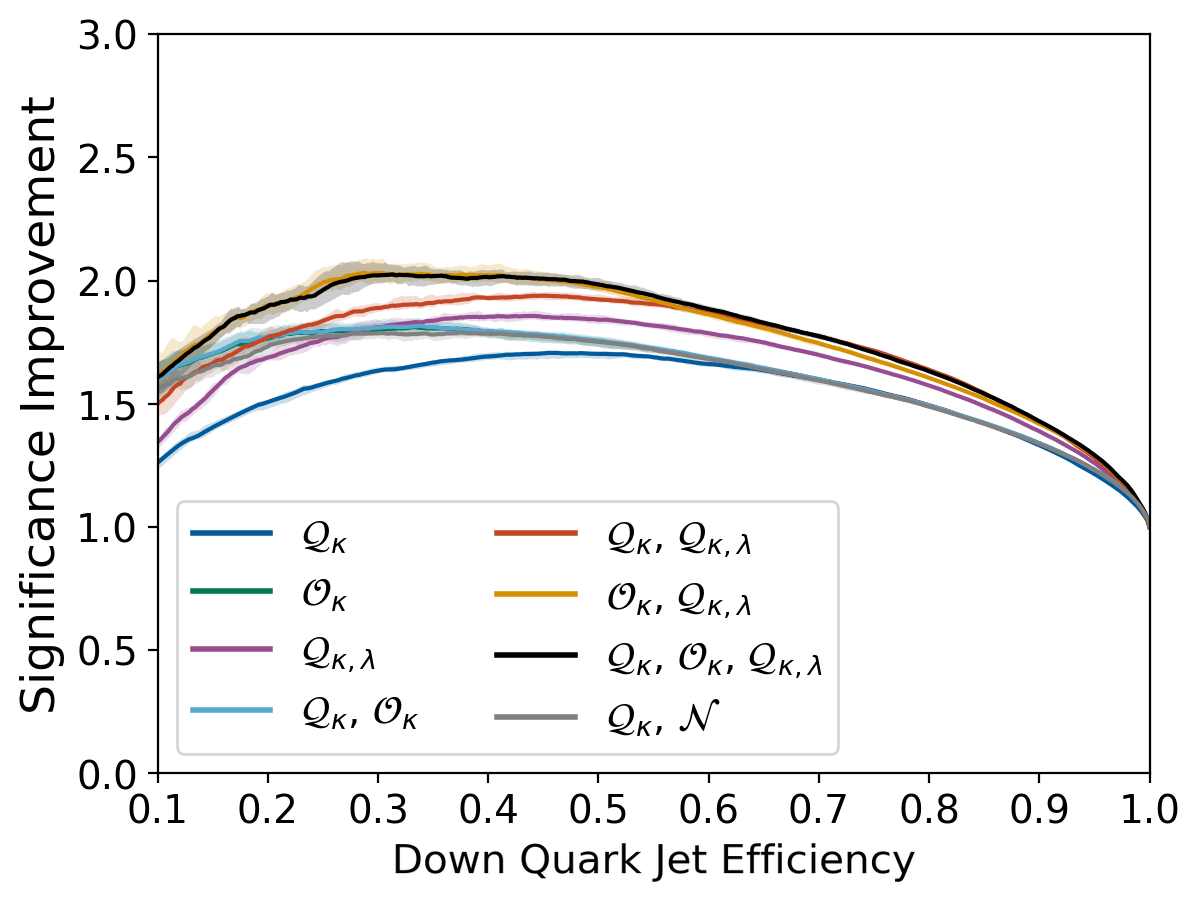}
    \label{fig:f4}
  \end{subfigure}
  \hfill

  \begin{subfigure}[b]{0.5\textwidth}
    \includegraphics[width=\textwidth]{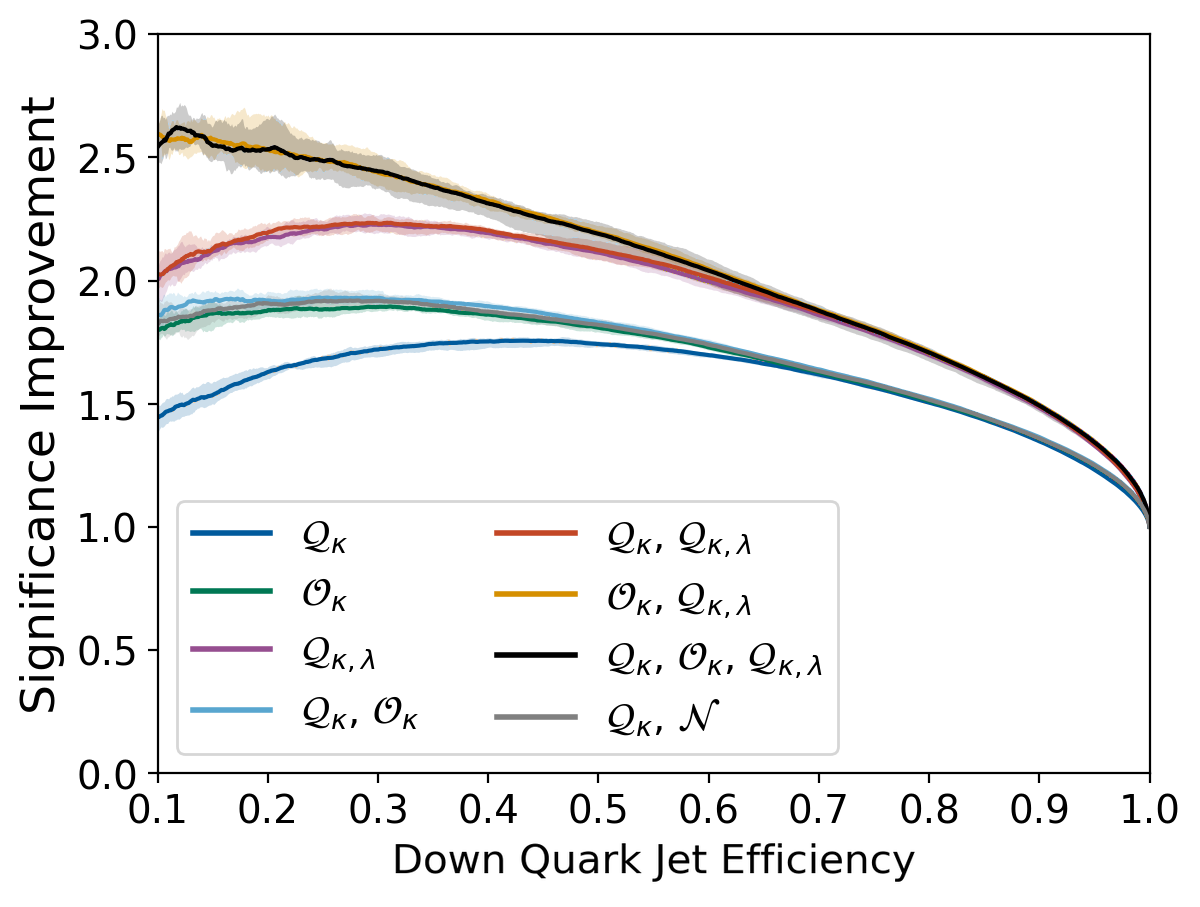}
    \label{fig:f5}
  \end{subfigure}
    \hfill
  \begin{subfigure}[b]{0.5\textwidth}
    \includegraphics[width=\textwidth]{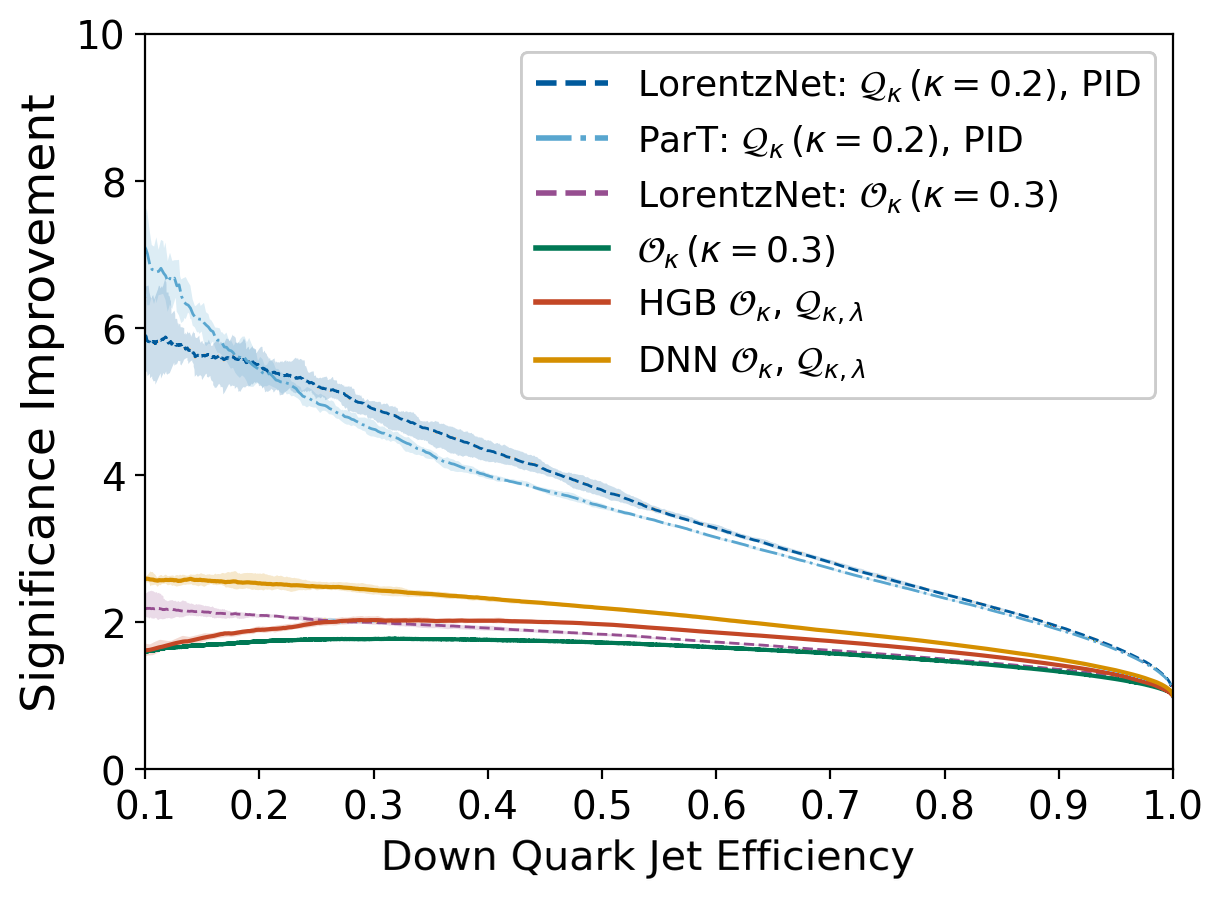}
    \label{fig:f5}
  \end{subfigure}

  \caption{\small{SIC curves for observables (top left), HGBs (top right), DNNs (bottom left), and a comparison to modern networks (bottom right) using various charge-correlated inputs. The HGB and DNN architectures combine multiple values of $\kappa$ and $\lambda$ for each curve.}}
  \label{fig:simplenetworks}
\end{figure}

The resulting performance comparisons are shown in Figure~\ref{fig:simplenetworks}, which presents SIC curves for the individual observables, the HGB combinations, and the DNN combinations. We see that $\mathcal{O}{\kappa}$ performs best among the individual observables, but once observables are combined using an HGB classifier, the best-performing configurations are those incorporating $\mathcal{Q}_{\kappa,\lambda}$ and $\mathcal{O}_\kappa$. Similar behavior is observed for the DNN combinations, with the DNN also achieving slightly better performance at low $d$-quark jet efficiencies. Overall, these results suggest that across all cases considered, the performance of these observable-based approaches remains substantially below that of the full particle-based architectures, indicating that a significant portion of the discriminating information is not captured by these low-dimensional constructions alone. While this is not surprising given the well-established performance advantages of neural-network-based classifiers over traditional observables, the size of the performance gap shows that even observables that are optimal under idealized assumptions miss a substantial amount of discriminating information once realistic effects are included.

\section{Vector Boson Classification \label{sec:wz}}

We next ask how our findings for \(u/d\) classification carry over to $W^+/W^-$ and $W^+/Z$ tagging. For brevity, we focus on binary classification, but expect our conclusions to generalize to the full three-class problem. To facilitate comparison with Ref.~\cite{Chen:2019uar}, throughout this section we restrict jets to \(p_T \in [350,450]~\mathrm{GeV}\) and follow the event generation and tagging procedure described in Section~\ref{Sec: EventGen}. We use the CNN and CNN\(^2\) architectures introduced in that work as benchmarks, replacing the RNN considered in the previous section. Our first two conclusions remain unchanged: modern networks outperform older architectures given the same information, and per-particle charge-correlated information is important for this advantage. Consistent with our third conclusion, modern networks are less sensitive to input parameterization than older architectures, although some dependence persists, particularly for certain PID encodings, even with the full datasets.

\begin{figure}[p]
  \centering
  \setlength{\abovecaptionskip}{4pt}
  \setlength{\belowcaptionskip}{0pt}

  \includegraphics[width=0.48\textwidth]{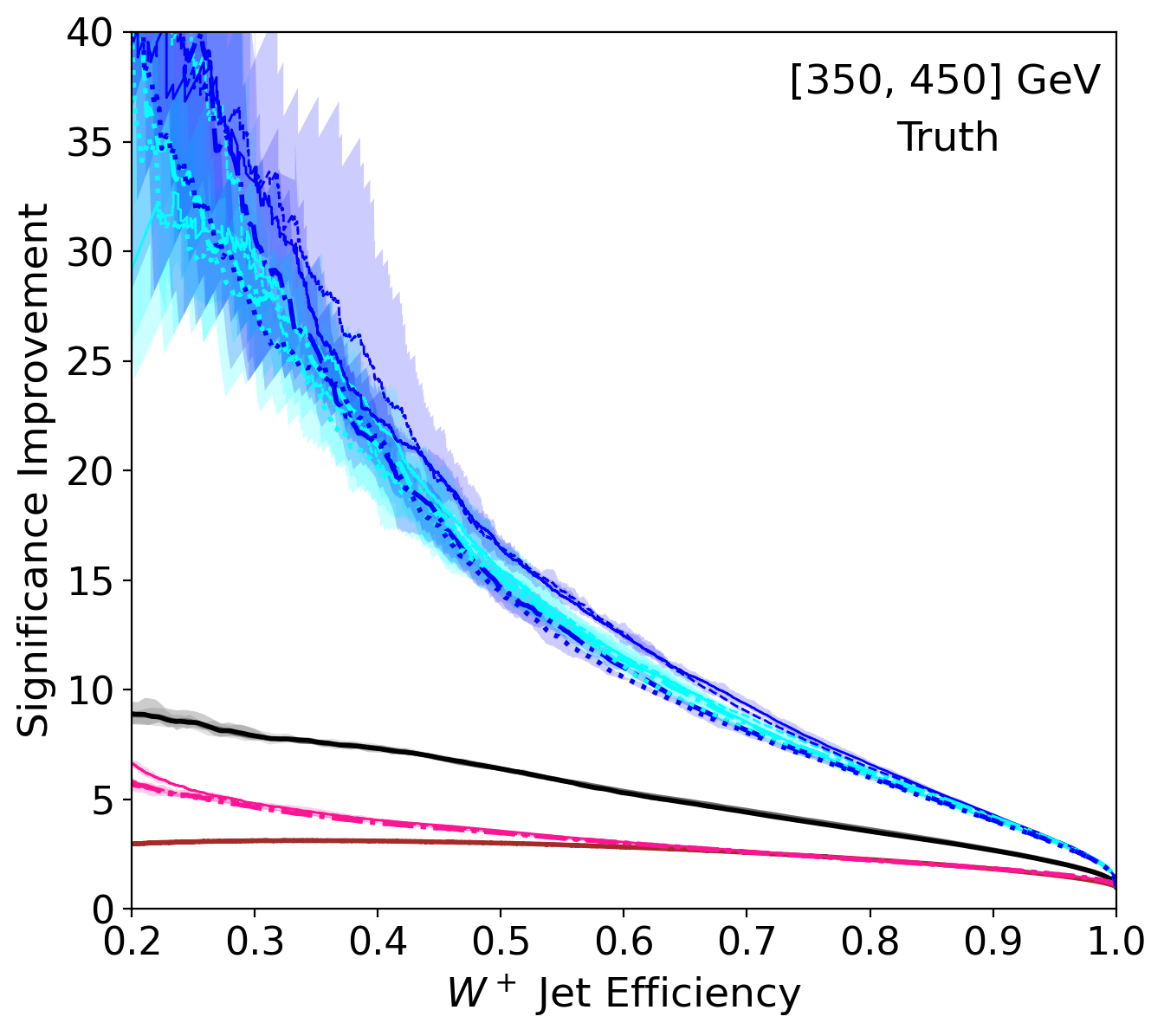}
  \hfill
  \includegraphics[width=0.48\textwidth]{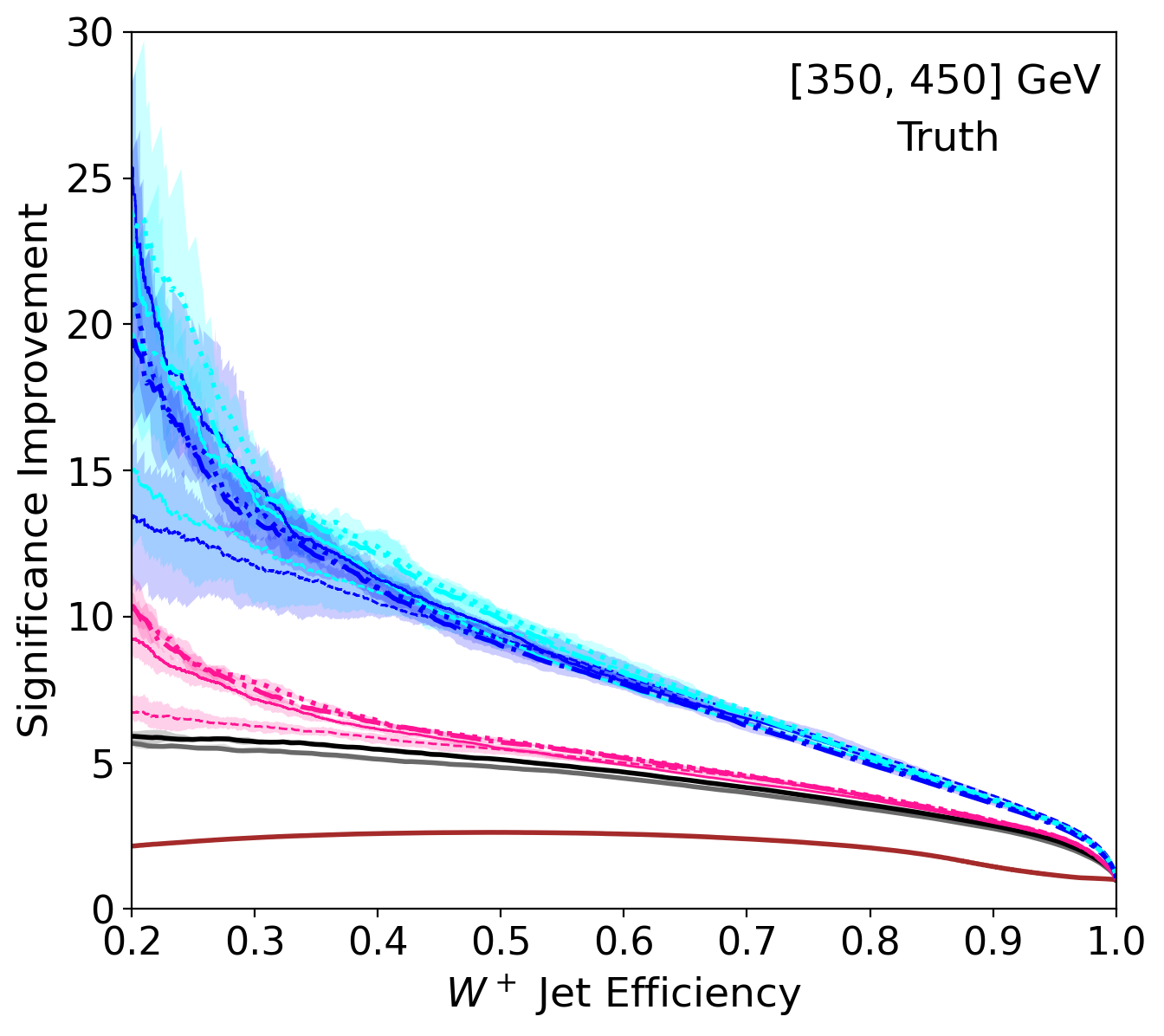}

  \par\nointerlineskip \vspace{10pt} \includegraphics[width=0.7\textwidth,trim=0 110bp 0 110bp, clip]{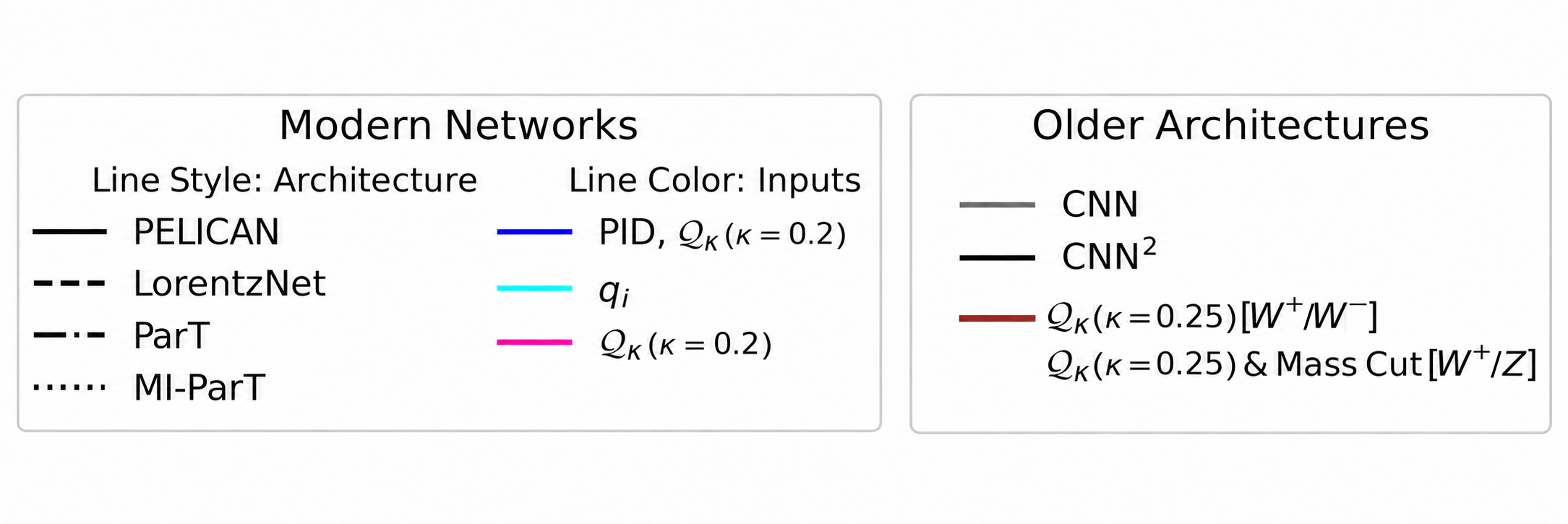}\par\vspace{10pt}

  \caption{\small
    SIC curves for $W^+/W^-$ (left) and $W^+/Z$ (right) classifiers trained on 2M MC truth jets with \(p_T \in [350,450]\) GeV. Again, modern architectures using per-particle charge-correlated inputs outperform earlier CNNs.
  }
  \label{fig:WZ_main}

  \par\vspace{25pt}

  \includegraphics[width=0.48\textwidth]{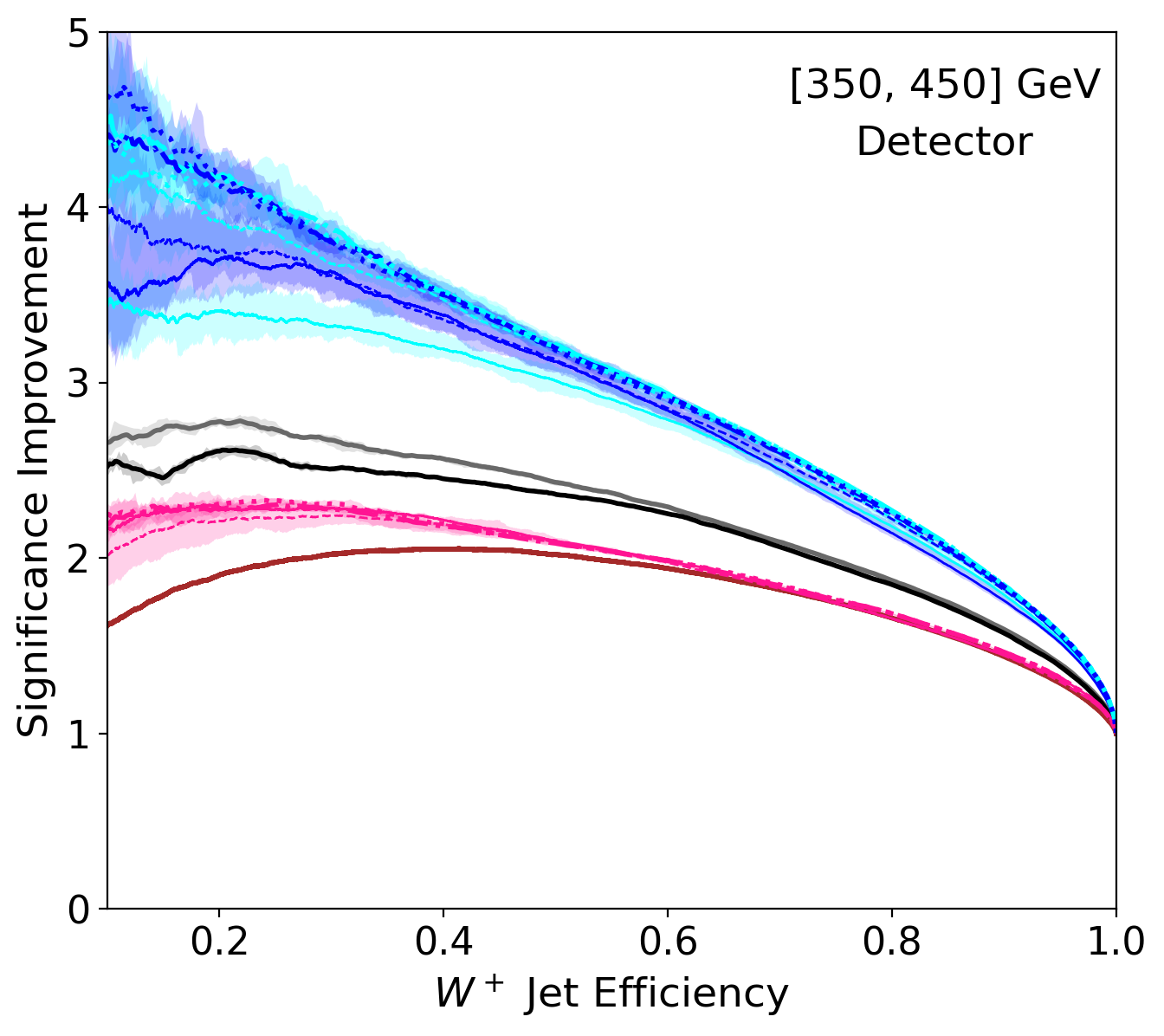}
  \hfill
  \includegraphics[width=0.48\textwidth]{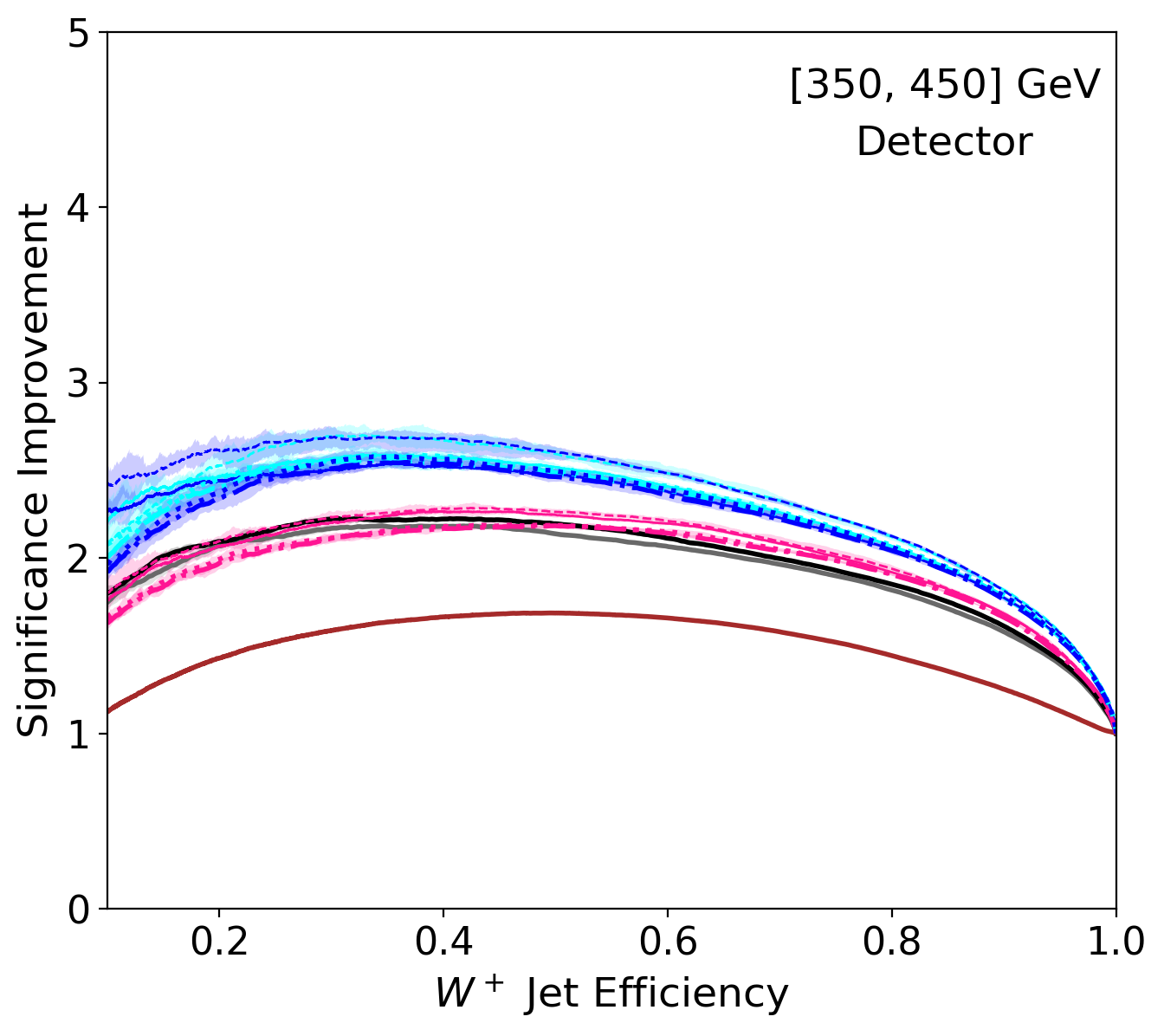}

  \par\nointerlineskip\vspace{10pt}\includegraphics[width=0.7\textwidth,trim=0 110bp 0 110bp,clip]{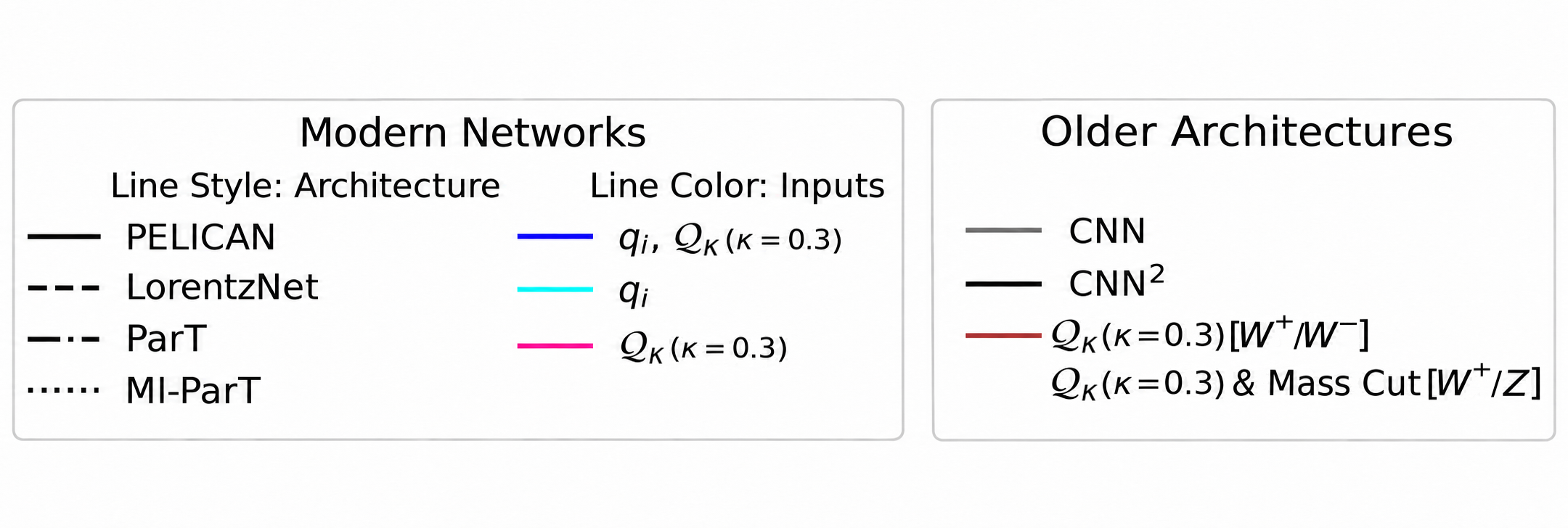}\par \vspace{10pt}

  \caption{\small
    Like Figure~\ref{fig:WZ_main}, but for DELPHES simulation with 1M total jets, particle charge replacing PID, and separately optimized $\kappa$. The trends observed for MC truth persist, but with reduced SIC.}
  \label{fig:WZ_main_det}
\end{figure}

Modern architectures outperform earlier CNN-based methods for both
$W^+/W^-$ and $W^+/Z$ classification, consistent with our first main
conclusion in Section~\ref{sec:ud}. Figures~\ref{fig:WZ_main}
and~\ref{fig:WZ_main_det} illustrate this behavior. They use
datasets of 2M MC truth jets and 1M DELPHES jets, respectively,
with $W^+/W^-$ classification shown on the left and $W^+/Z$
classification on the right. These figures are analogous to
Figures~\ref{fig:1000GeVROCSIC1}
and~\ref{fig:1000GeVROCSIC1_delphes} from the up-versus-down
quark study and adopt the same plotting conventions. Line styles
distinguish the modern architectures, while colors indicate their
input parameterizations; the observable, CNN, and CNN$^2$
benchmarks appear in brown, gray, and black, respectively.
The blue and cyan curves show the substantial gains obtained
with per-particle charge-correlated inputs over both the
observable and CNN-based benchmarks. Figure~\ref{fig:WZ_main_det} shows that, as in the up-versus-down
quark study, this advantage persists with DELPHES detector
simulation, although the overall significance improvement
is reduced relative to MC truth.

The modern architectures again exhibit broadly similar performance,
particularly at high jet efficiency, where results are
expected to be most reliable. For $W^+$-vs-$W^-$ classification, their
performance is comparable for MC truth, although PELICAN performs
slightly worse than the other networks with DELPHES simulation. For $W^+/Z$
classification, LorentzNet performs marginally worse than the other
architectures for MC truth but modestly better for detector
simulation. Taken together, these results indicate that no modern
architecture consistently dominates these tagging tasks; the
best-performing network depends on the classification problem
and simulation details.

From the same figures, we can see that per-particle charge information
remains essential for achieving strong classification performance.
For every architecture, the curves corresponding to networks without
per-particle charge information (pink) lie below those which include
it (blue), demonstrating that charge-sensitive per-particle information
provides a substantial improvement in performance. Unlike in the up-versus-down and $W^+/W^-$ cases, however, modern networks using only constituent
kinematics and overall jet charge can outperform earlier CNNs
with per-particle charge information for $W^+/Z$ classification.
Although this behavior differs from the previous cases, it should not be surprising because $W$ and $Z$ jets have different kinematic
distributions, providing discriminating information beyond charge.
Indeed, modern networks using kinematic inputs alone perform nearly
as well as the charge-aware CNNs, and we have checked that combining a kinematics-only
network's output with the jet charge observable using a BDT
reproduces the performance of the corresponding pink curve.
These results indicate that, for $W^+/Z$ classification, the advantage
of the pink curves over both the jet-charge-plus-mass baseline and
the earlier CNNs arises from more effective use of the kinematic
differences between $W$ and $Z$ jets.

\begin{figure}[p]
\centering
  \begin{subfigure}[b]{0.33\textwidth}
    \includegraphics[width=\textwidth]{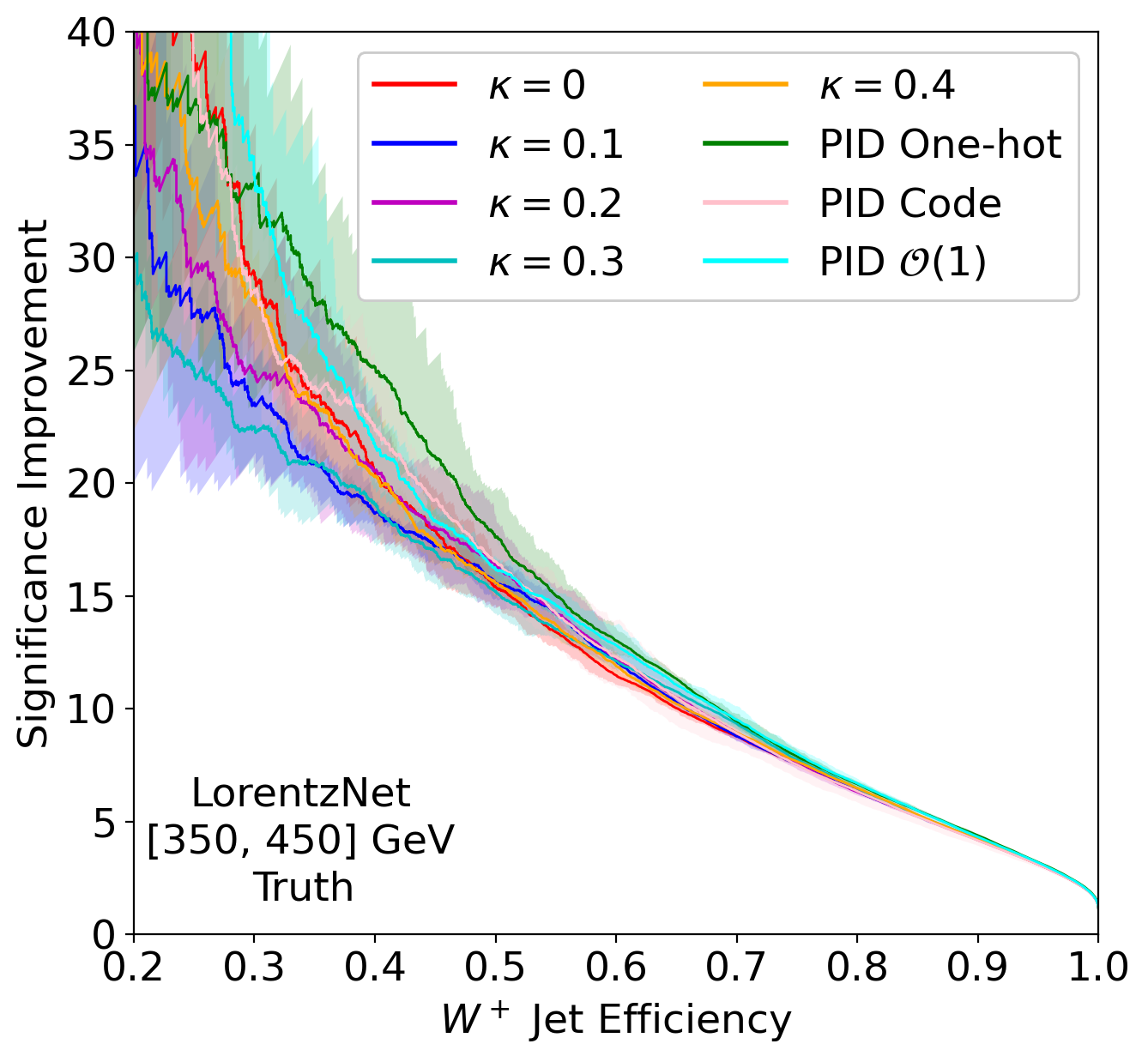}
    \label{fig:f6}
  \end{subfigure}
  \begin{subfigure}[b]{0.33\textwidth}
    \includegraphics[width=\textwidth]{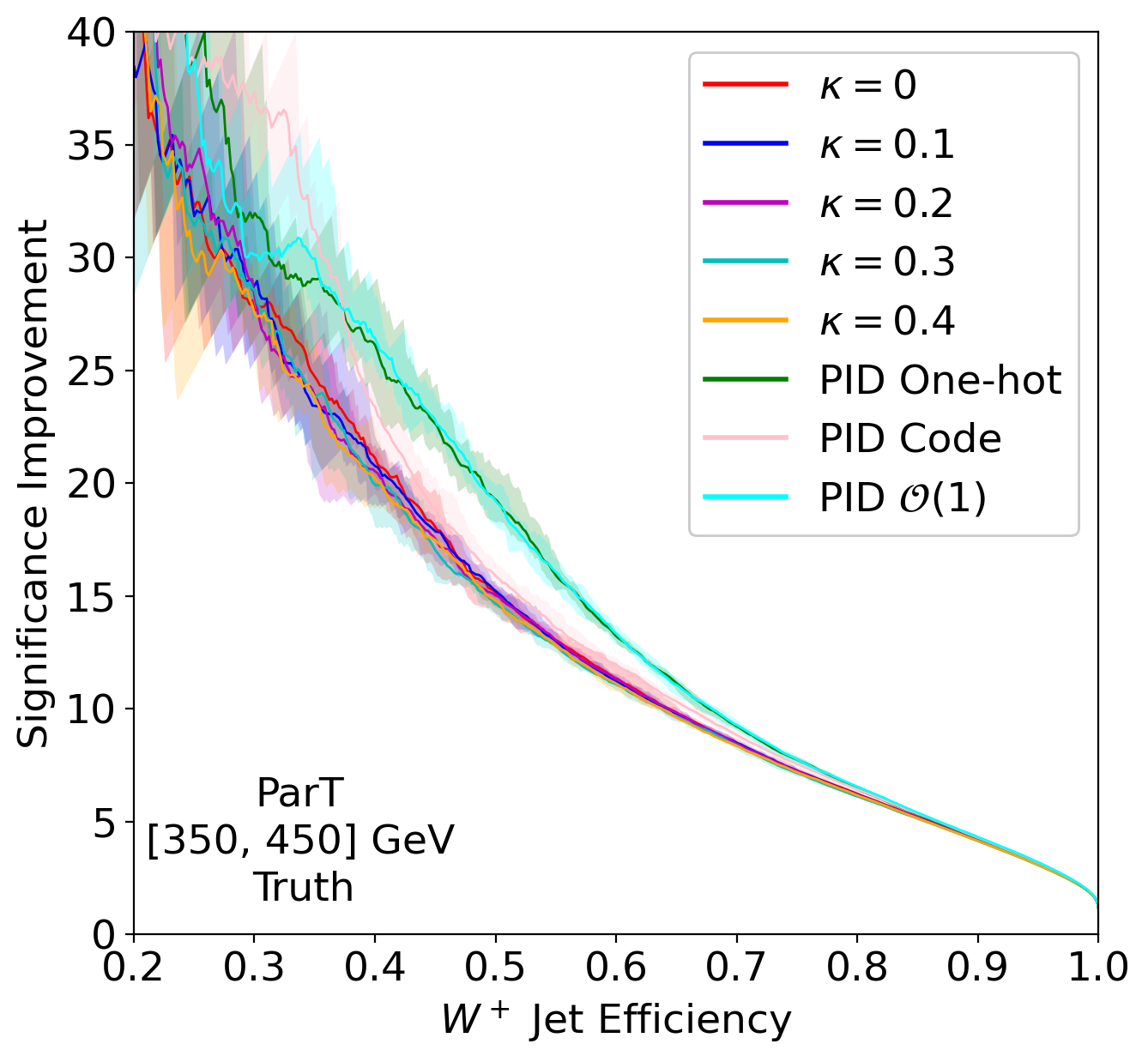}
    \label{fig:f7}
  \end{subfigure}
    \begin{subfigure}[b]{0.33\textwidth}
    \includegraphics[width=\textwidth]{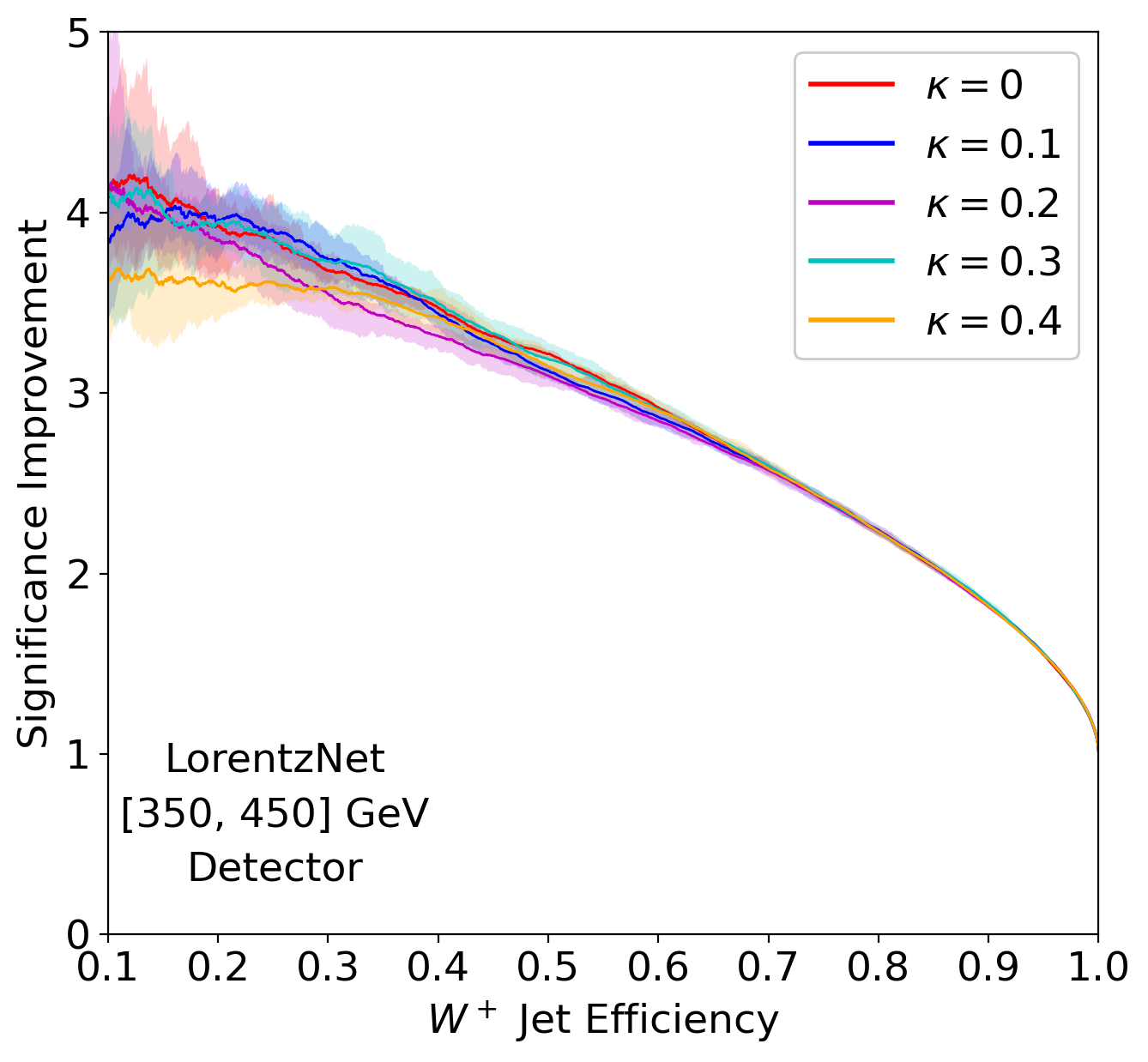}
    \label{fig:f8}
  \end{subfigure}
      \begin{subfigure}[b]{0.33\textwidth}
    \includegraphics[width=\textwidth]{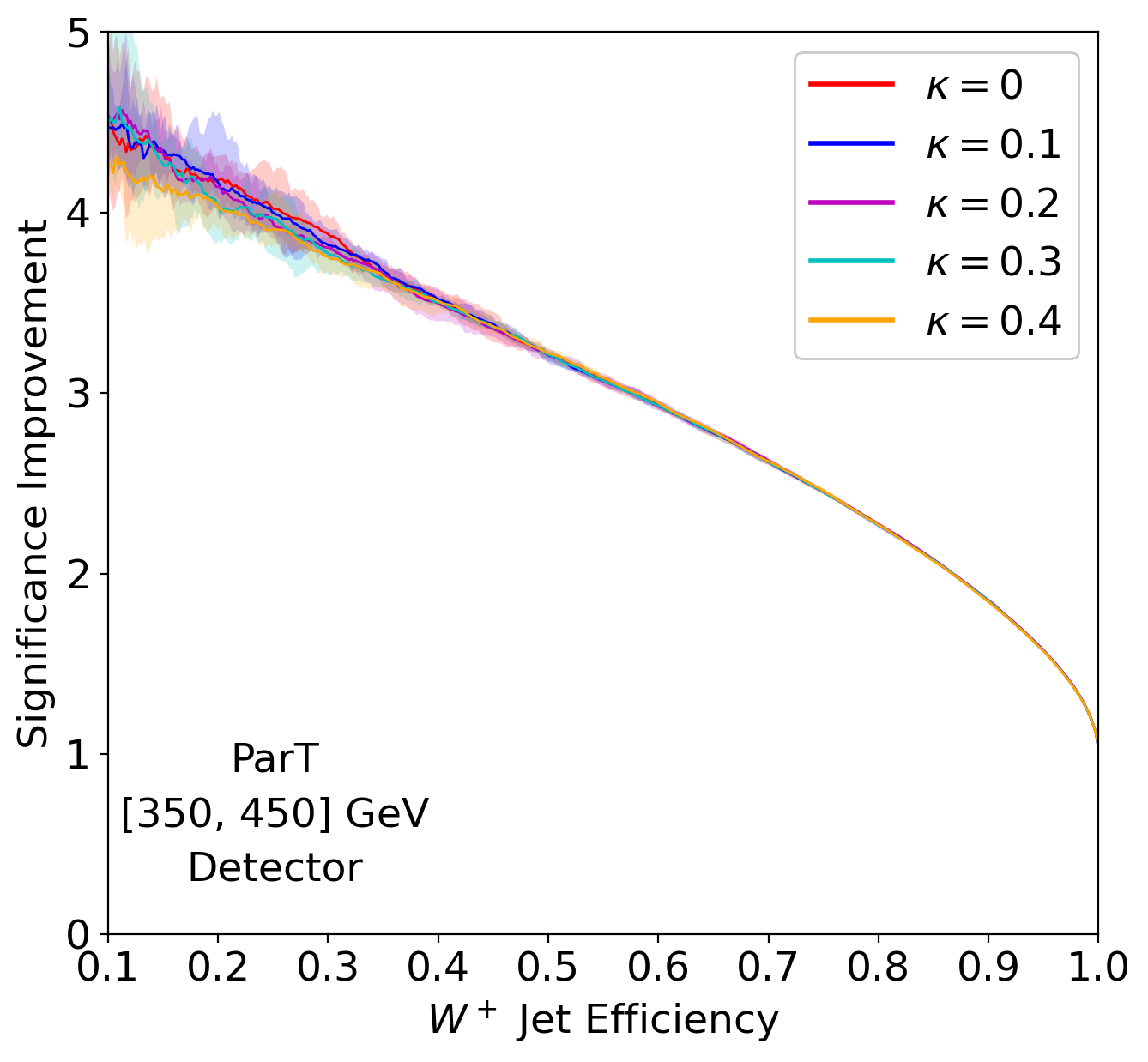}
    \label{fig:f9}
  \end{subfigure}

  \begin{subfigure}[b]{0.33\textwidth}
    \includegraphics[width=\textwidth]{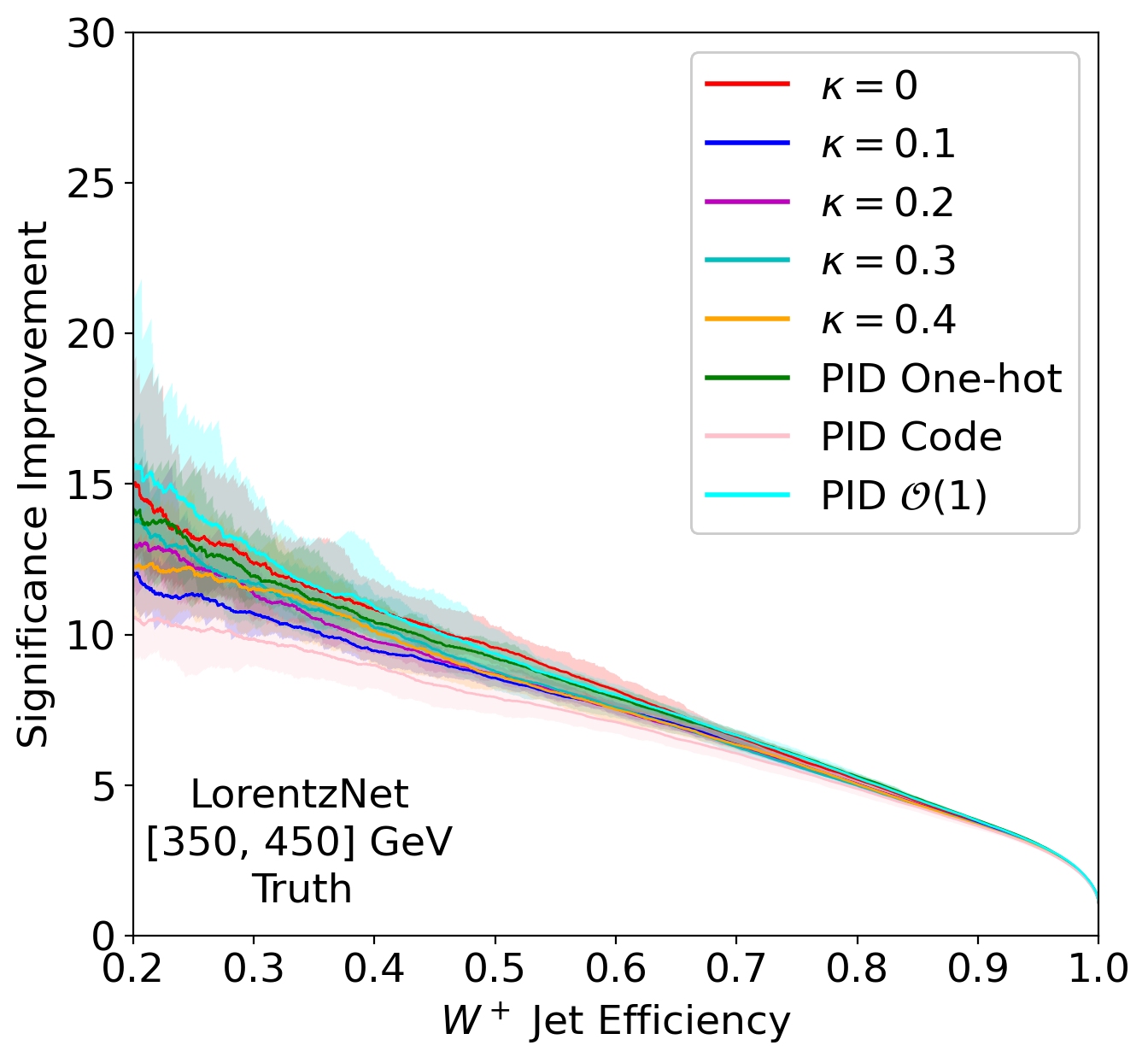}
    \label{fig:f10}
  \end{subfigure}
  \begin{subfigure}[b]{0.33\textwidth}
    \includegraphics[width=\textwidth]{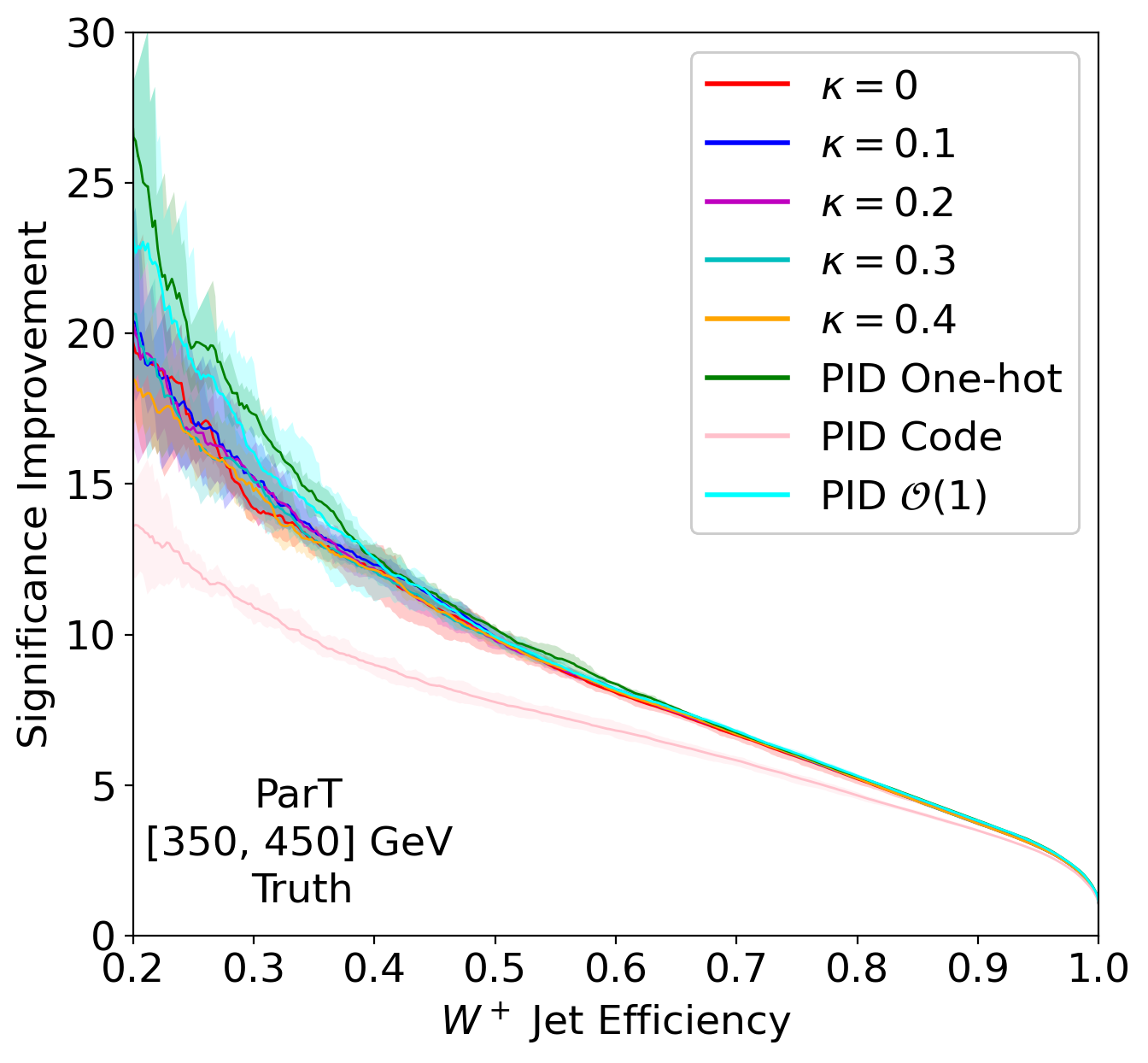}
    \label{fig:f11}
    \end{subfigure}
      \begin{subfigure}[b]{0.33\textwidth}
    \includegraphics[width=\textwidth]{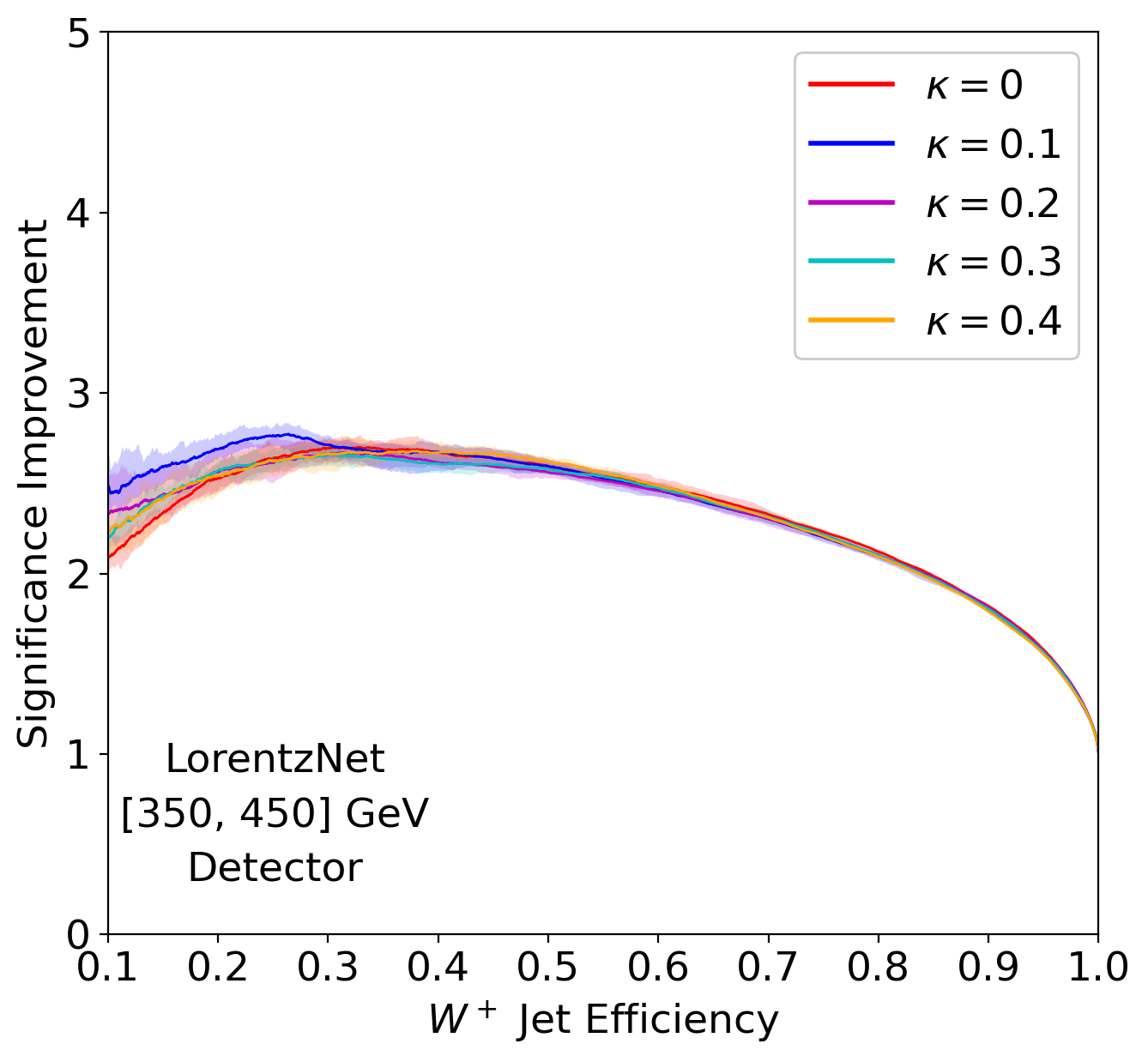}
    \label{fig:f12}
  \end{subfigure}
  \begin{subfigure}[b]{0.33\textwidth}
    \includegraphics[width=\textwidth]{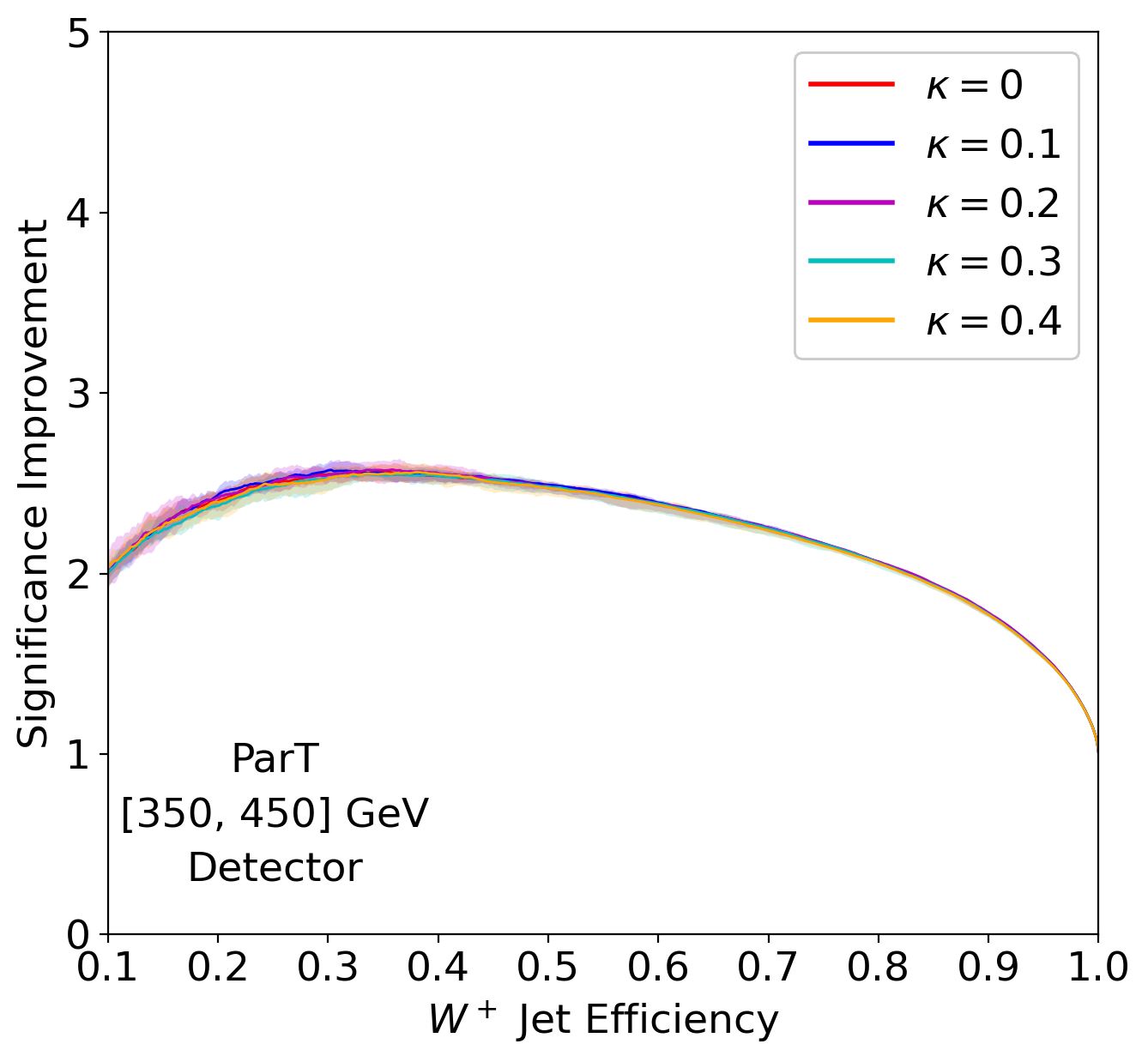}
    \label{fig:f13}
  \end{subfigure}

    \vspace{-4mm}
  \caption{\small{Dependence on input parameterization for LorentzNet (left) and ParT (right), using 2M MC truth jets (first and third rows) and 1M DELPHES detector simulation jets (second and fourth rows). The top two rows show $W^+/W^-$ classification, and the bottom two show $W^+/Z$ classification. Standard kinematic inputs are supplemented with either per-particle jet charge $Q_\kappa^i$ or, for MC truth, one of the indicated PID encodings. Both networks show little dependence on $\kappa$, but remain sensitive to certain PID encodings.}}
  \label{fig:WZ_W_full_dataset_main}
\end{figure}

\begin{figure}[p]
\centering
  \begin{subfigure}[b]{0.33\textwidth}
    \includegraphics[width=\textwidth]{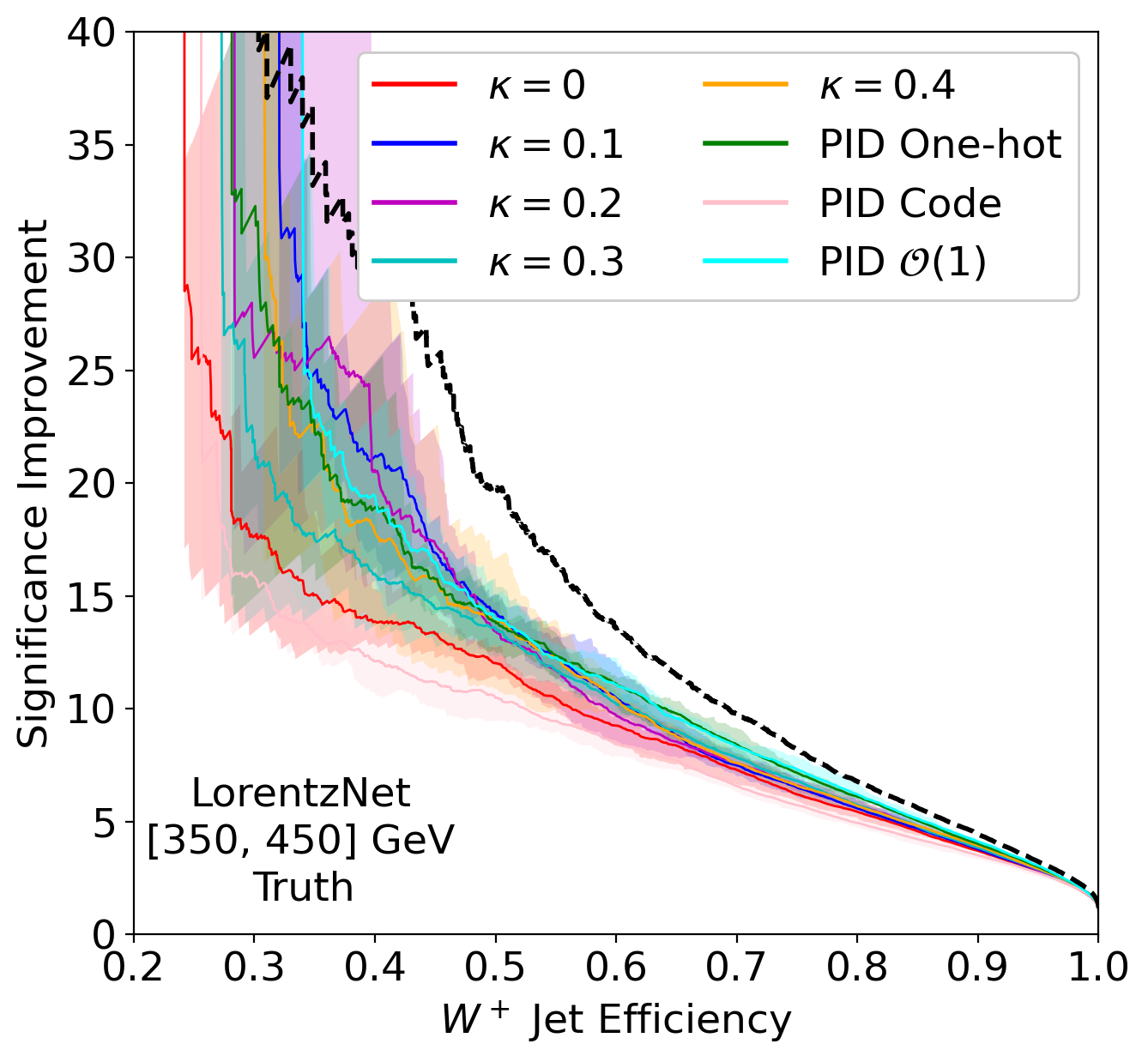}
    \label{fig:f6}
  \end{subfigure}
  \begin{subfigure}[b]{0.33\textwidth}
    \includegraphics[width=\textwidth]{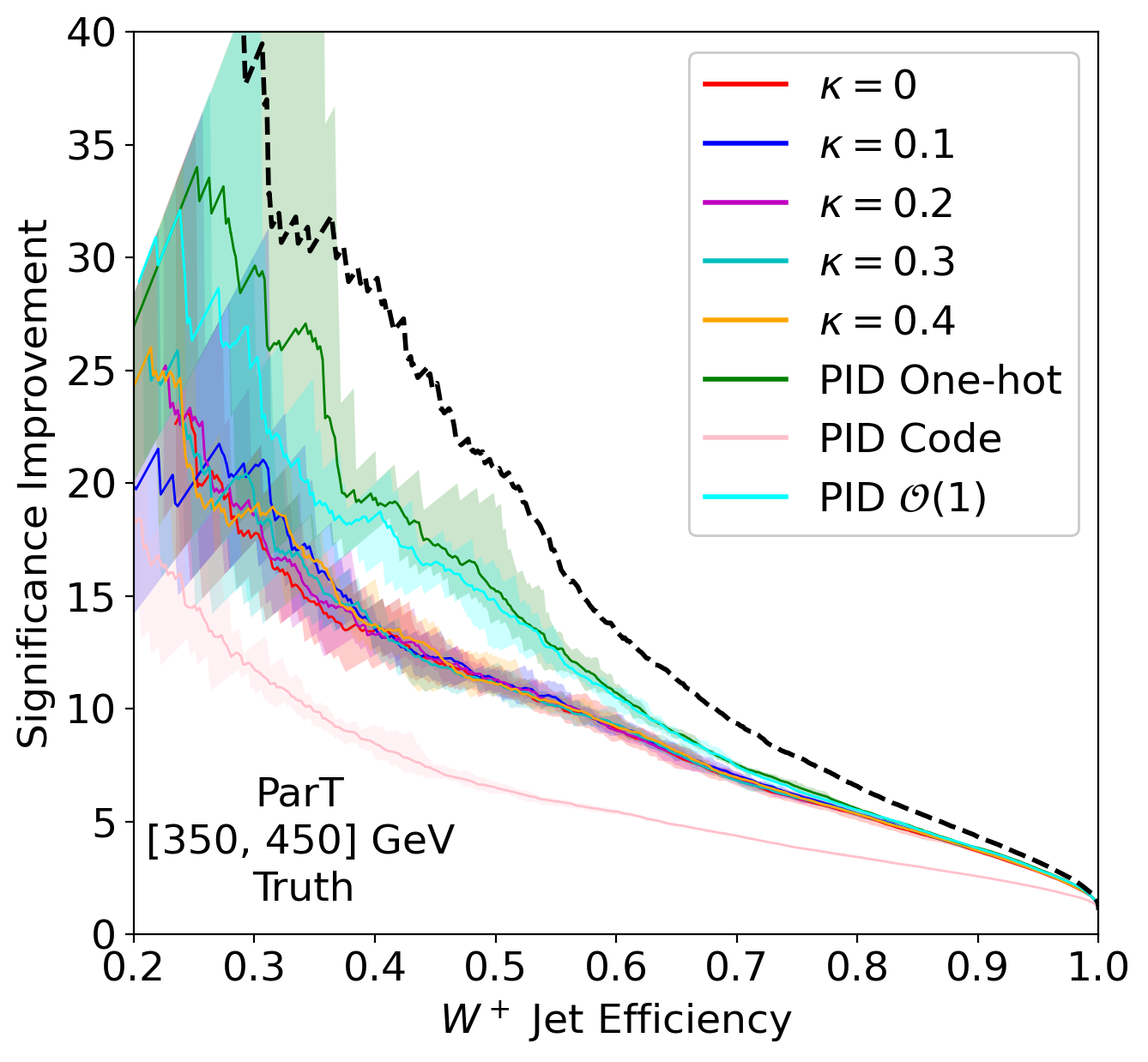}
    \label{fig:f7}
  \end{subfigure}
    \begin{subfigure}[b]{0.33\textwidth}
    \includegraphics[width=\textwidth]{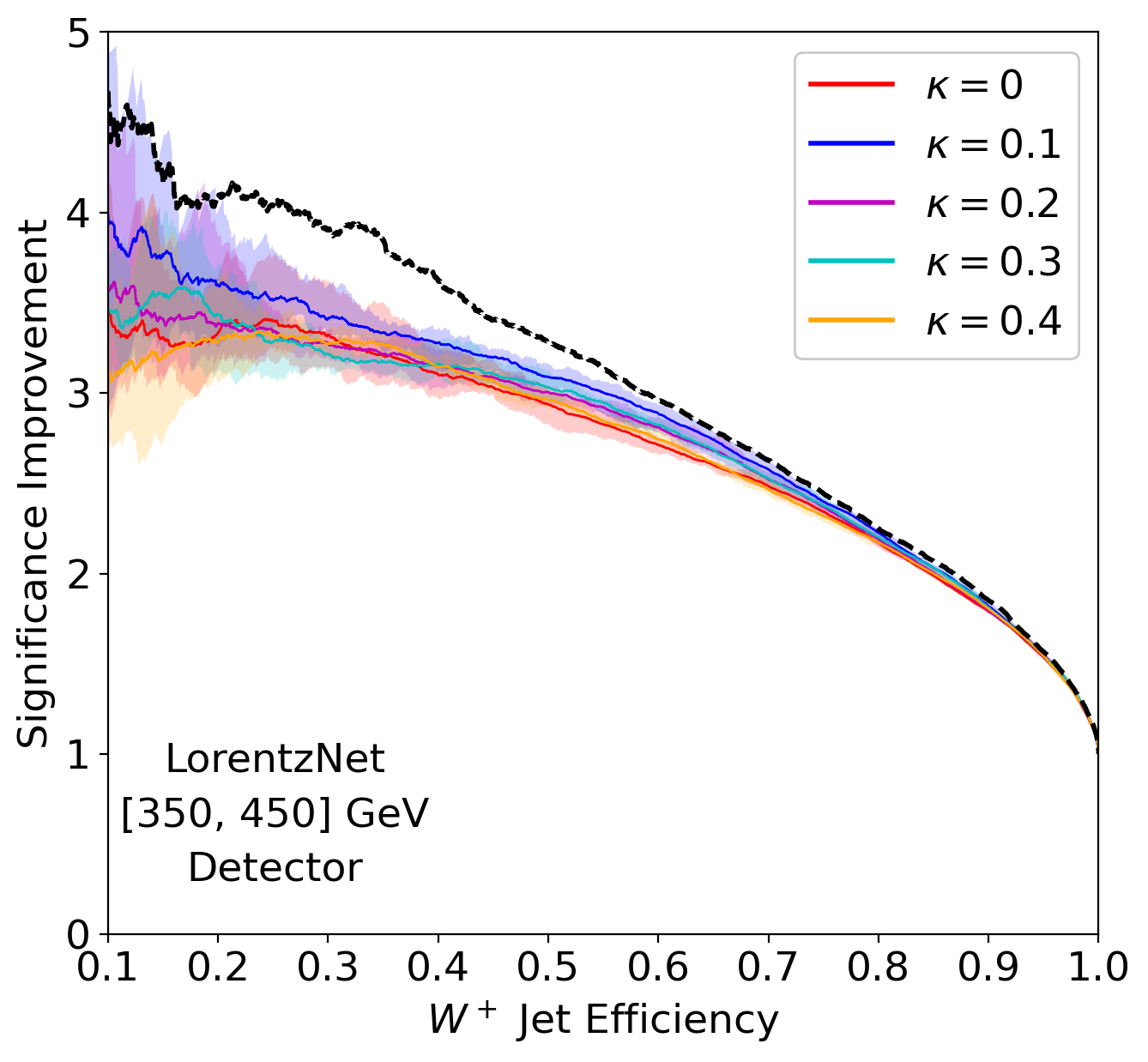}
    \label{fig:f8}
  \end{subfigure}
      \begin{subfigure}[b]{0.33\textwidth}
    \includegraphics[width=\textwidth]{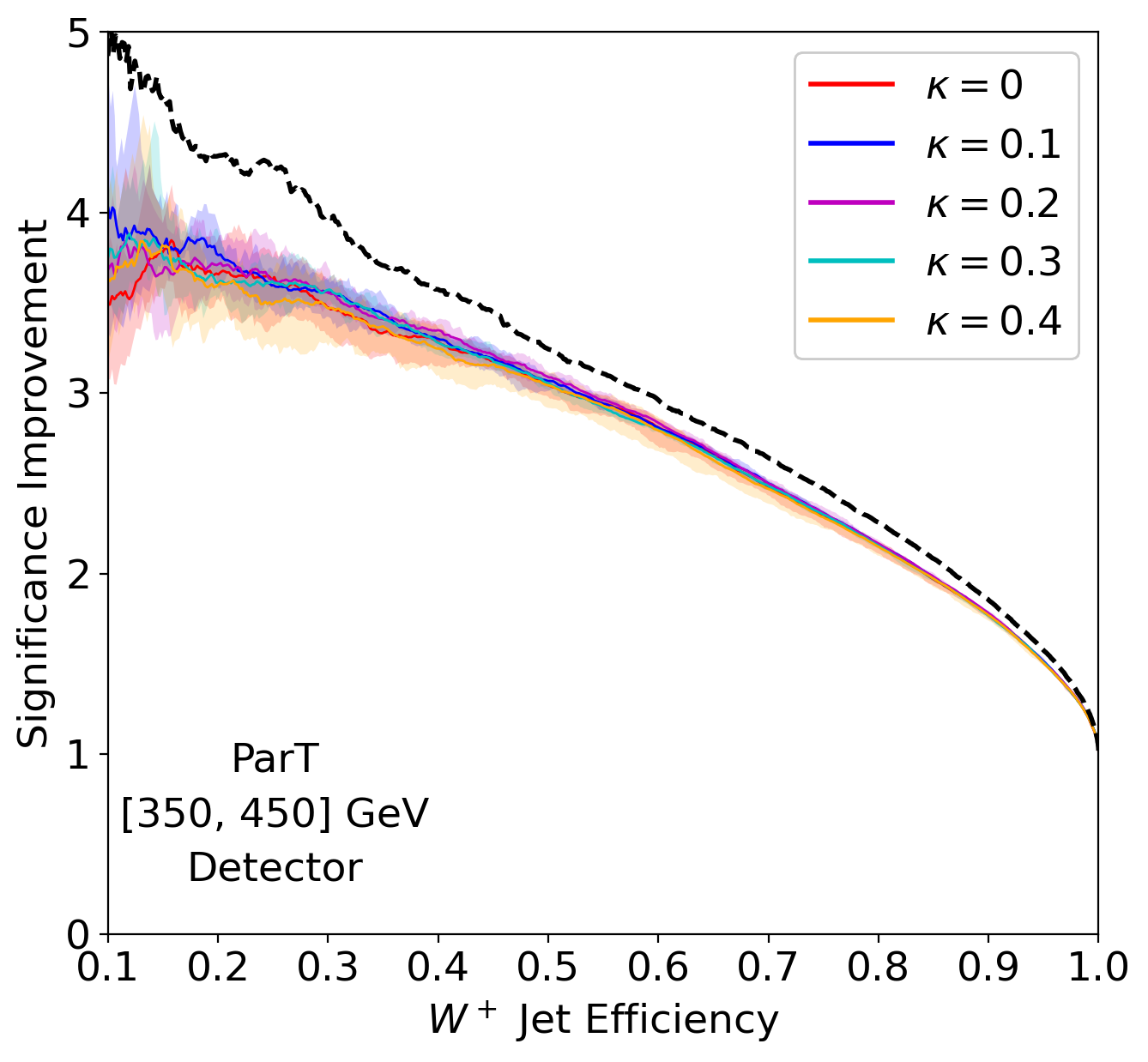}
    \label{fig:f9}
  \end{subfigure}

  \begin{subfigure}[b]{0.33\textwidth}
    \includegraphics[width=\textwidth]{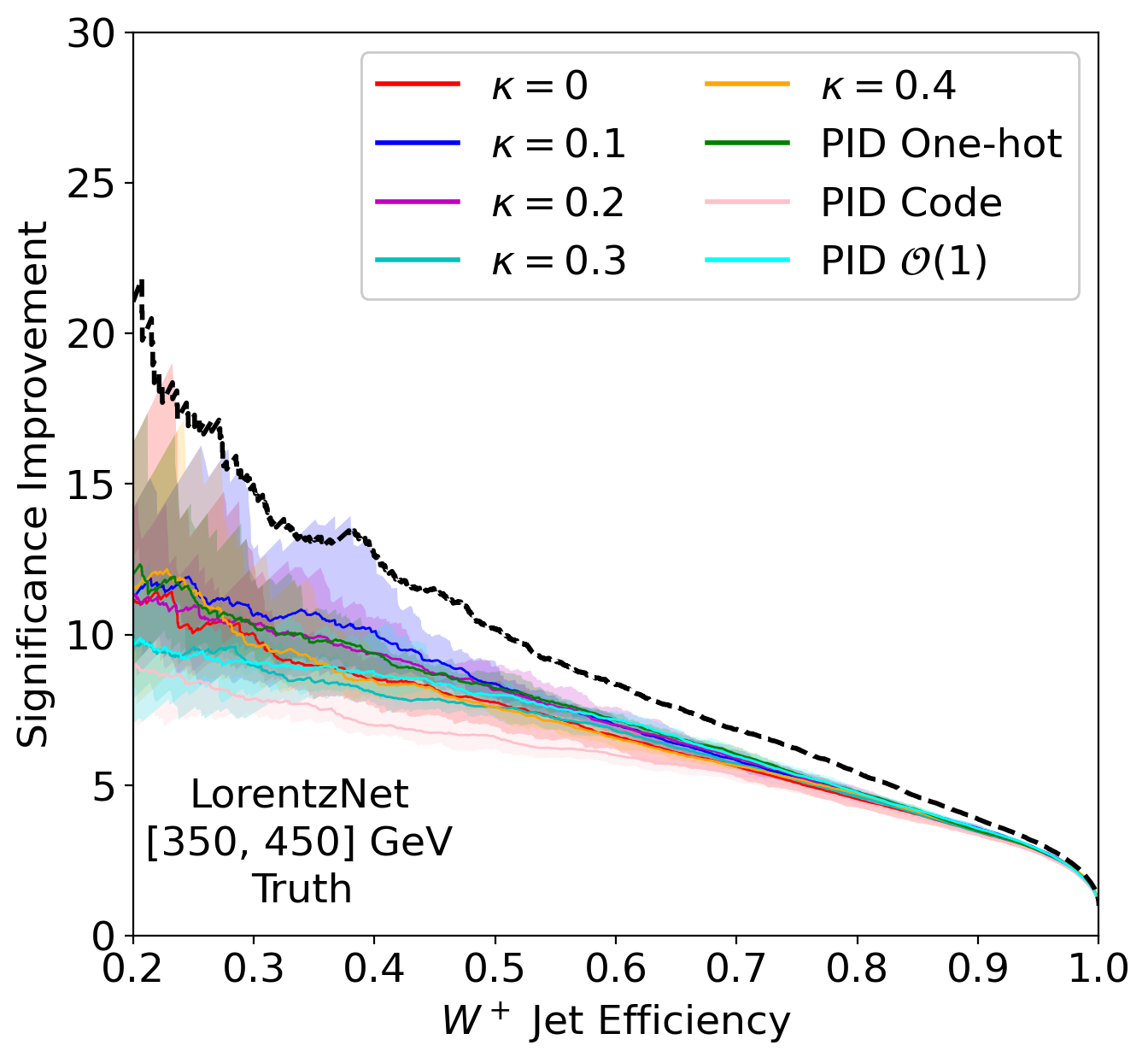}
    \label{fig:f10}
  \end{subfigure}
  \begin{subfigure}[b]{0.33\textwidth}
    \includegraphics[width=\textwidth]{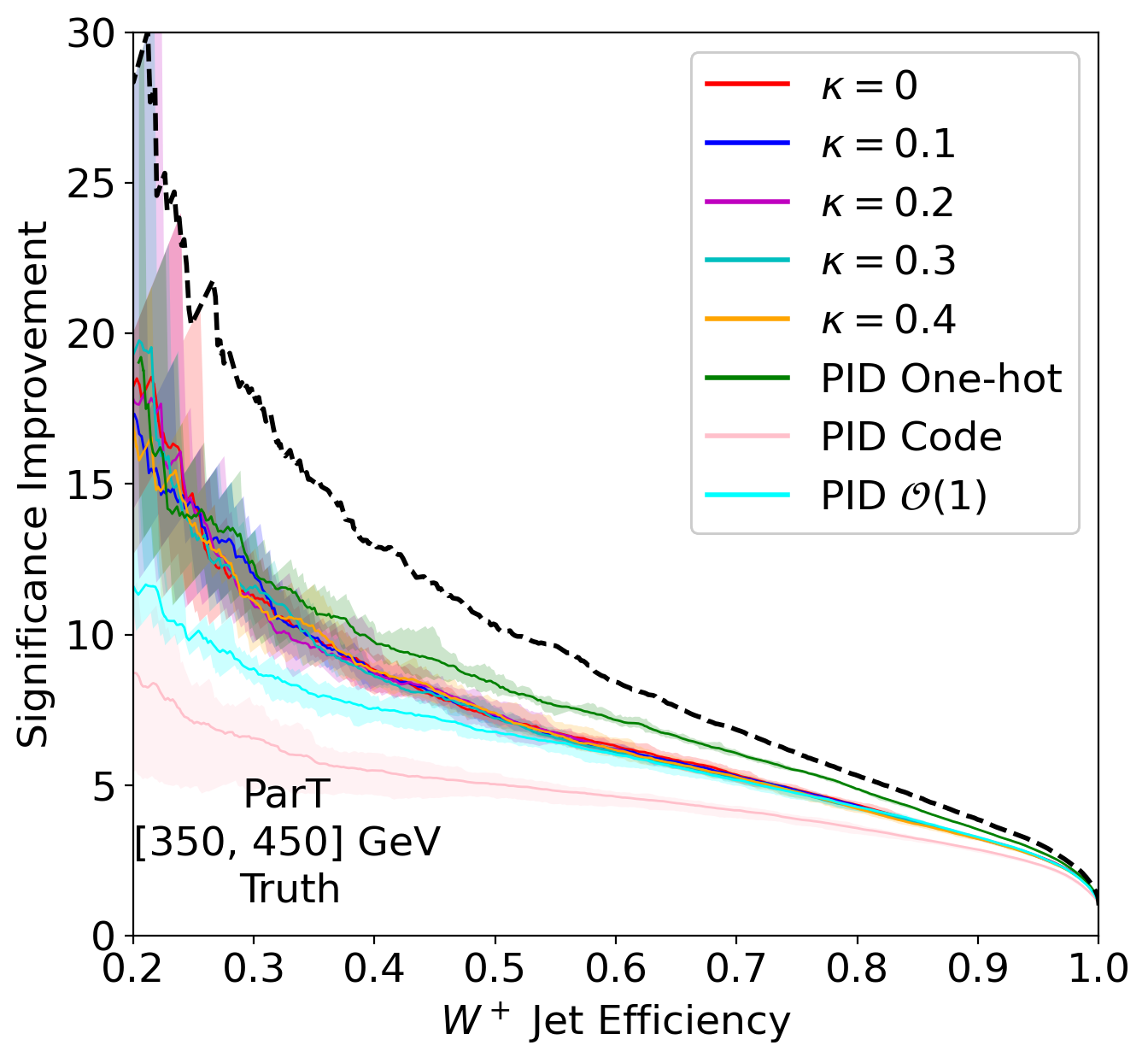}
    \label{fig:f11}
    \end{subfigure}
      \begin{subfigure}[b]{0.33\textwidth}
    \includegraphics[width=\textwidth]{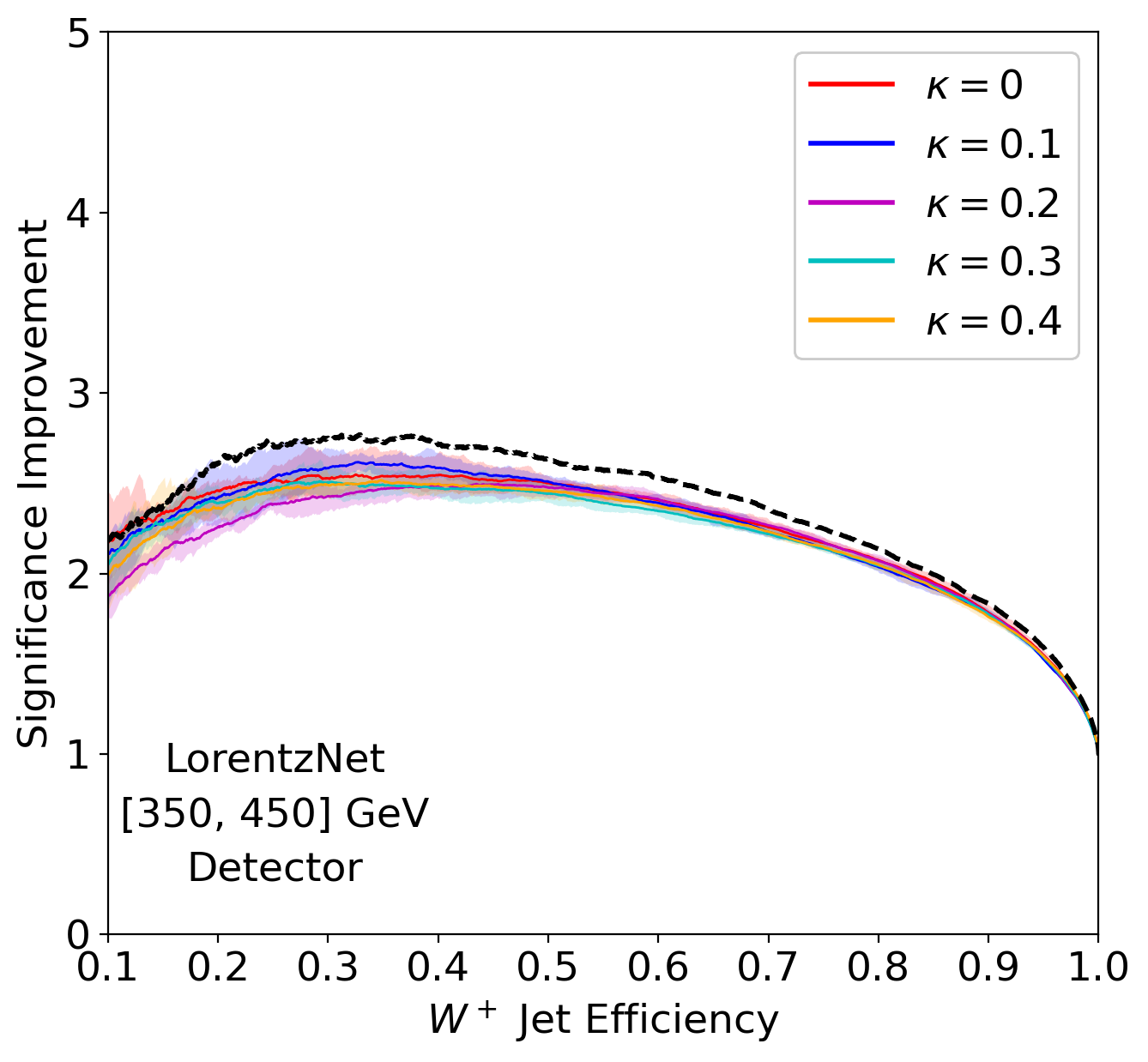}
    \label{fig:f12}
  \end{subfigure}
  \begin{subfigure}[b]{0.33\textwidth}
    \includegraphics[width=\textwidth]{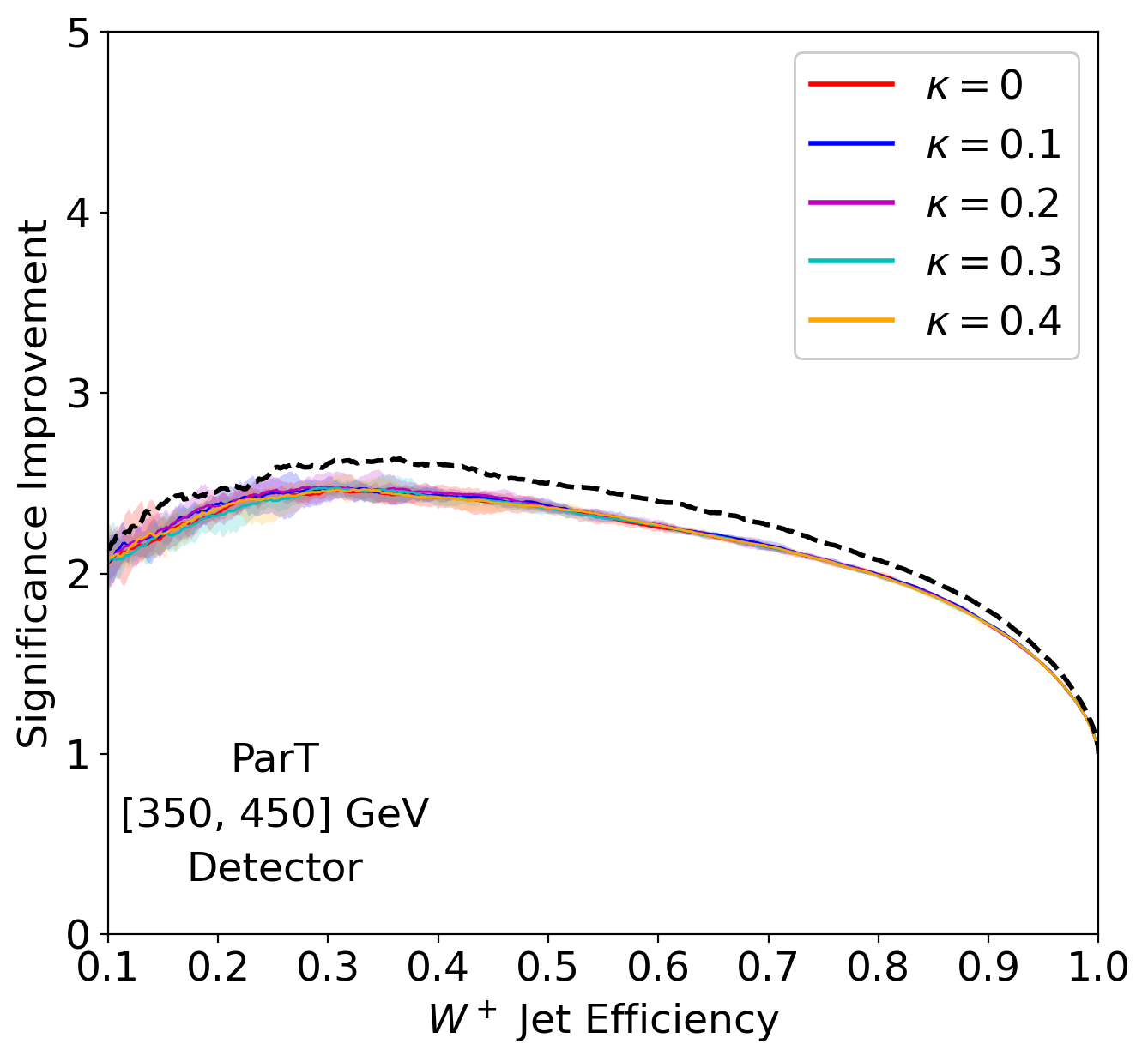}
    \label{fig:f13}
  \end{subfigure}

    \vspace{-4mm}
  \caption{\small{Dependence on input parameterization for LorentzNet (left) and ParT (right), as in Figure~\ref{fig:WZ_W_full_dataset_main}, but using reduced datasets of 400,000 jets. The top two rows show $W^+/W^-$ classification, and the bottom two show $W^+/Z$ classification. Black dashed lines show the best-performing configuration of each network trained on the corresponding larger dataset. Performance remains largely insensitive to $\kappa$, except for LorentzNet in $W^+/W^-$ classification, while sensitivity to certain PID encodings persists.} }
  \label{fig:WZ_W_small_dataset_main}
\end{figure}

Our third main conclusion concerns sensitivity to input
parameterization, explored in Figures~\ref{fig:WZ_W_full_dataset_main}
and~\ref{fig:WZ_W_small_dataset_main}. The former uses the full
datasets of 2M MC truth jets and 1M DELPHES jets, while the latter
uses reduced datasets of 400k jets. Both figures show LorentzNet
on the left and ParT on the right. The top two rows present
$W^+/W^-$ classification for MC truth and DELPHES simulation,
respectively, and the bottom two show the corresponding
$W^+/Z$ results. Both architectures again show some sensitivity to the PID
encoding. ParT remains largely insensitive to $\kappa$, while
LorentzNet exhibits residual dependence for MC truth, most
clearly with the smaller dataset. This dependence weakens but
does not disappear with the full dataset, suggesting that
additional data might reduce it further. We do not pursue
this possibility because of the computational cost.
The smaller datasets also generally yield poorer classification
performance, as expected.

\begin{table}[!tbp]
\centering
\resizebox{\textwidth}{!}{%
\begin{tabular}{c|c|c}
\toprule
& MC Truth & DELPHES \\
\midrule

$W^+/W^-$
&
\begin{tabular}{cccc}
Method & Inputs & $R_{50}$ & AUC \\
\hline
Cut-based
& $\mathcal{Q}_{\kappa=0.25}$ & 35.90 & 0.9153 \\
HGB
& $\mathcal{Q}_{\kappa}$ & 39.95 & 0.9222 \\
CNN
& $\sum\limits_{i \in \text{pixel}} \mathcal{Q}_{\kappa=0.15}^{i}$
& 163.3 & 0.9614 \\
CNN$^2$
& $\sum\limits_{i \in \text{pixel}} \mathcal{Q}_{\kappa=0.15}^{i}$
& 163.3 & 0.9606 \\
LorentzNet & $q_i$ & 943.5 & 0.9827 \\
PELICAN   & $q_i$ & 944.7 & 0.9820 \\
ParT      & $q_i$ & 914.2 & 0.9825 \\
MIParT   & $q_i$ & 910.5 & 0.9820 \\
\end{tabular}
&
\begin{tabular}{cccc}
Method & Inputs & $R_{50}$ & AUC \\
\hline
Cut-based
& $\mathcal{Q}_{\kappa=0.30}$ & 16.32 & 0.8628 \\
HGB
& $\mathcal{Q}_{\kappa}$ & 16.27 & 0.8639 \\
CNN
& $\sum\limits_{i \in \text{pixel}} \mathcal{Q}_{\kappa=0.15}^{i}$
& 23.67 & 0.8906 \\
CNN$^2$
& $\sum\limits_{i \in \text{pixel}} \mathcal{Q}_{\kappa=0.15}^{i}$
& 22.36 & 0.8874 \\
LorentzNet & $q_i$ & 41.38 & 0.9180 \\
PELICAN   & $q_i$ & 36.22 & 0.9146 \\
ParT      & $q_i$ & 41.41 & 0.9202 \\
MIParT   & $q_i$ & 41.10 & 0.9201 \\
\end{tabular}
\\
\midrule

$W^+/Z$
&
\begin{tabular}{cccc}
Method & Inputs & $R_{50}$ & AUC \\
\hline
Cut-based
& $\mathcal{Q}_{\kappa=0.25},\,m_J$ & 27.38 & 0.8789 \\
HGB
& $\mathcal{Q}_{\kappa},\,m_J$ & 38.30 & 0.9129 \\
CNN
& $\sum\limits_{i \in \text{pixel}} \mathcal{Q}_{\kappa=0.15}^{i}$
& 93.46 & 0.9590 \\
CNN$^2$
& $\sum\limits_{i \in \text{pixel}} \mathcal{Q}_{\kappa=0.15}^{i}$
& 104.5 & 0.9623 \\
LorentzNet & $q_i$ & 364.0 & 0.9789 \\
PELICAN   & $q_i$ & 337.9 & 0.9780 \\
ParT      & $q_i$ & 390.6 & 0.9785 \\
MIParT   & $q_i$ & 403.9 & 0.9789 \\
\end{tabular}
&
\begin{tabular}{cccc}
Method & Inputs & $R_{50}$ & AUC \\
\hline
Cut-based
& $\mathcal{Q}_{\kappa=0.30},\,m_J$ & 11.38 & 0.8195 \\
HGB
& $\mathcal{Q}_{\kappa},\,m_J$ & 12.93 & 0.8442 \\
CNN
& $\sum\limits_{i \in \text{pixel}} \mathcal{Q}_{\kappa=0.15}^{i}$
& 18.30 & 0.8817 \\
CNN$^2$
& $\sum\limits_{i \in \text{pixel}} \mathcal{Q}_{\kappa=0.15}^{i}$
& 19.30 & 0.8856 \\
LorentzNet & $q_i$ & 26.90 & 0.9105 \\
PELICAN   & $q_i$ & 25.38 & 0.9061 \\
ParT      & $q_i$ & 24.73 & 0.9058 \\
MIParT   & $q_i$ & 25.02 & 0.9067 \\
\end{tabular}
\\
\bottomrule
\end{tabular}%
}

\caption{\small
Comparison of $W^+/W^-$ and $W^+/Z$ tagging performance for 2M MC truth and 1M DELPHES jets using the $R_{50}$ and AUC as metrics. 
}
\label{tab:wpm-wz-metrics}
\vspace{-3pt}
\end{table}

Finally, for completeness we conclude this subsection with numerical
results in Table~\ref{tab:wpm-wz-metrics}, reporting AUC and $R_{50}$
for one input configuration of each network for both MC truth and
DELPHES detector simulation. These results further support the
broadly comparable performance of the four modern architectures
for $W^+/W^-$ and $W^+/Z$ classification.

\vspace{-3mm}
\section{Conclusion}
\label{sec:conclusion}
\vspace{-1mm}

In this work, we have studied the classification of kinematically similar jets which differ primarily through charge-correlated information, including both up- versus down-quark initiated jets and hadronically decaying electroweak boson jets. These examples provide useful stress tests for modern taggers, since the discriminating information is encoded in subtle patterns in constituent charges and kinematics and is only partially captured by traditional jet-charge observables. We draw three main conclusions from our results. First, transformer and equivariant architectures substantially outperform traditional observable-based jet-charge taggers and previously proposed CNN- and RNN-based approaches. This advantage persists for both MC truth and DELPHES detector simulation, although detector effects substantially reduce the overall significance improvement. Second, achieving these gains requires per-particle charge-correlated information. Providing only per-jet observables does not yield the same improvement, indicating that a significant fraction of the useful information lies in correlations among individual constituents rather than in any single low-dimensional summary statistic. Third, given sufficiently large training datasets, modern architectures are largely insensitive to the precise parameterization of the charge input. Their performance does not noticeably depend on \(\kappa\), although certain PID encodings are more difficult for these architectures to effectively utilize. This robustness contrasts with earlier approaches, whose performance depended much more strongly on the choice of input parameterization.

To ascertain the robustness of these conclusions, we examined detector effects alongside variations in jet transverse momentum, per-constituent \(p_T\) thresholds, training dataset size, and network hyperparameters. While the detailed performance depends on these choices, the overall qualitative picture does not. As expected, performance improves at larger jet $p_T$, where jets contain more reconstructed constituents, and degrades when soft constituents are removed or detector simulation is included. Nevertheless, the central picture remains unchanged: per-particle charge information is essential, and transformer and equivariant architectures retain a clear advantage over older baselines.

Finally, we compared modern jet taggers with interpretable combinations of charge-sensitive observables, including \(p_T\)-weighted jet charge \(\mathcal{Q}_\kappa\), distance-dependent jet charge \(\mathcal{Q}_{\kappa,\lambda}\), multiplicity \(\mathcal{N}\), and \(\mathcal{O}_\kappa\). While combining these observables improves over any single variable, their performance still falls substantially short of state-of-the-art taggers. The remaining performance gap indicates that modern taggers exploit structure not captured by the low-dimensional jet-charge summary statistics.

Beyond its implications for charge-sensitive jet classification, this study also contributes to the literature comparing equivariant and non-equivariant architectures. We find comparable performance for both types of networks, but substantially higher training costs for the equivariant models. Therefore, our results favor the non-equivariant architectures for these tasks, as the additional training cost of the equivariant models is not accompanied by a consistent improvement in classification performance. Additionally, our study provides an example of controlled symmetry breaking in Lorentz-equivariant networks through inputs such as \(p_T\)-weighted jet charge, which are not invariant under the full Lorentz group. We find comparable performance with and without these symmetry-breaking inputs, suggesting that these networks can learn the charge–momentum relationships relevant to this classification task despite their constrained functional form.

An important direction for future work is to translate these results into charge-aware taggers suitable for experimental use. This will require further development under realistic conditions, including full detector simulation and pileup, together with data-driven calibration procedures. In particular, separating classes with similar charges, such as \(u/\bar d\) and \(d/\bar u\), remains an open problem under realistic experimental conditions. The scope of these taggers could also be extended beyond the classification tasks considered here, for example to strange-quark and \(\tau^\pm\) tagging, the latter of which would be particularly useful for searches for lepton flavor violation.

Our results also motivate further studies of the interplay between learned representations, inductive biases, and softly broken symmetries. In particular, testing Lorentz-symmetry-breaking inputs could help clarify which physical relationships equivariant networks can learn naturally and which are excluded by their architectural constraints. Such studies could be complemented by comparisons with approaches such as SEAL~\cite{Hebbar:2025adf}, which imposes approximate symmetry through the loss function rather than exact symmetry through the architecture. Together, these studies could clarify when exact symmetry constraints improve learning, when relaxing them is advantageous, and whether physically motivated inputs can provide a controlled interpolation between the two.

\vspace{-4mm}
\section*{\normalsize Acknowledgments}
\vspace{-2mm}

{
\linespread{0.9}\selectfont We thank Yu-Chen Janice Chen, Cheng-Wei Chiang, Andrew Larkoski, Matt Reece, Matt Schwartz, and David Shih for helpful discussions. KF, RH, and NM were supported in part by DOE grant DE-SC0013607. KF is supported by UC Berkeley’s Miller Institute and thanks the Munich Institute for Astro-, Particle and BioPhysics for its hospitality during this work. KF and RKM acknowledge the Aspen Center for Physics, where part of this work was performed [NSF grant PHY-2210452, Simons Foundation grant 1161654 (Troyer), and Alfred P. Sloan Foundation grant G-2024-22395]. RKM also acknowledges support from Harvard University’s Gravity Spacetime and Particle Physics (GRASP) initiative. This work used the FASRC Cannon cluster and, under ERCAP requests ERCAP0037376 and ERCAP0032417, the National Energy Research Scientific Computing Center (NERSC). KF also acknowledges in-kind OpenAI research support  through Codex, which was used for debugging, cluster management, and minor stylistic edits to figures and prose.}

\appendix
\vspace{-3mm}
\section{Input Dependence}
\label{app:kappa_dep}
\vspace{-2mm}

This appendix extends the input-dependence studies in the main text to include the full set of networks and corresponding detector-simulation results. These additional comparisons support our third main conclusion that modern architectures are relatively robust to the choice of input parameterization.

\begin{figure}[!t]
    \centering
    \begin{subfigure}{0.44\linewidth}
        \centering
        \includegraphics[width=\linewidth]{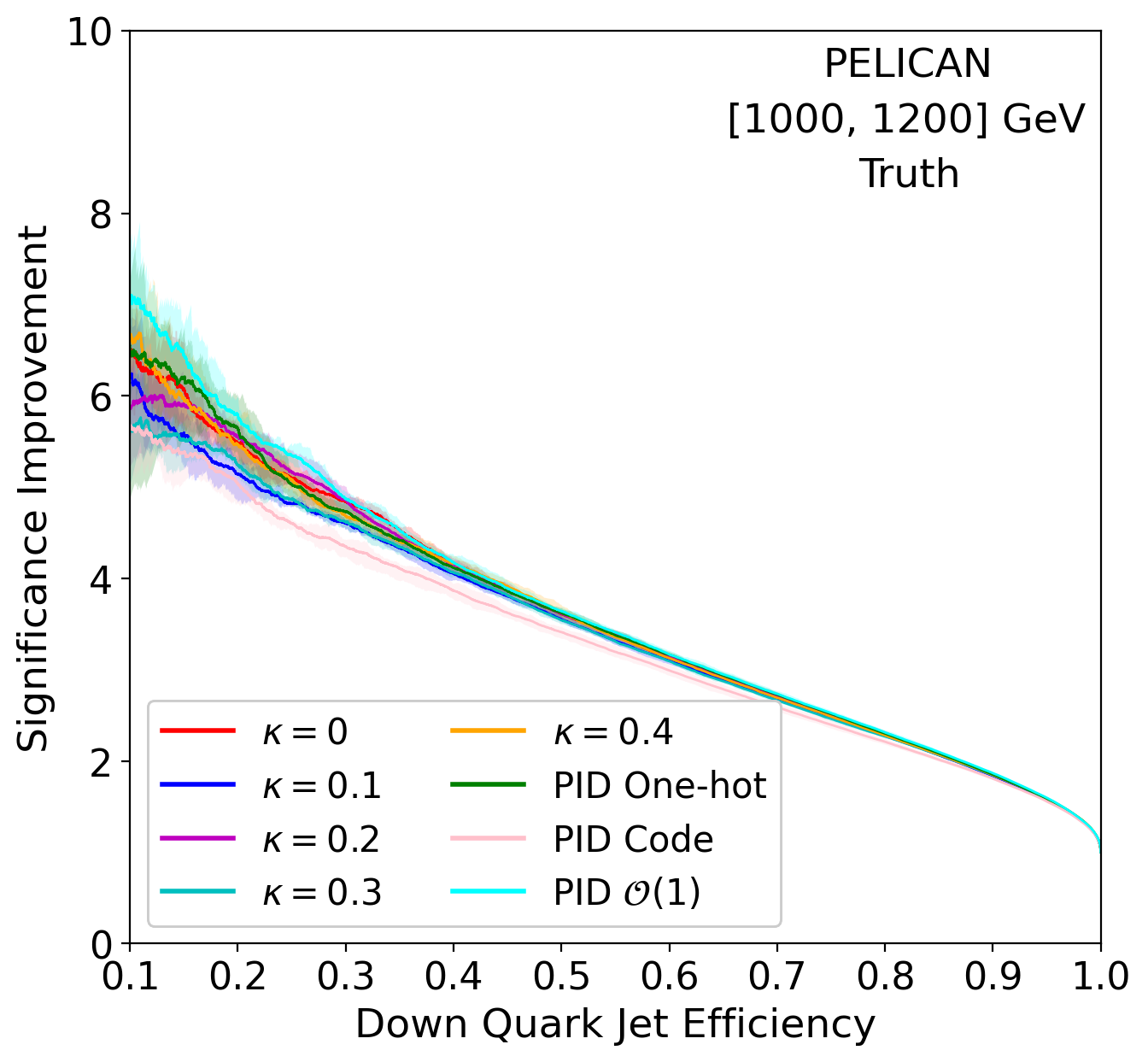}
        \caption{}
        \label{fig:1000GeVSIC_PELICAN}
    \end{subfigure}
    \hfill
    \begin{subfigure}{0.44\linewidth}
        \centering
        \includegraphics[width=\linewidth]{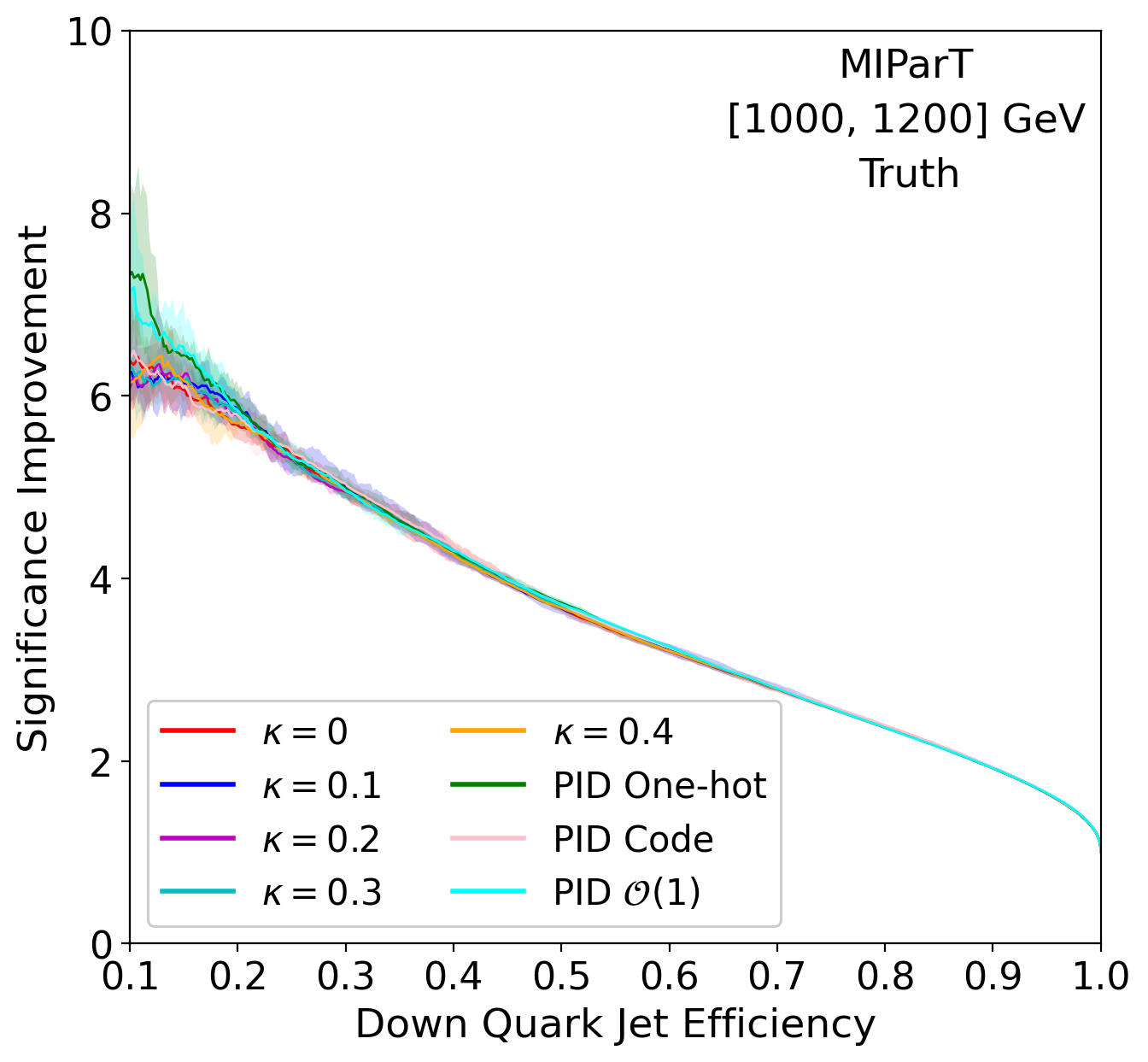}
        \caption{}
        \label{Final_Plots/fig_14_panel2.png}
    \end{subfigure}

            \begin{subfigure}[b]{0.44\linewidth}
        \centering
        \includegraphics[width=\linewidth]{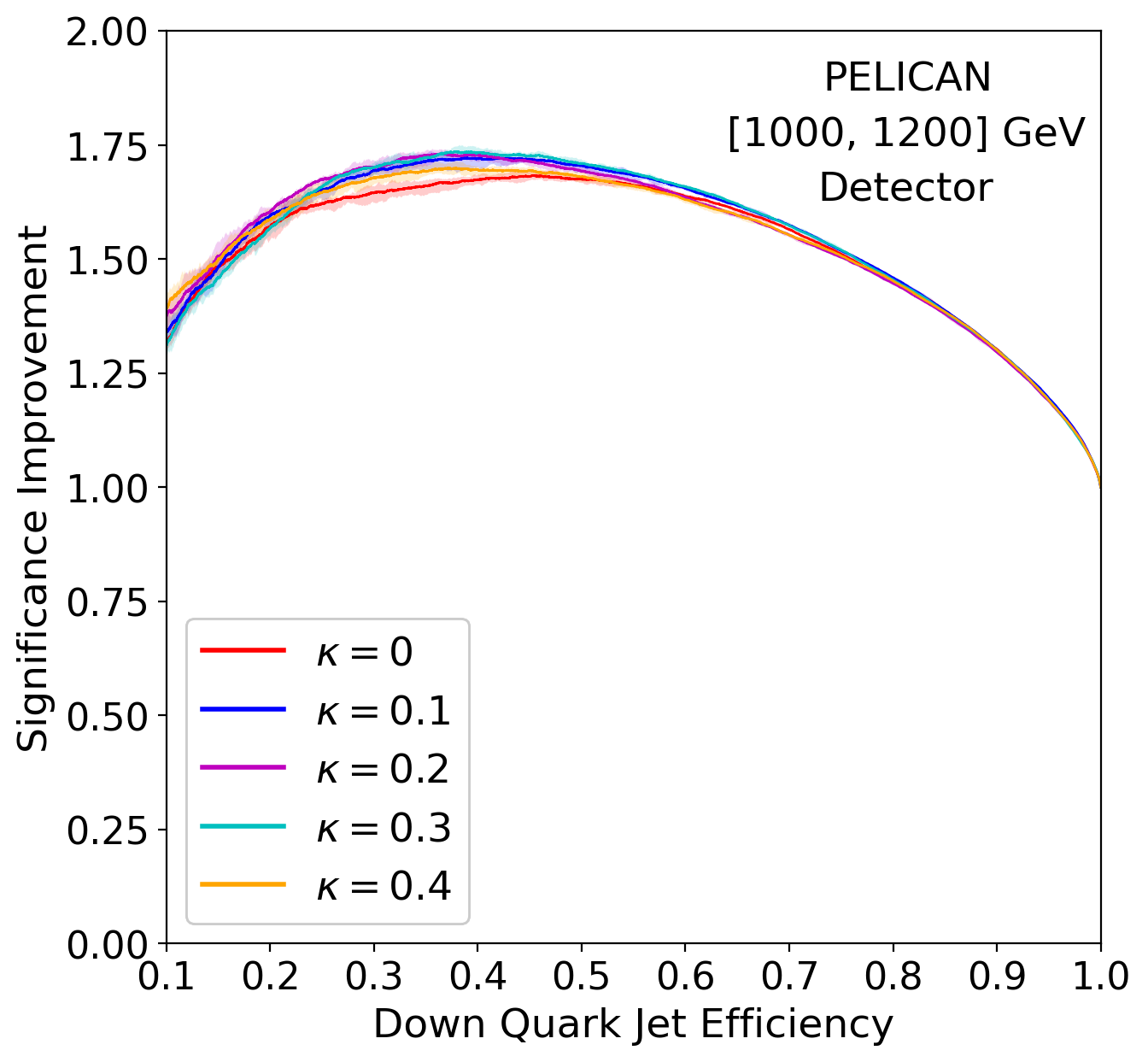}
        \caption{}
        \label{fig:1000GeVSIC_LN}
    \end{subfigure}
    \hfill
    \vspace{-1mm}
    \begin{subfigure}[b]{0.44\linewidth}
        \centering
        \includegraphics[width=\linewidth]{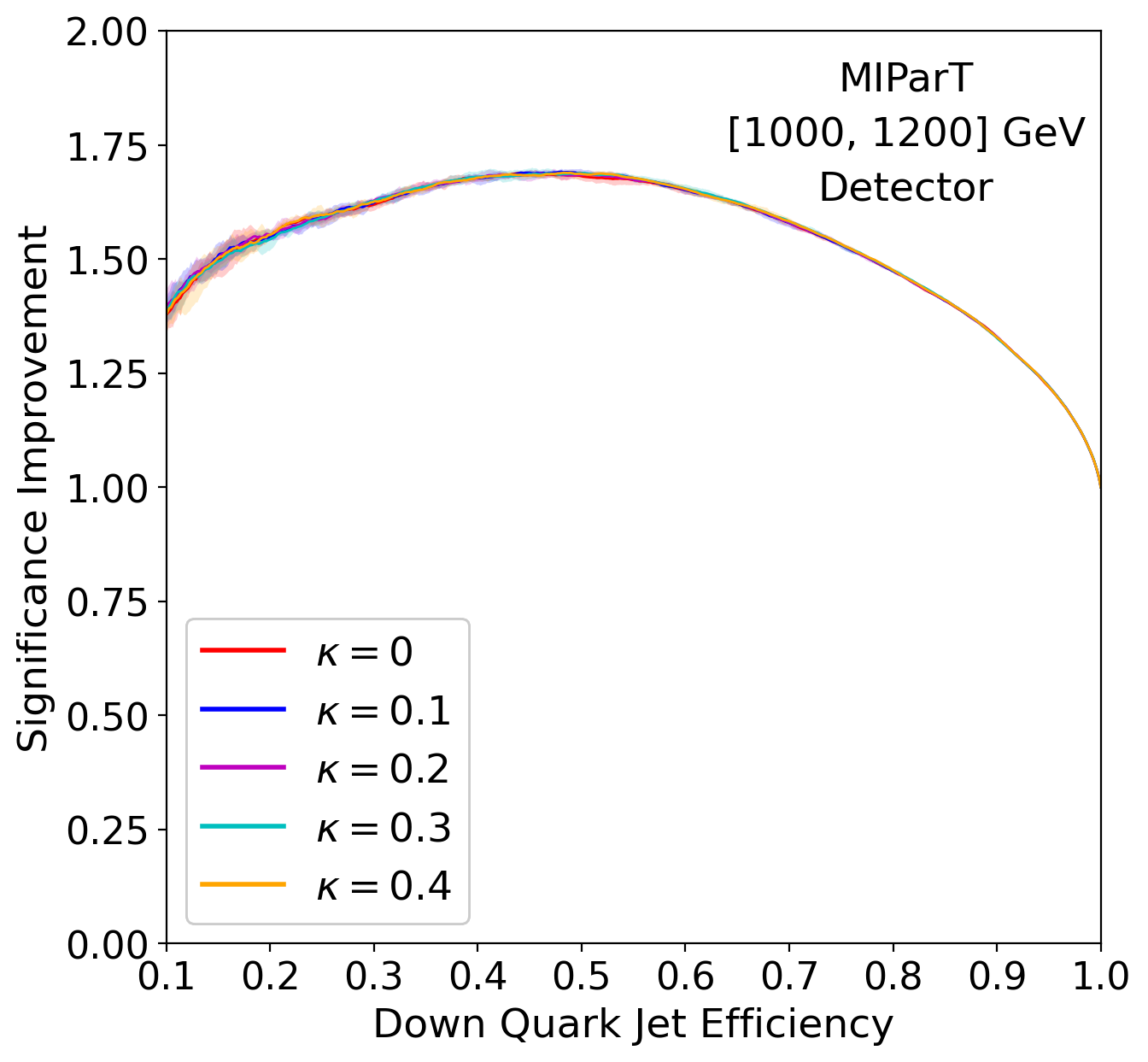}
        \caption{}
        \label{fig:1000GeVSIC_MIParT}
    \end{subfigure}

    \vspace{-2mm}
    \caption{\small{Results for \(u\)-versus-\(d\) classification using different charge-correlated inputs, shown for PELICAN (left) and MIParT (right). All jets have \(p_T \in [1000,1200]\) GeV, with MC truth results above and DELPHES detector simulation below. Analogous studies for LorentzNet and ParT are presented in Figures~\ref{fig:1000GeVROCSICkappa} and~\ref{fig:1000GeV_ROC_SIC_cjc_delphes_1M}.} }
    \label{fig:PEL_MIPART_Full_Dataset_kappa_dep}
    \vspace{-3mm}
\end{figure}

\begin{figure}[p]
    \centering
    \begin{subfigure}[b]{0.44\linewidth}
        \centering
        \includegraphics[width=\linewidth]{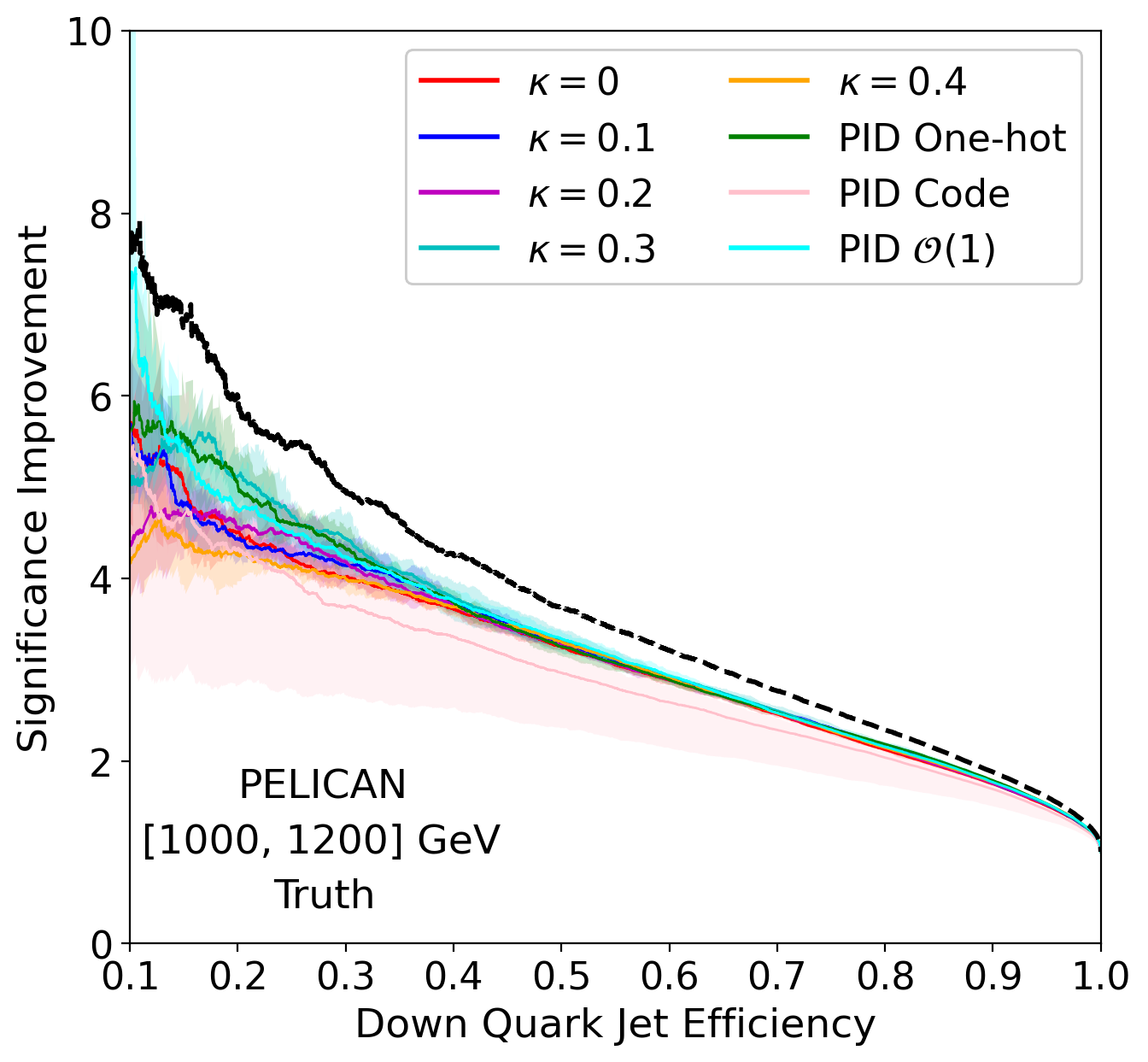}
        \caption{}
        \label{fig:1000GeVSIC_PEL_small}
    \end{subfigure}
    \hfill
    \begin{subfigure}[b]{0.44\linewidth}
        \centering
        \includegraphics[width=\linewidth]{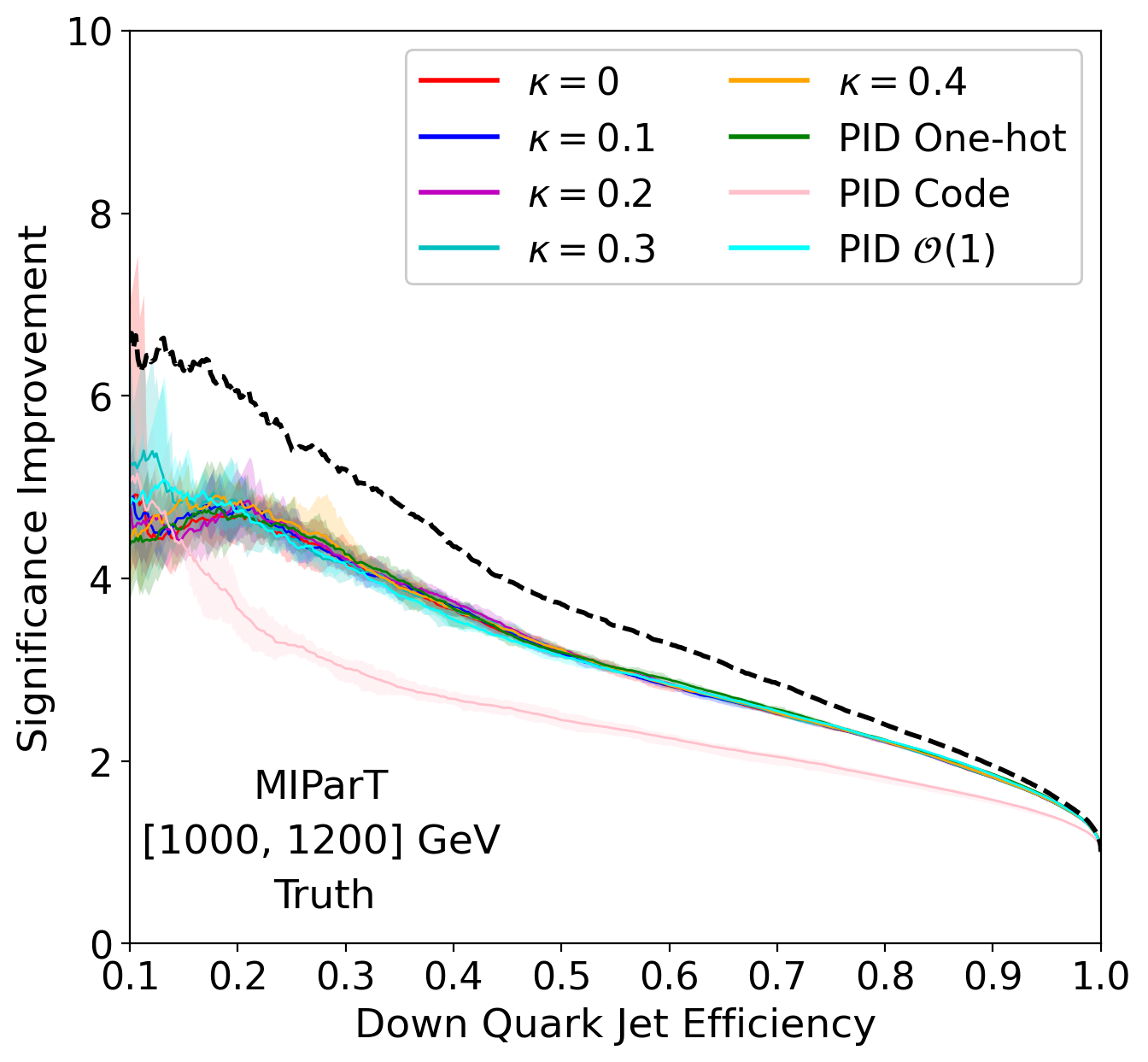}
        \caption{}
        \label{fig:1000GeVSIC_MIParT_small}
    \end{subfigure}
        \begin{subfigure}[b]{0.44\linewidth}
        \centering
        \includegraphics[width=\linewidth]{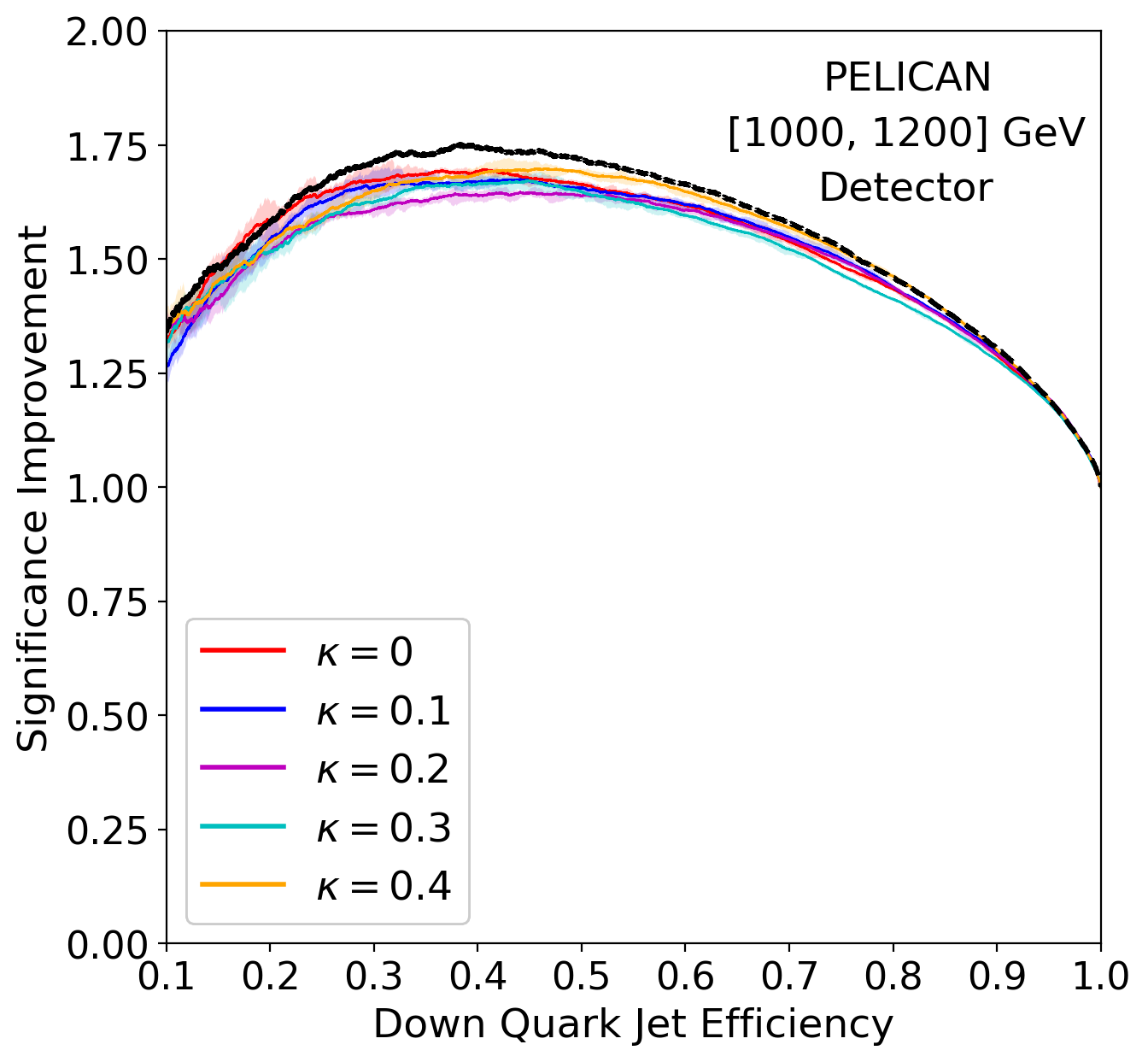}
        \caption{}
        \label{fig:1000GeVSIC_PEL_det_small}
    \end{subfigure}
    \hfill
    \begin{subfigure}[b]{0.44\linewidth}
        \centering
        \includegraphics[width=\linewidth]{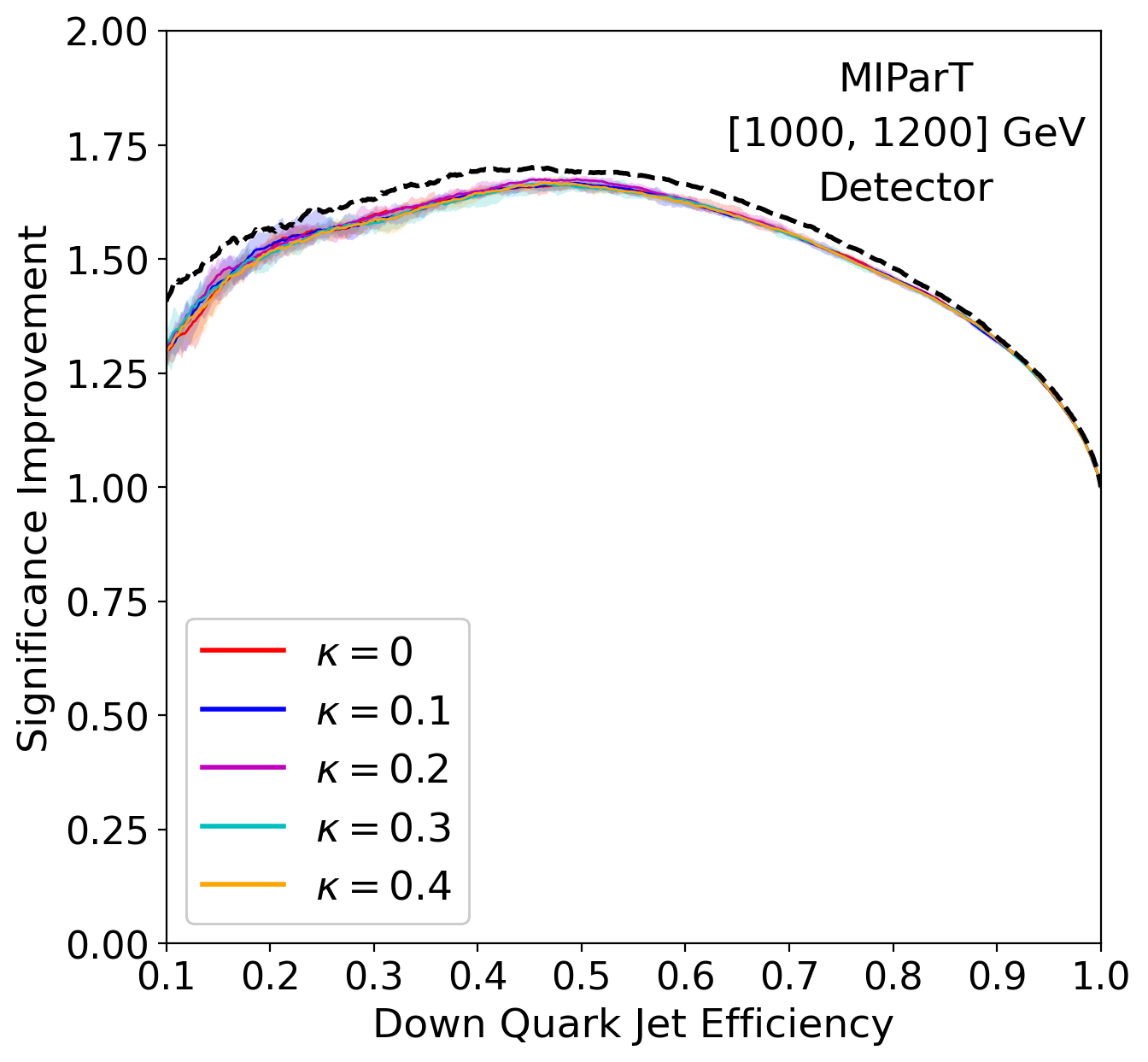}
        \caption{}
        \label{fig:1000GeVSIC_MIParT_det_small}
    \end{subfigure}
    \begin{subfigure}[b]{0.44\linewidth}
        \centering
        \includegraphics[width=\linewidth]{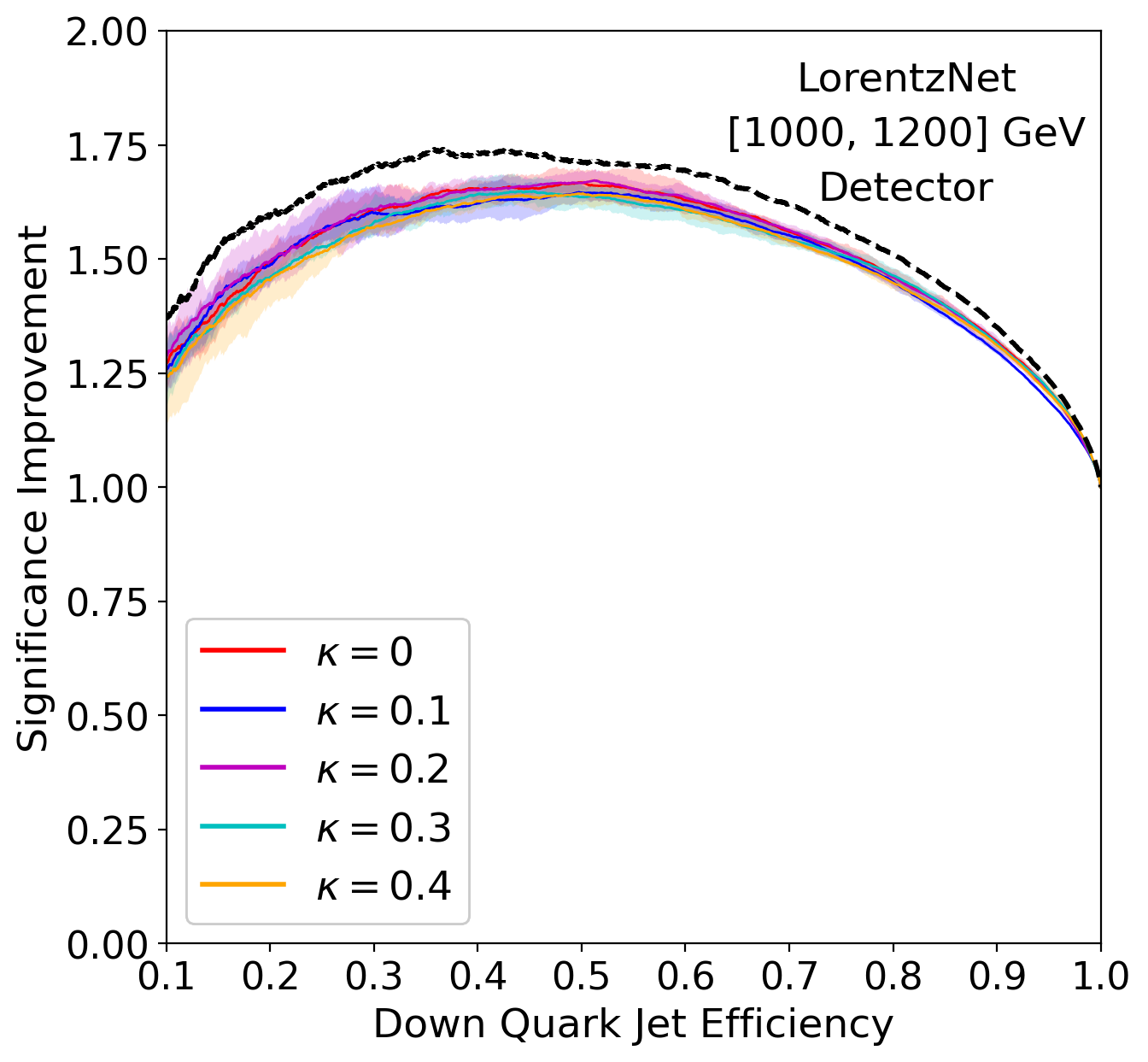}
        \caption{}
        \label{fig:1000GeVSIC_LN_small_det}
    \end{subfigure}
    \hfill
    \begin{subfigure}[b]{0.44\linewidth}
        \centering
        \includegraphics[width=\linewidth]{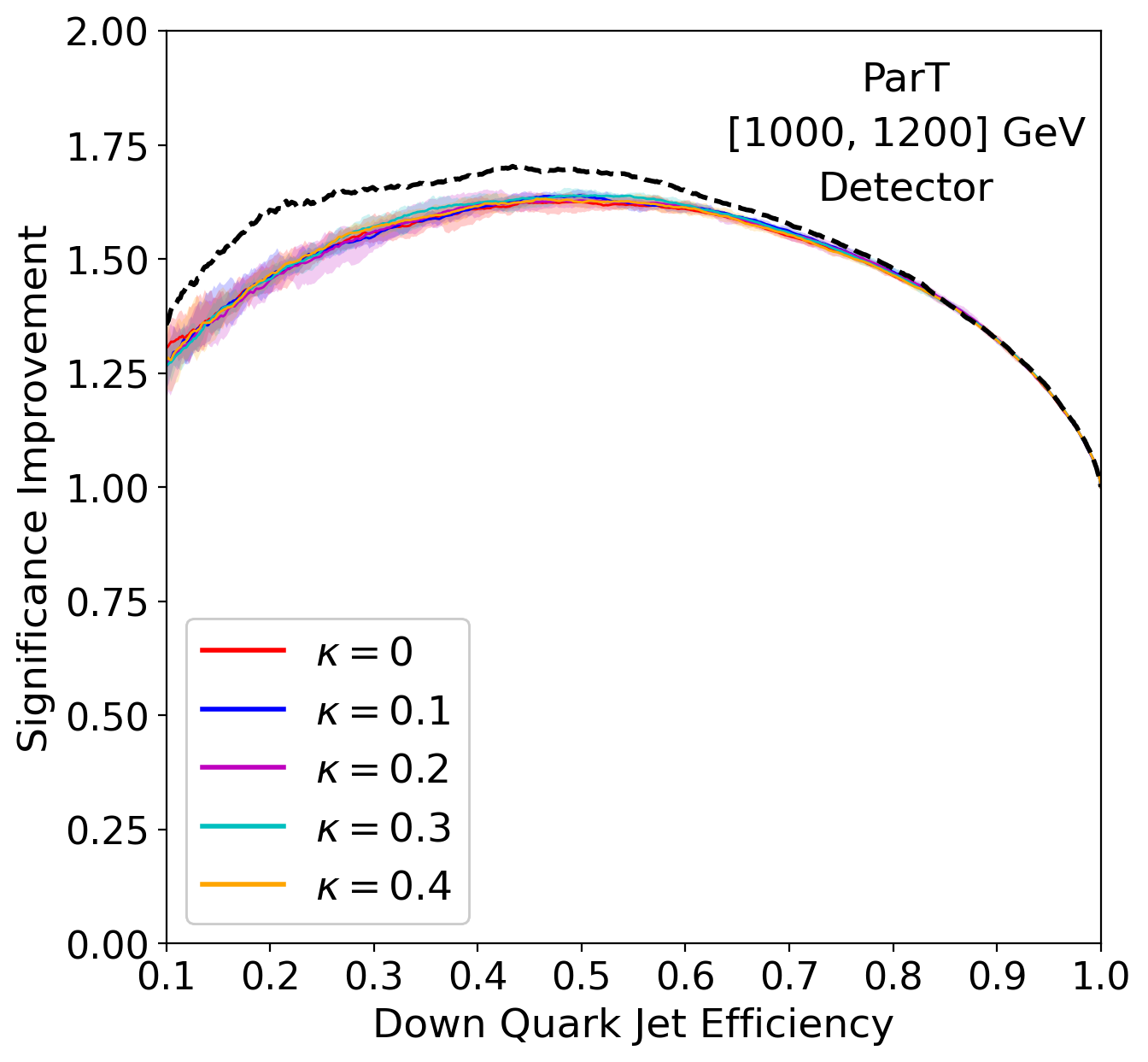}
        \caption{}
        \label{fig:1000GeVSIC_ParT_small_det}
    \end{subfigure}

    \caption{\small{Comparison of \(u\)-versus-\(d\) classification performance using datasets of 400,000 jets with \(p_T \in [1000,1200]\) GeV. Black dashed lines again correspond to the results for the larger dataset. Figures~\ref{fig:1000GeVSIC_PEL_small} through~\ref{fig:1000GeVSIC_MIParT_det_small} show the smaller-dataset counterparts of the results in Figure~\ref{fig:PEL_MIPART_Full_Dataset_kappa_dep}. Figures~\ref{fig:1000GeVSIC_LN_small_det} and~\ref{fig:1000GeVSIC_ParT_small_det} extend the study in Figure~\ref{fig:ud_kappadep_small_LN} to detector simulation.  \label{fig:ud_kappadep_small_det} }}
\end{figure}

Figures~\ref{fig:PEL_MIPART_Full_Dataset_kappa_dep} and~\ref{fig:ud_kappadep_small_det} present additional input-dependence studies for up- versus down-quark classification. Figure~\ref{fig:PEL_MIPART_Full_Dataset_kappa_dep} shows results for PELICAN (left) and MIParT (right) trained on the full datasets, with each color corresponding to a different charge-correlated input. As in the LorentzNet and ParT studies in Figures~\ref{fig:1000GeVROCSICkappa} and~\ref{fig:1000GeV_ROC_SIC_cjc_delphes_1M}, we find that classification performance is largely insensitive to the input parameterization for both MC truth and DELPHES simulation. Figure~\ref{fig:ud_kappadep_small_det} presents the corresponding smaller-dataset results, including LorentzNet and ParT for DELPHES simulation. We again find little dependence on \(\kappa\), although PELICAN and MIParT, like ParT, perform noticeably worse with raw PID codes than with the other input choices for MC truth.

\begin{figure}[t!]
\centering
\includegraphics[width=0.66\textwidth]{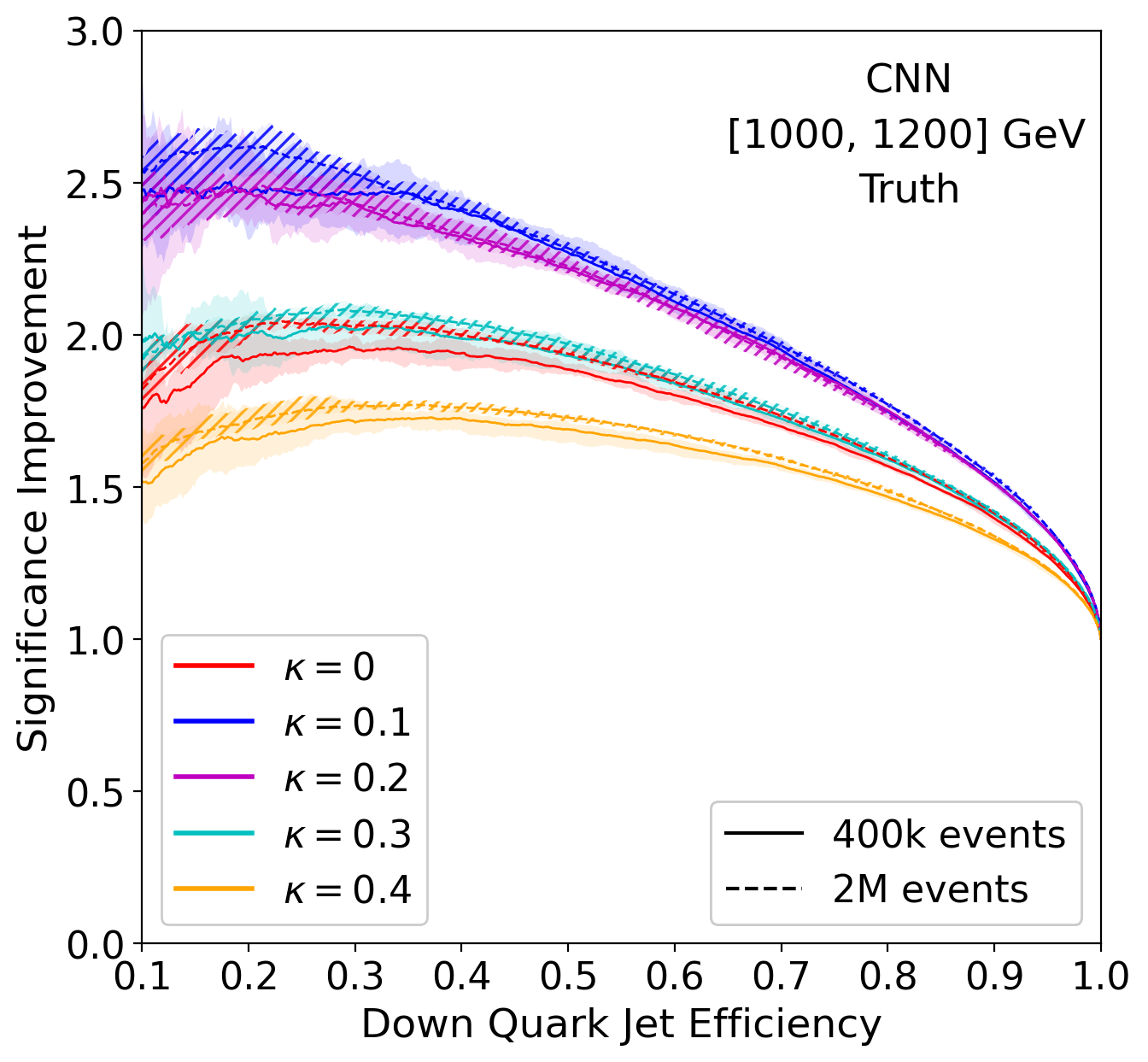}
 \caption{\small{Effect of training sample size on CNN performance for \(u\)-vs-\(d\) classification. Hashed regions correspond to the envelope of six runs for the dotted curves. In contrast to the modern architectures, the CNN depends strongly on the input representation and gains little from increasing the training sample from 400,000 to 2 million jets. \vspace{-1mm} \label{CNN_kappa_dep_datasize}}}
\end{figure}

\begin{figure}[p]
\centering
  \begin{subfigure}[b]{0.33\textwidth}
    \includegraphics[width=\textwidth]{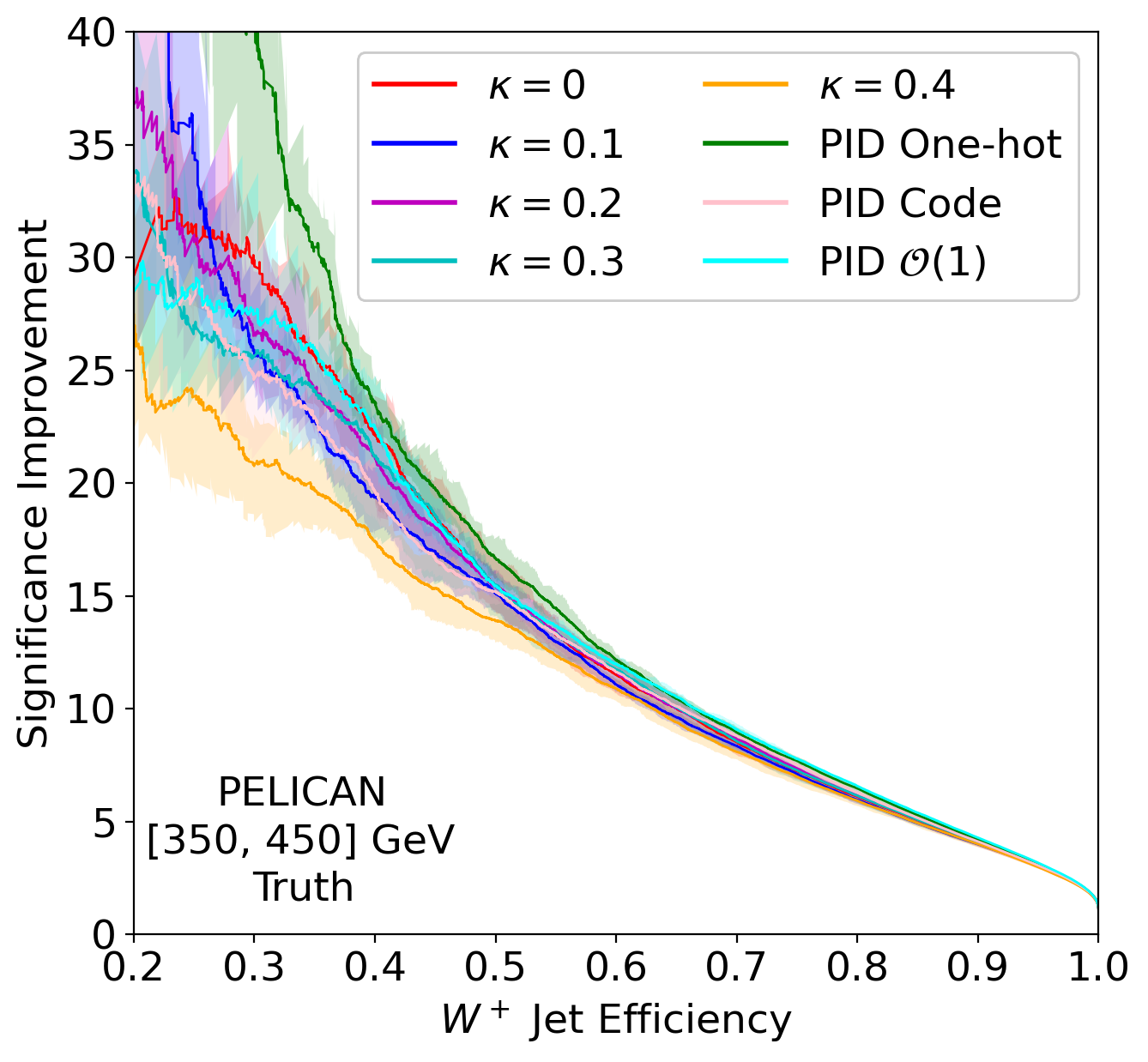}
    \label{fig:f6}
  \end{subfigure}
  \begin{subfigure}[b]{0.33\textwidth}
    \includegraphics[width=\textwidth]{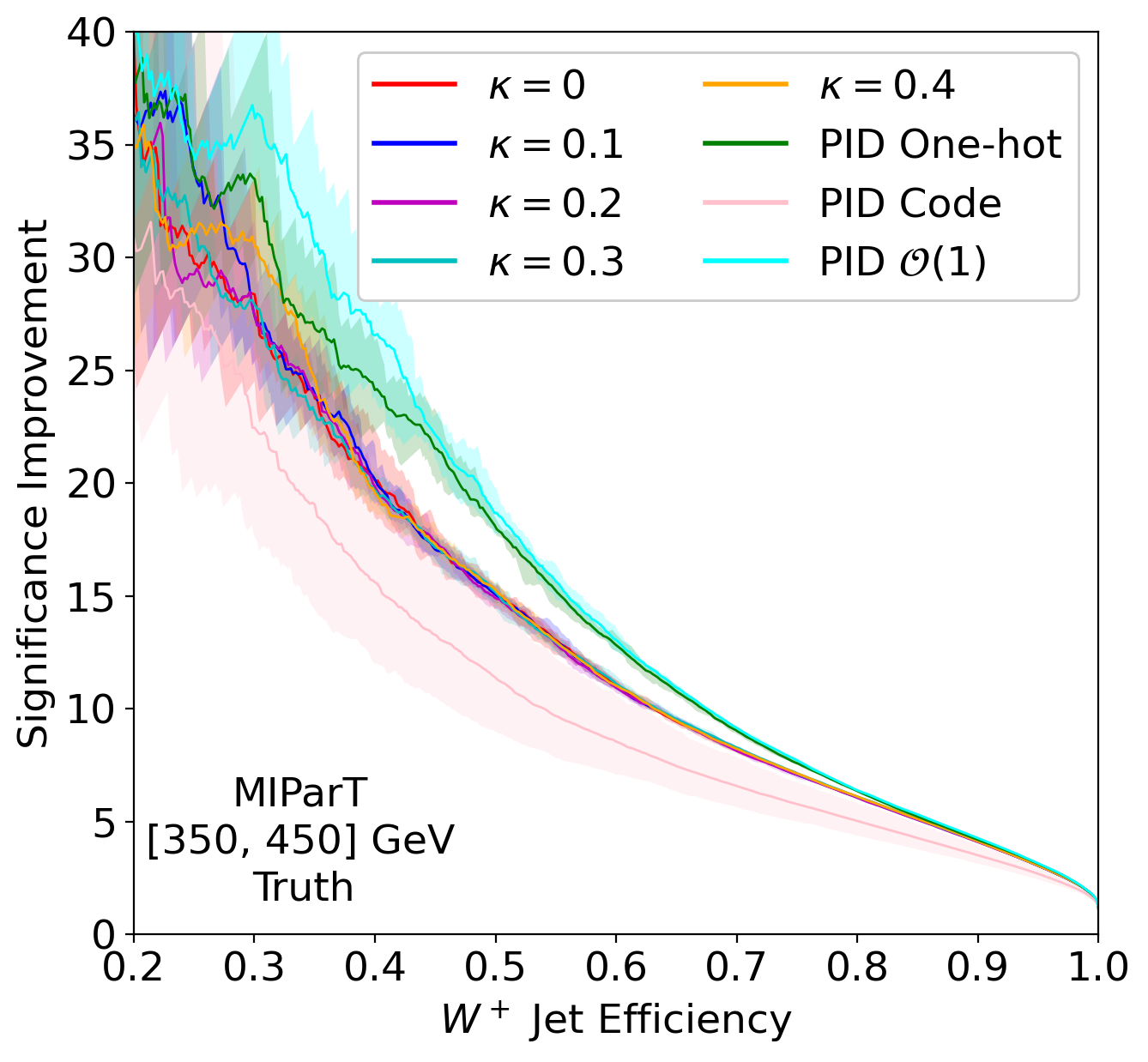}
    \label{fig:f7}
  \end{subfigure}
    \begin{subfigure}[b]{0.33\textwidth}
    \includegraphics[width=\textwidth]{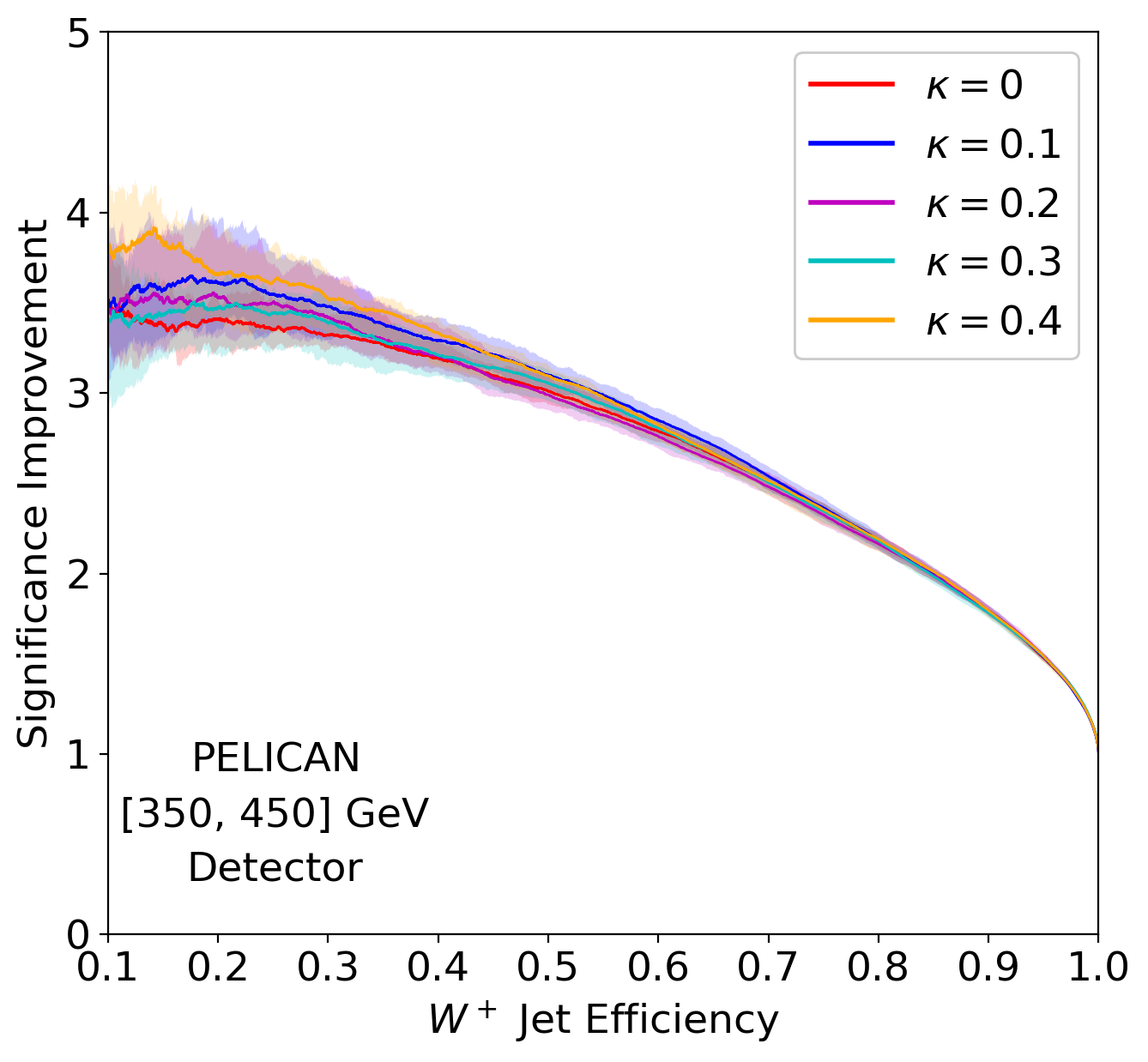}
    \label{fig:f8}
  \end{subfigure}
      \begin{subfigure}[b]{0.33\textwidth}
    \includegraphics[width=\textwidth]{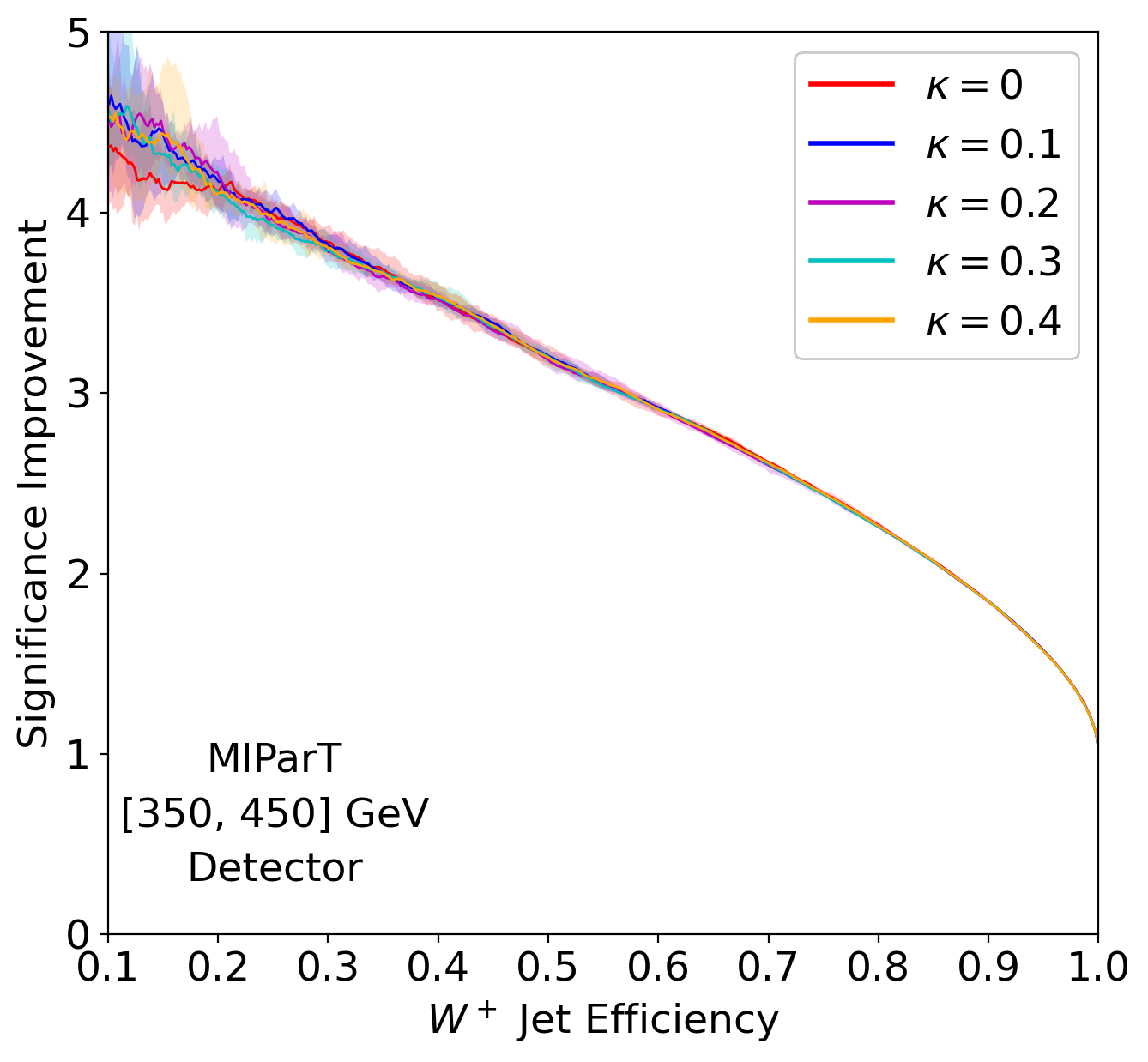}
    \label{fig:f9}
  \end{subfigure}

  \begin{subfigure}[b]{0.33\textwidth}
    \includegraphics[width=\textwidth]{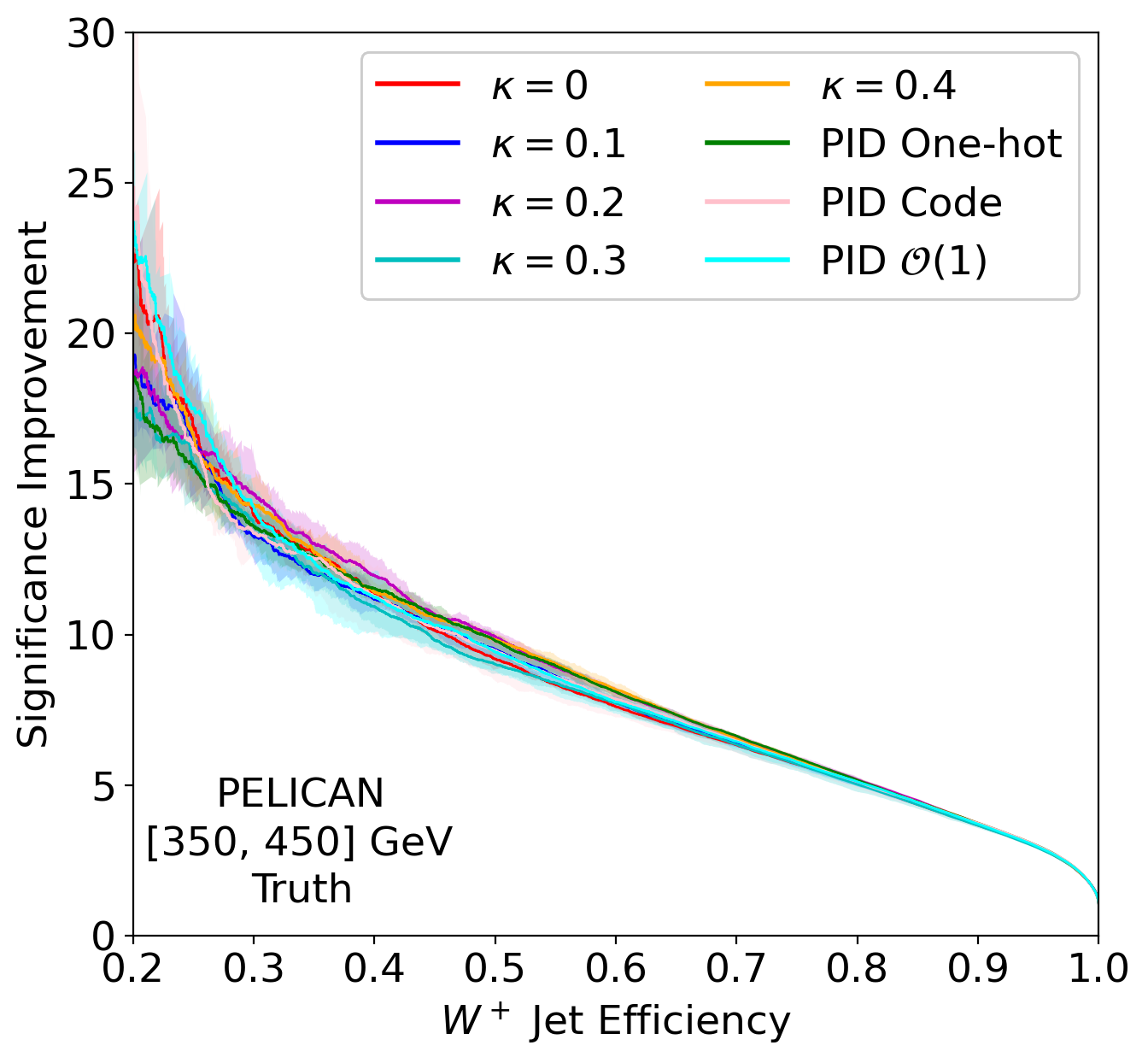}
    \label{fig:f10}
  \end{subfigure}
  \begin{subfigure}[b]{0.33\textwidth}
    \includegraphics[width=\textwidth]{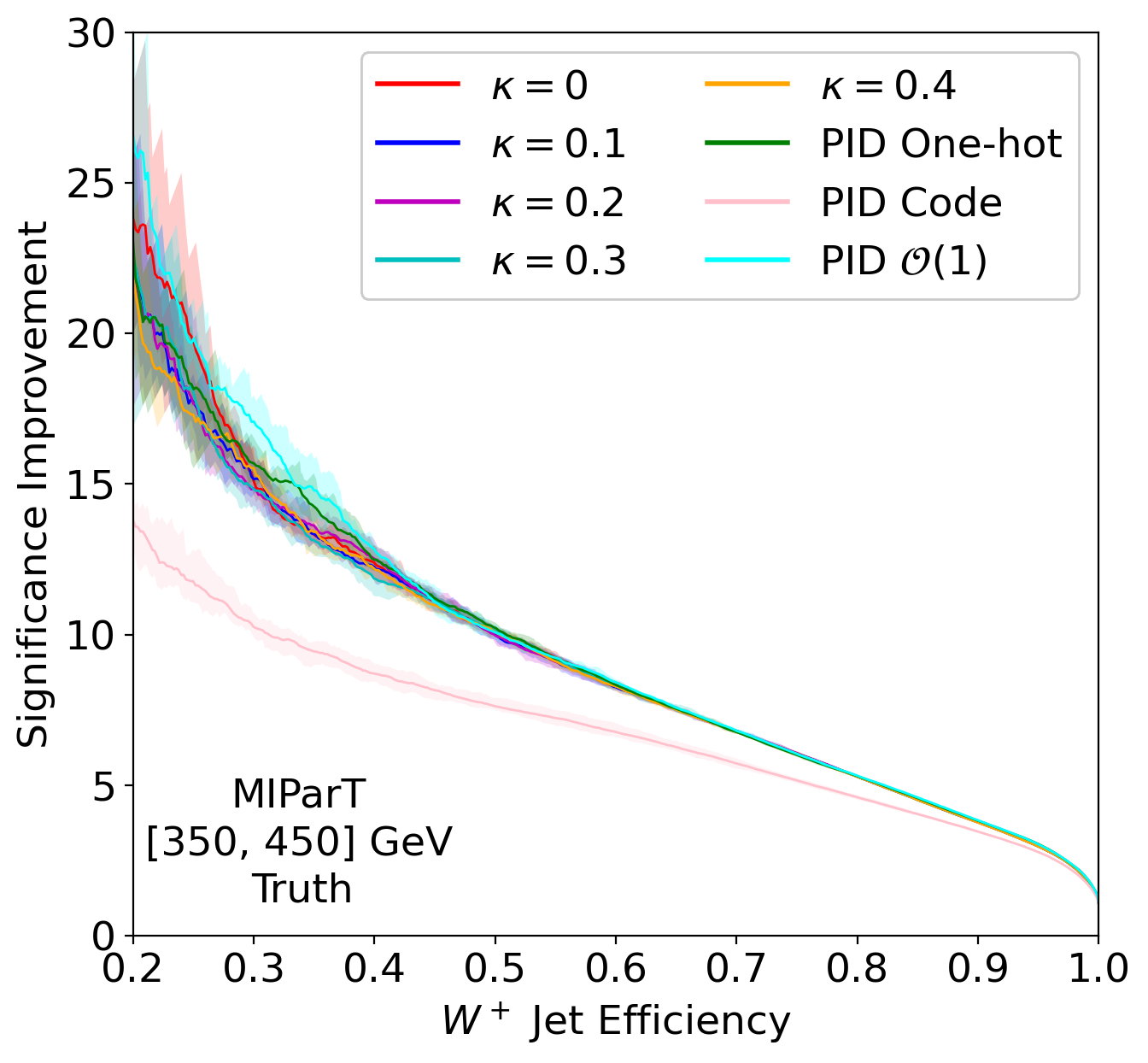}
    \label{fig:f11}
    \end{subfigure}
      \begin{subfigure}[b]{0.33\textwidth}
    \includegraphics[width=\textwidth]{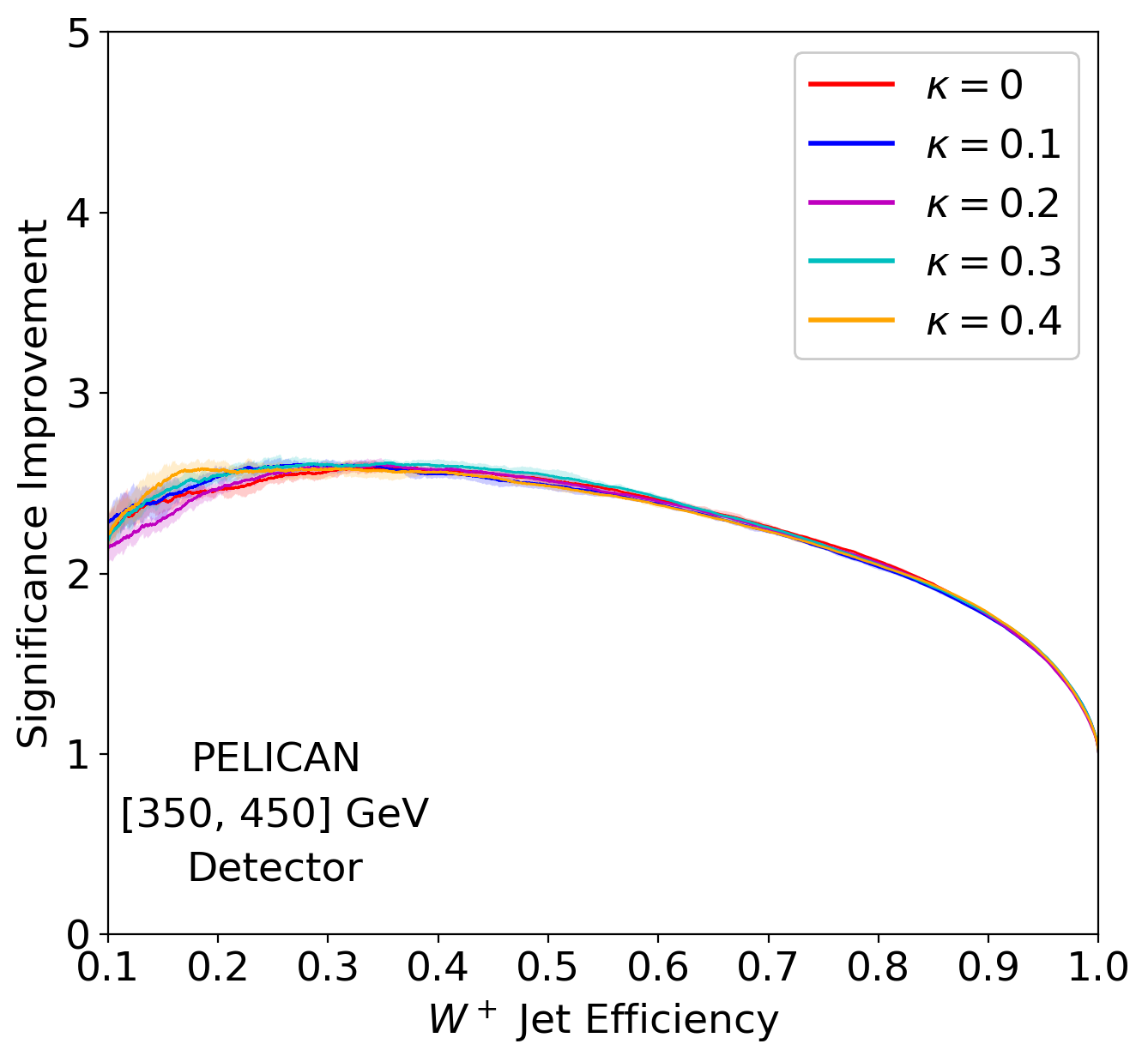}
    \label{fig:f12}
  \end{subfigure}
  \begin{subfigure}[b]{0.33\textwidth}
    \includegraphics[width=\textwidth]{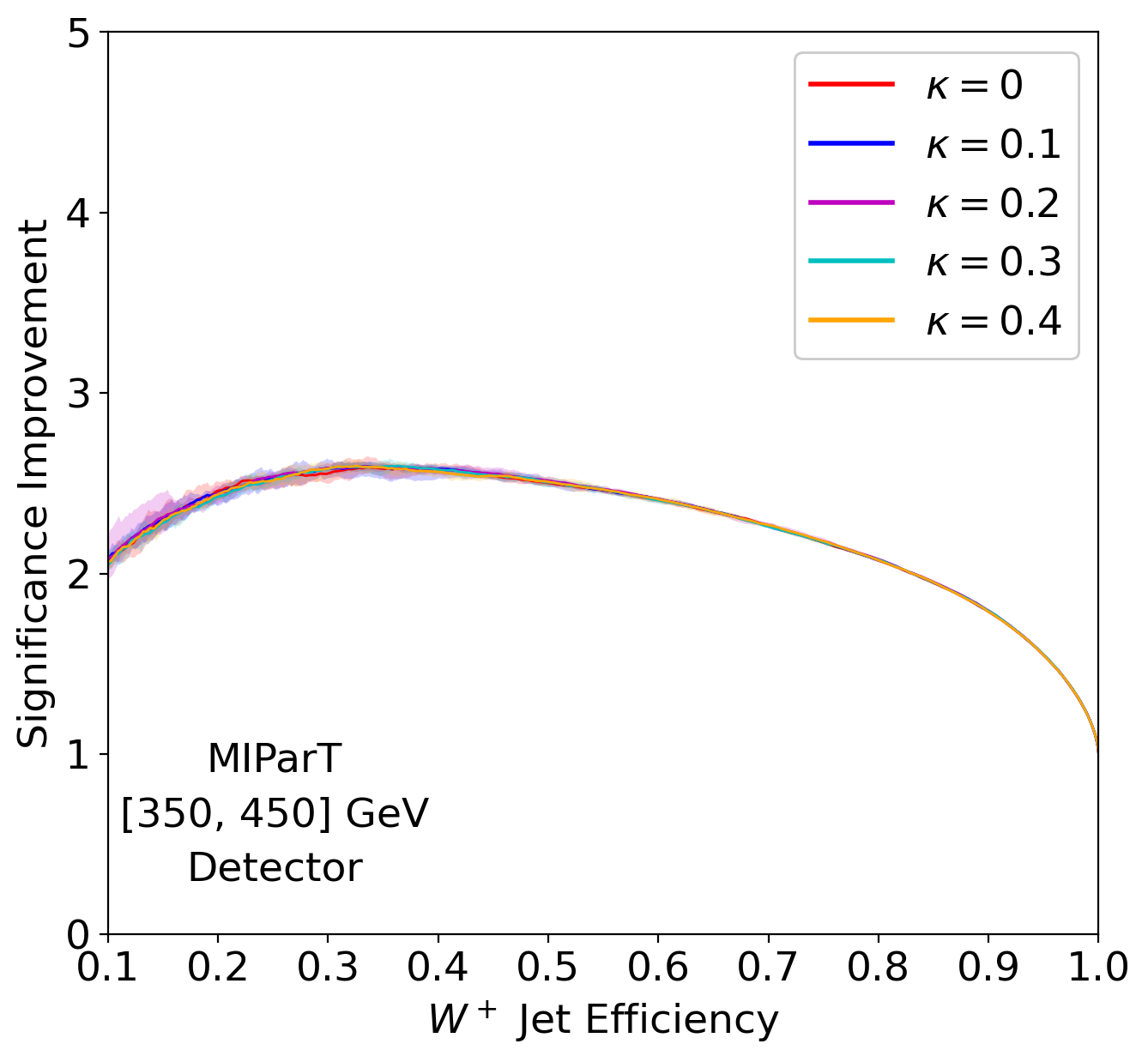}
    \label{fig:f13}
  \end{subfigure}

    \vspace{-4mm}
  \caption{\small{SIC curves for $W^+/W^-$ (upper two rows) and $W^+/Z$ (lower two rows) classification, repeating the comparison of Figure~\ref{fig:WZ_W_full_dataset_main} for PELICAN (left) and MIParT (right). Training samples comprise 2M MC truth jets for rows 1 and 3 and 1M DELPHES jets for rows 2 and 4. }
  \label{fig:large_size_app}}
\end{figure}

\begin{figure}[p]
\centering
  \begin{subfigure}[b]{0.33\textwidth}
    \includegraphics[width=\textwidth]{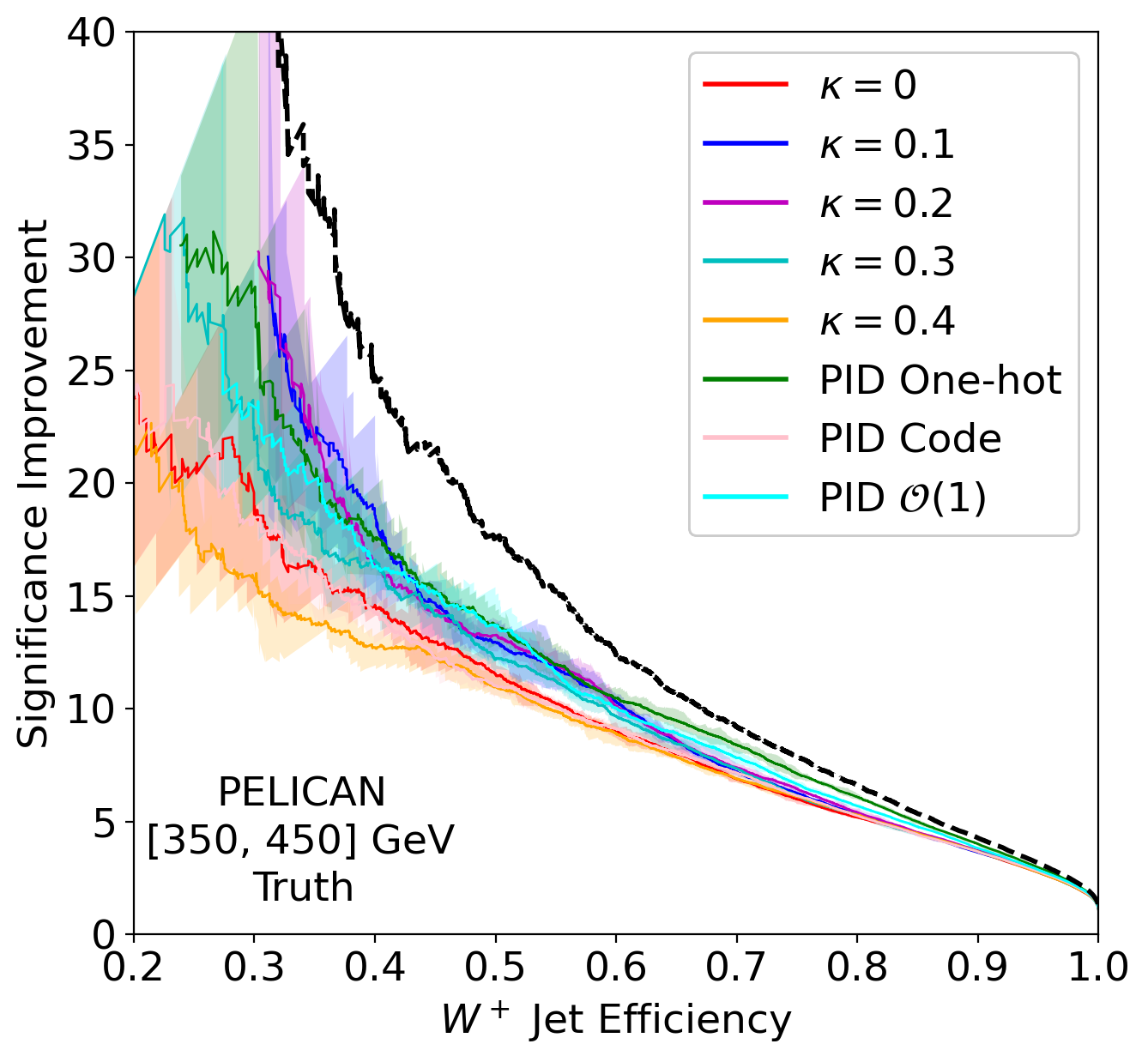}
    \label{fig:f6}
  \end{subfigure}
  \begin{subfigure}[b]{0.33\textwidth}
    \includegraphics[width=\textwidth]{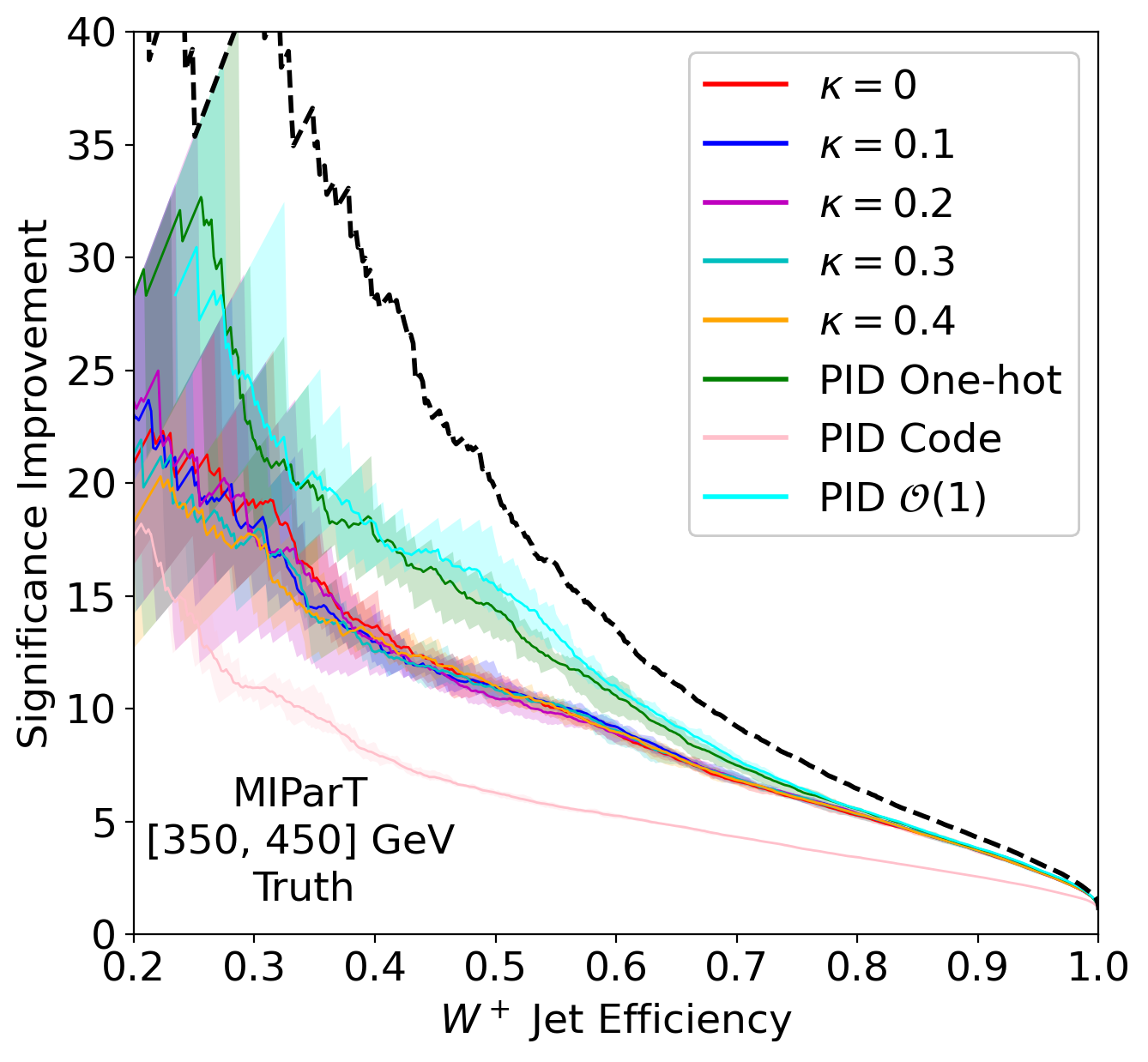}
    \label{fig:f7}
  \end{subfigure}
    \begin{subfigure}[b]{0.33\textwidth}
    \includegraphics[width=\textwidth]{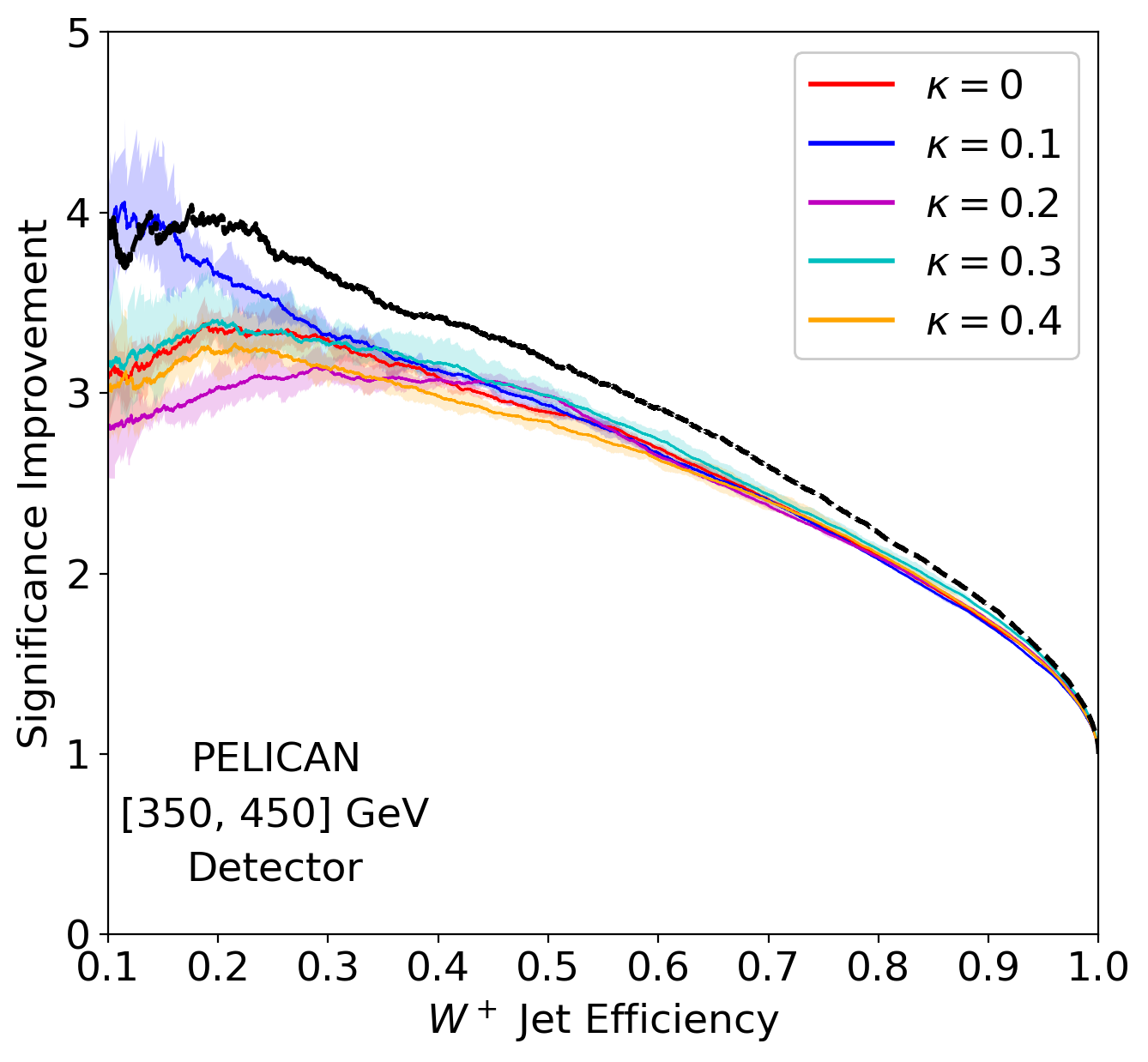}
    \label{fig:f8}
  \end{subfigure}
      \begin{subfigure}[b]{0.33\textwidth}
    \includegraphics[width=\textwidth]{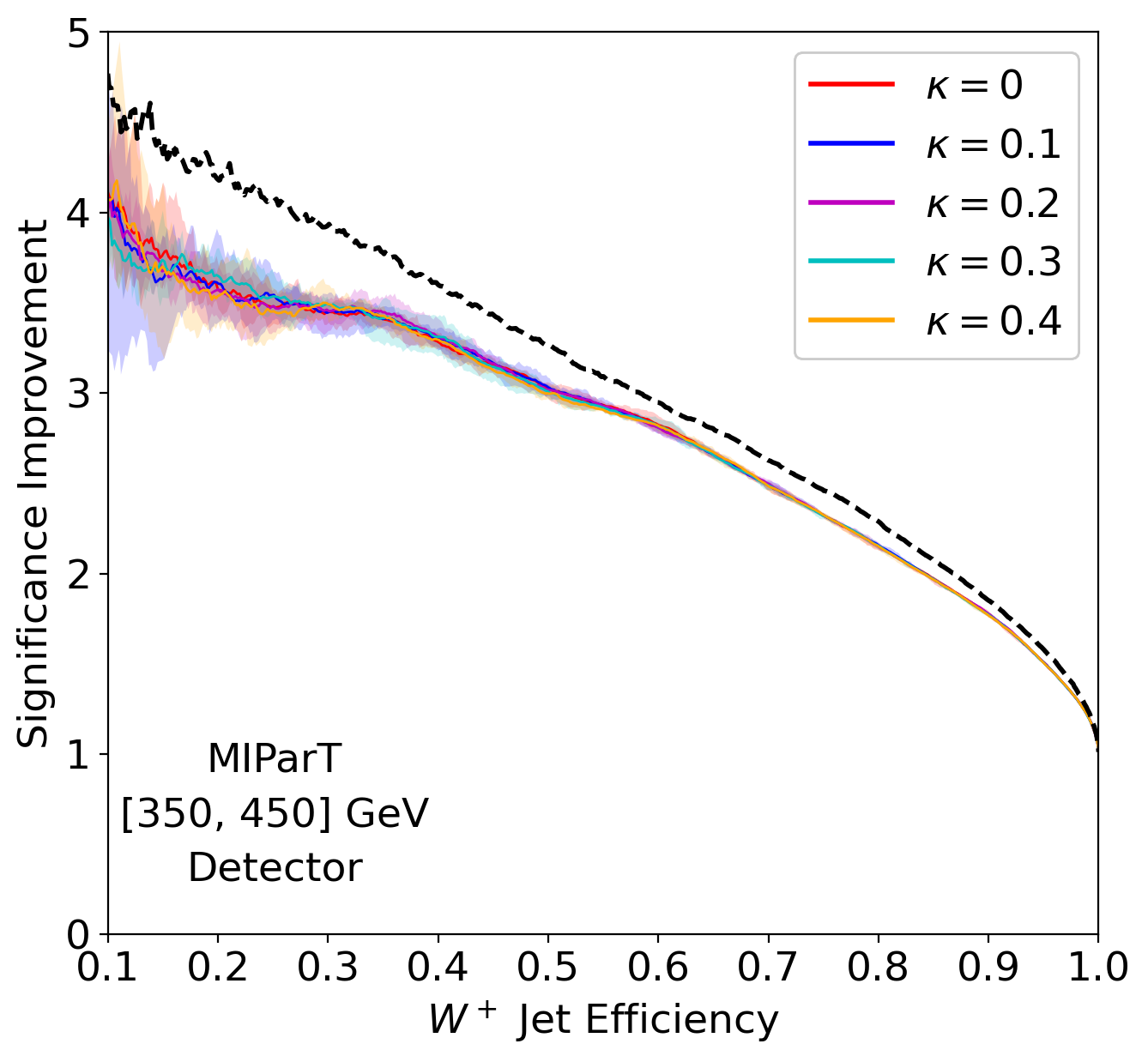}
    \label{fig:f9}
  \end{subfigure}

  \begin{subfigure}[b]{0.33\textwidth}
    \includegraphics[width=\textwidth]{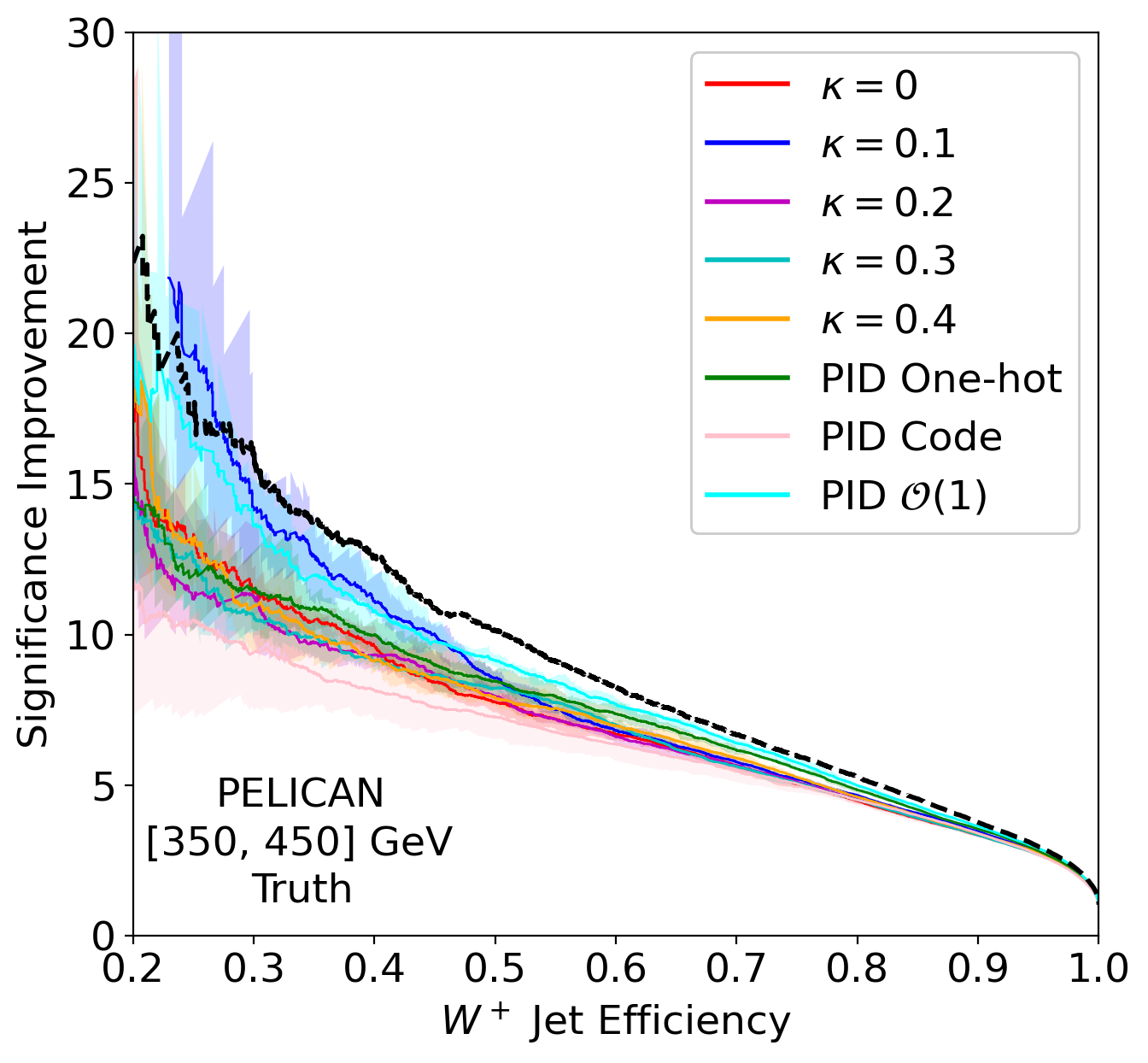}
    \label{fig:f10}
  \end{subfigure}
  \begin{subfigure}[b]{0.33\textwidth}
    \includegraphics[width=\textwidth]{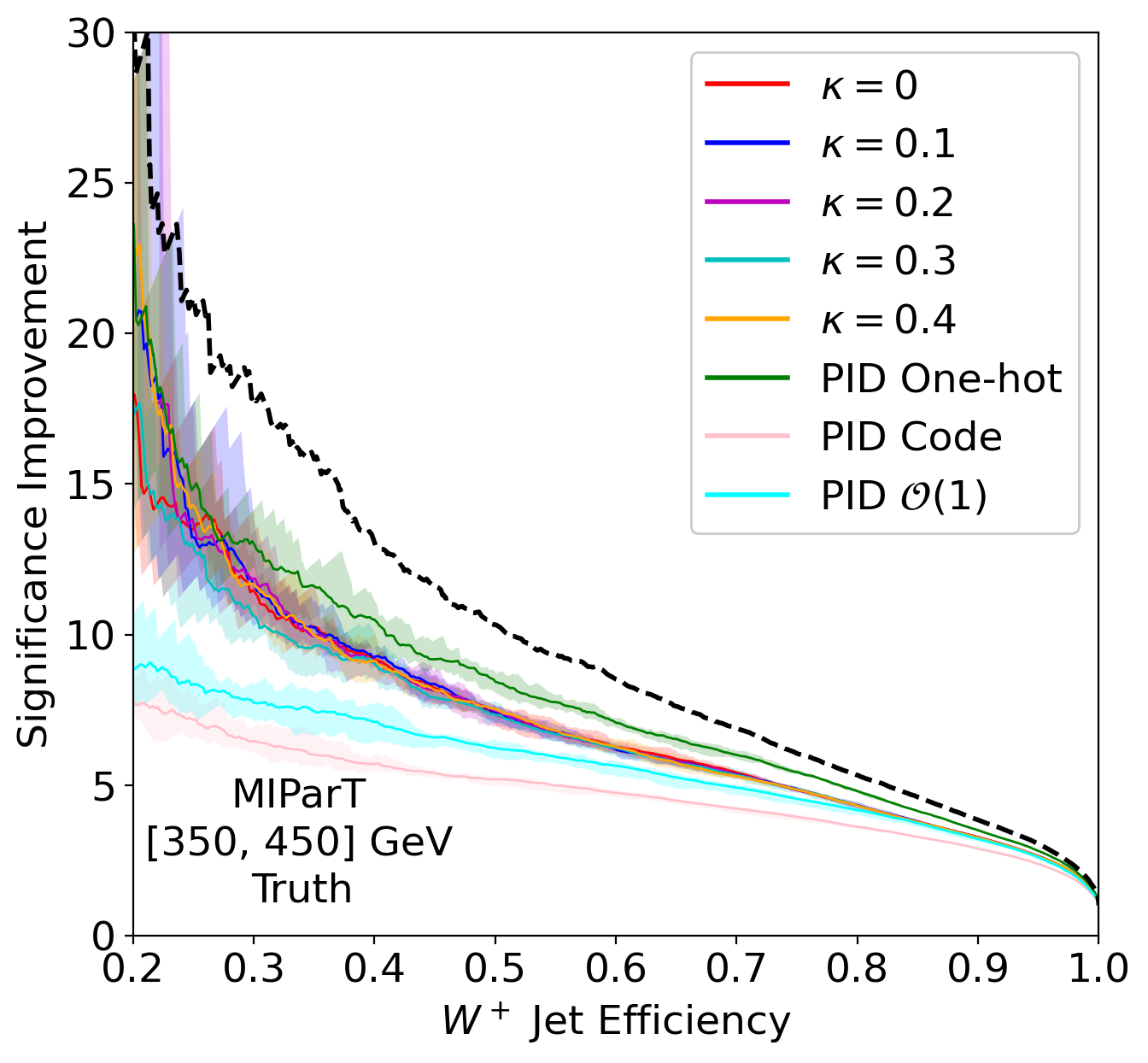}
    \label{fig:f11}
    \end{subfigure}
      \begin{subfigure}[b]{0.33\textwidth}
    \includegraphics[width=\textwidth]{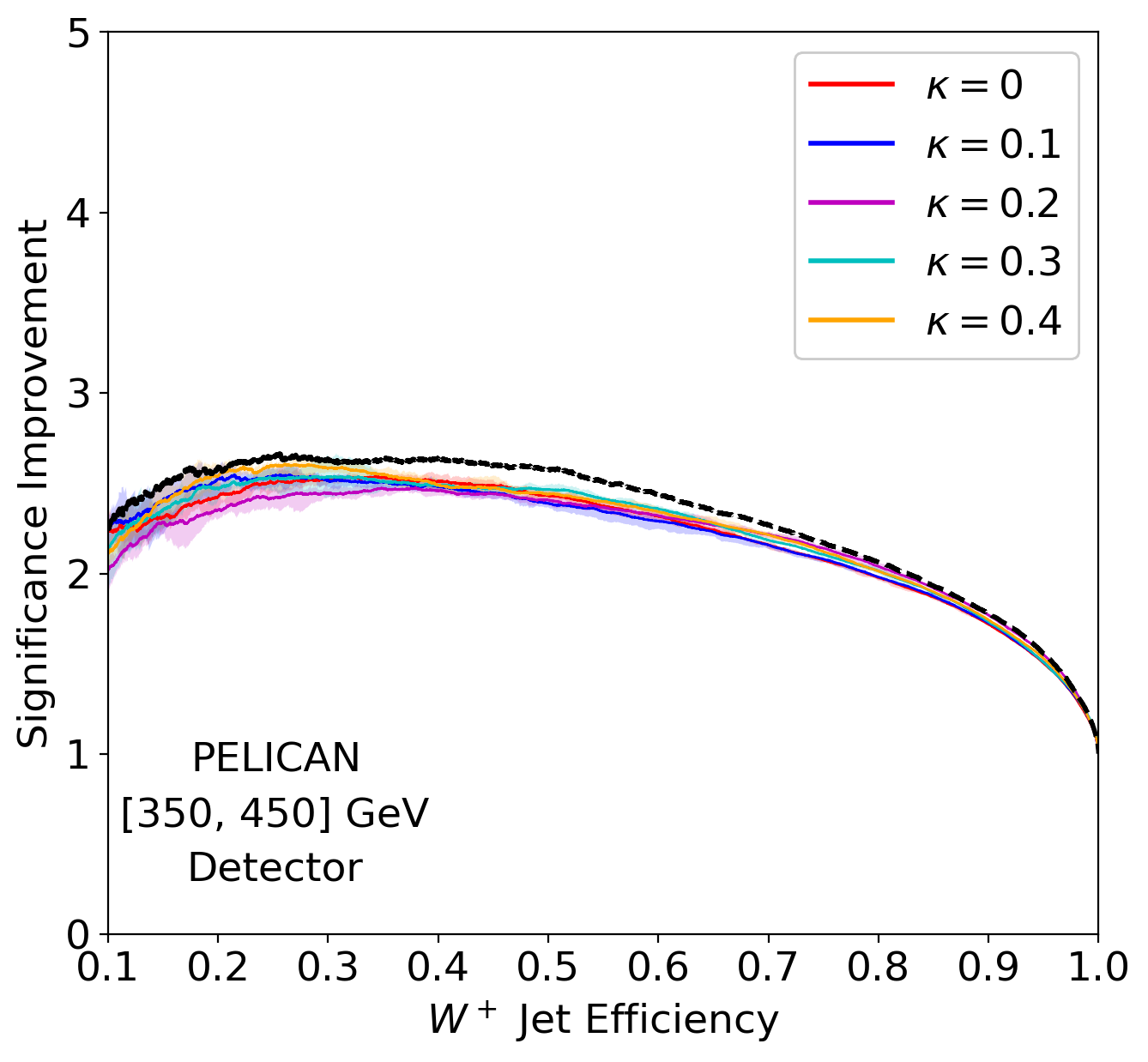}
    \label{fig:f12}
  \end{subfigure}
  \begin{subfigure}[b]{0.33\textwidth}
    \includegraphics[width=\textwidth]{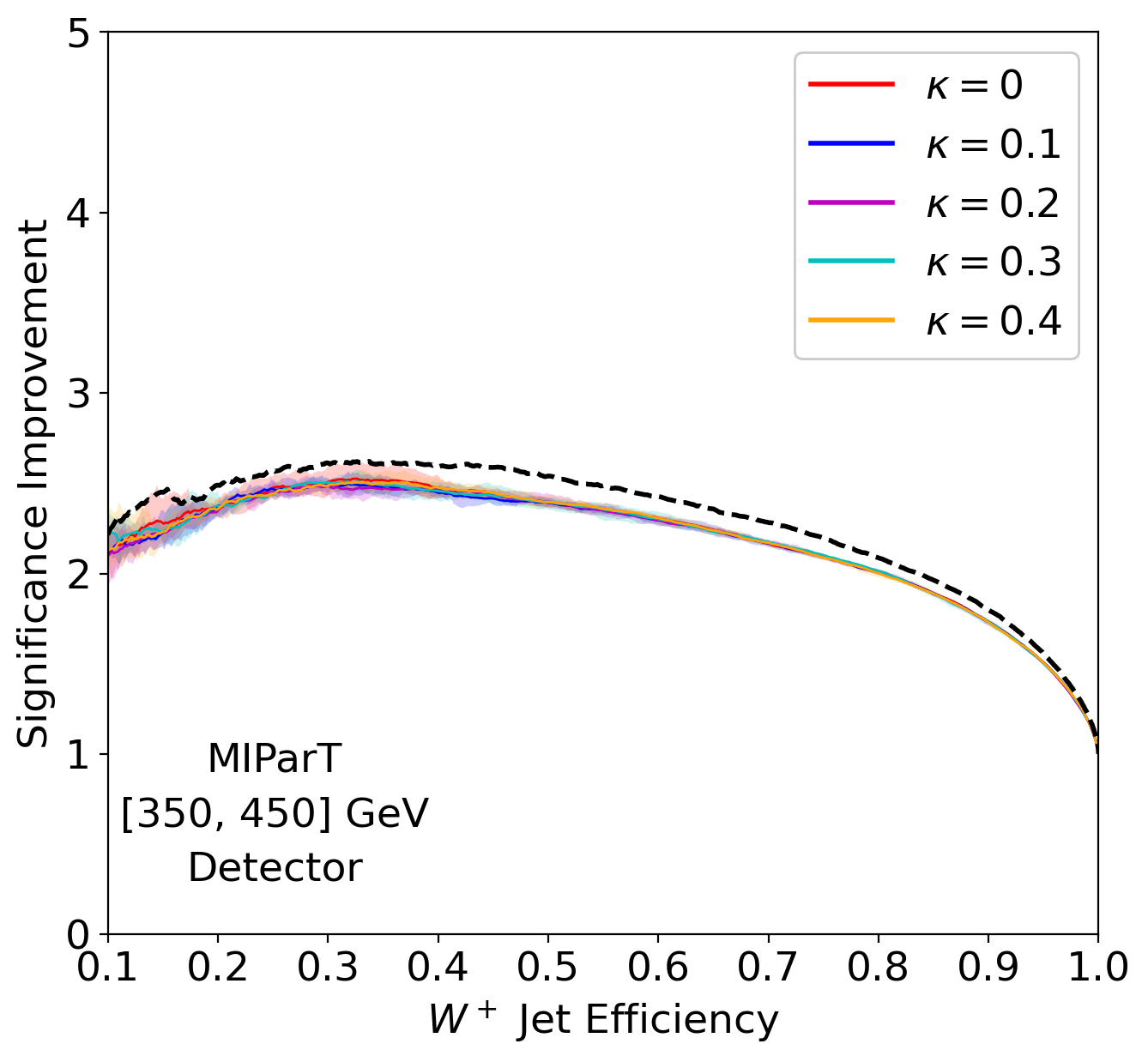}
    \label{fig:f13}
  \end{subfigure}

    \vspace{-4mm}
  \caption{\small{Same comparison as Figure~\ref{fig:WZ_W_small_dataset_main} for PELICAN (left) and MIParT (right), trained on 400k jets. Each black dashed line traces the upper edge of the best-performing band in the corresponding full-sample panel of Figure~\ref{fig:large_size_app}. }
  \label{fig:small_size_app}}
\end{figure}

As a side note, it is also interesting to examine the effect of dataset size on the older CNN architecture. Figure~\ref{CNN_kappa_dep_datasize} extends the CNN study of Ref.~\cite{Fraser:2018ieu} by comparing \(u/d\) SIC curves after training on 400,000 jets (solid) and 2 million jets (dashed). We find that the choice of per-cell jet charge exponent \(\kappa\), shown by the line color, strongly affects CNN performance. In contrast, increasing the training sample at fixed \(\kappa\) yields little improvement. This suggests that the CNN already extracts nearly all the information it can from a given image representation. Additional training data therefore yield little improvement, and performance remains strongly tied to the input parameterization. This behavior differs from that of the transformer and equivariant architectures, which benefit substantially from additional training data and become largely insensitive to input parameterization at the largest sample size.

Finally, we turn to \(W^+/W^-\) and \(W^+/Z\) jet classification with PELICAN and MIParT. Figures~\ref{fig:large_size_app} and~\ref{fig:small_size_app} repeat the input comparisons of Figures~\ref{fig:WZ_W_full_dataset_main} and~\ref{fig:WZ_W_small_dataset_main} for the larger and smaller training samples, respectively. Each figure shows \(W^+/W^-\) (upper rows) and \(W^+/Z\) (lower rows) results for PELICAN (left) and MIParT (right), with MC truth above DELPHES in each pair. Performance is broadly similar across inputs, with only a weak residual dependence on \(\kappa\) which is much smaller than for older networks. The main differences arise when constituent charge is replaced by PID, which can improve or degrade discrimination depending on the encoding. Like LorentzNet and ParT, we also see that both PELICAN and MIParT achieve better discrimination with larger training samples.

\vspace{-6mm}
\section{Sample $p_T$ dependence}
\label{app:pT_dep}               
\setlength{\textfloatsep}{7pt}

  \begin{figure}
  \centering

  \includegraphics[width=0.39\textwidth]{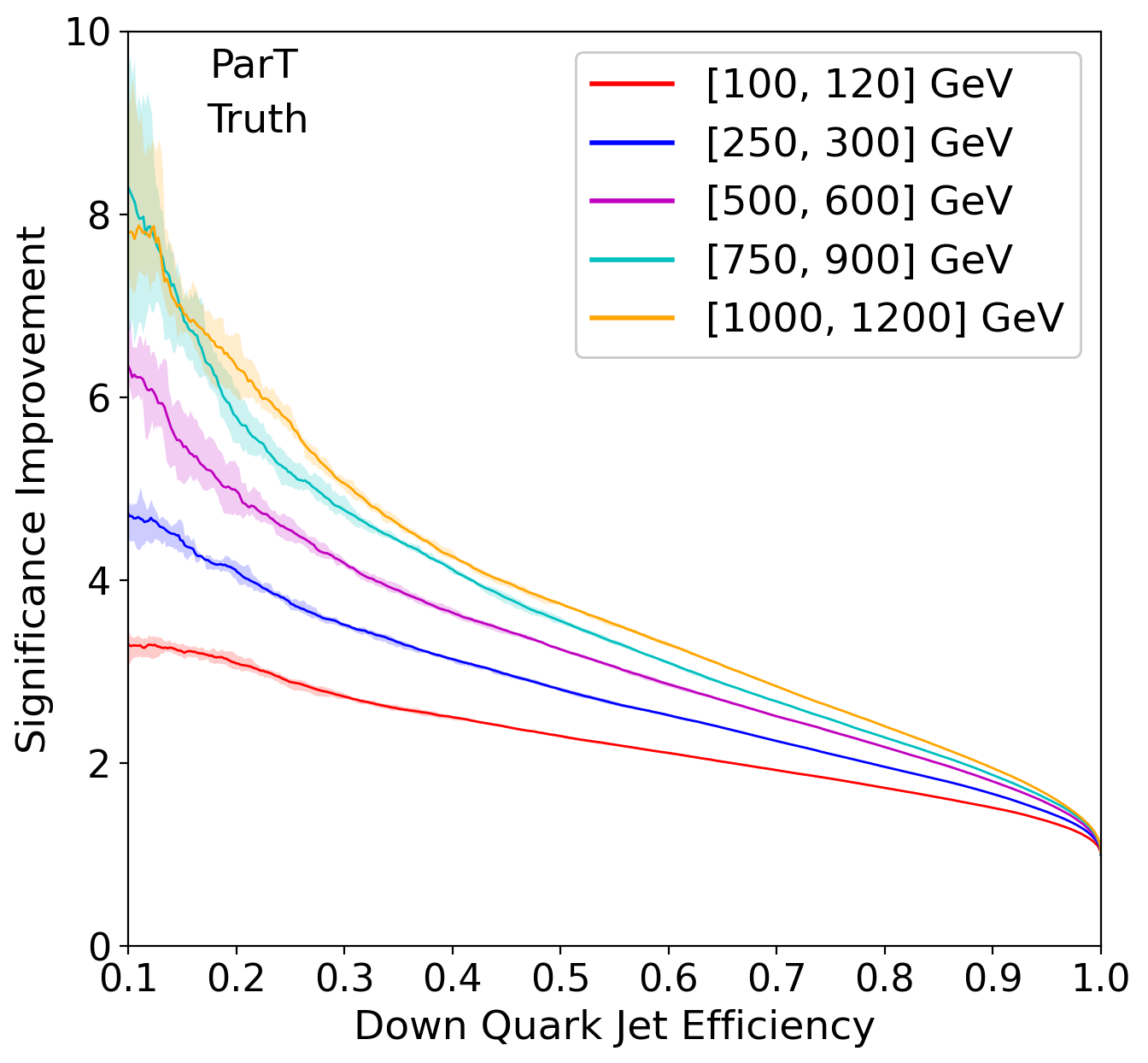}
  \hspace{4mm}
  \includegraphics[width=0.39\textwidth]{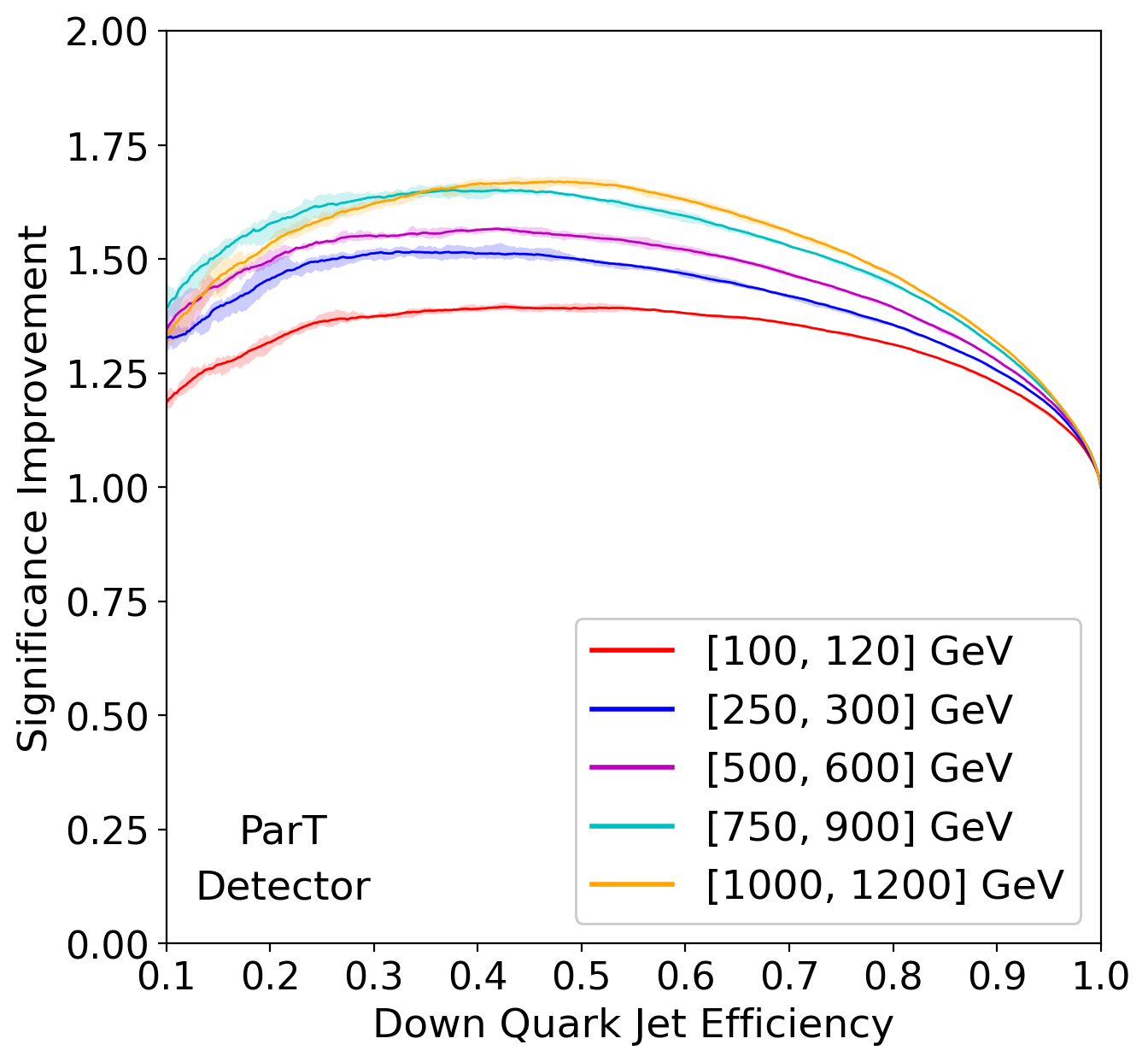}

    \includegraphics[width=0.39\textwidth]{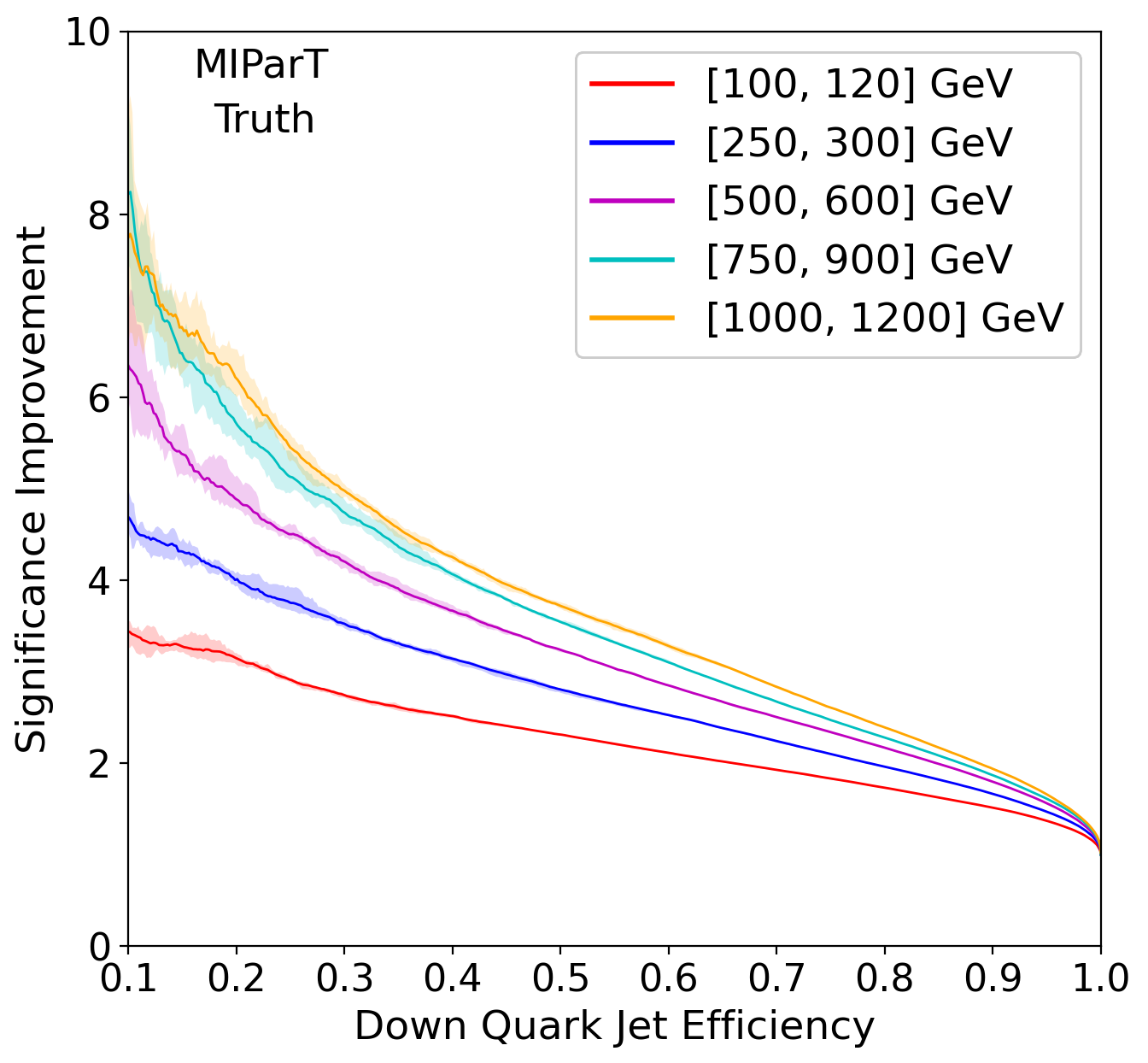}
    \hspace{4mm}
  \includegraphics[width=0.39\textwidth]{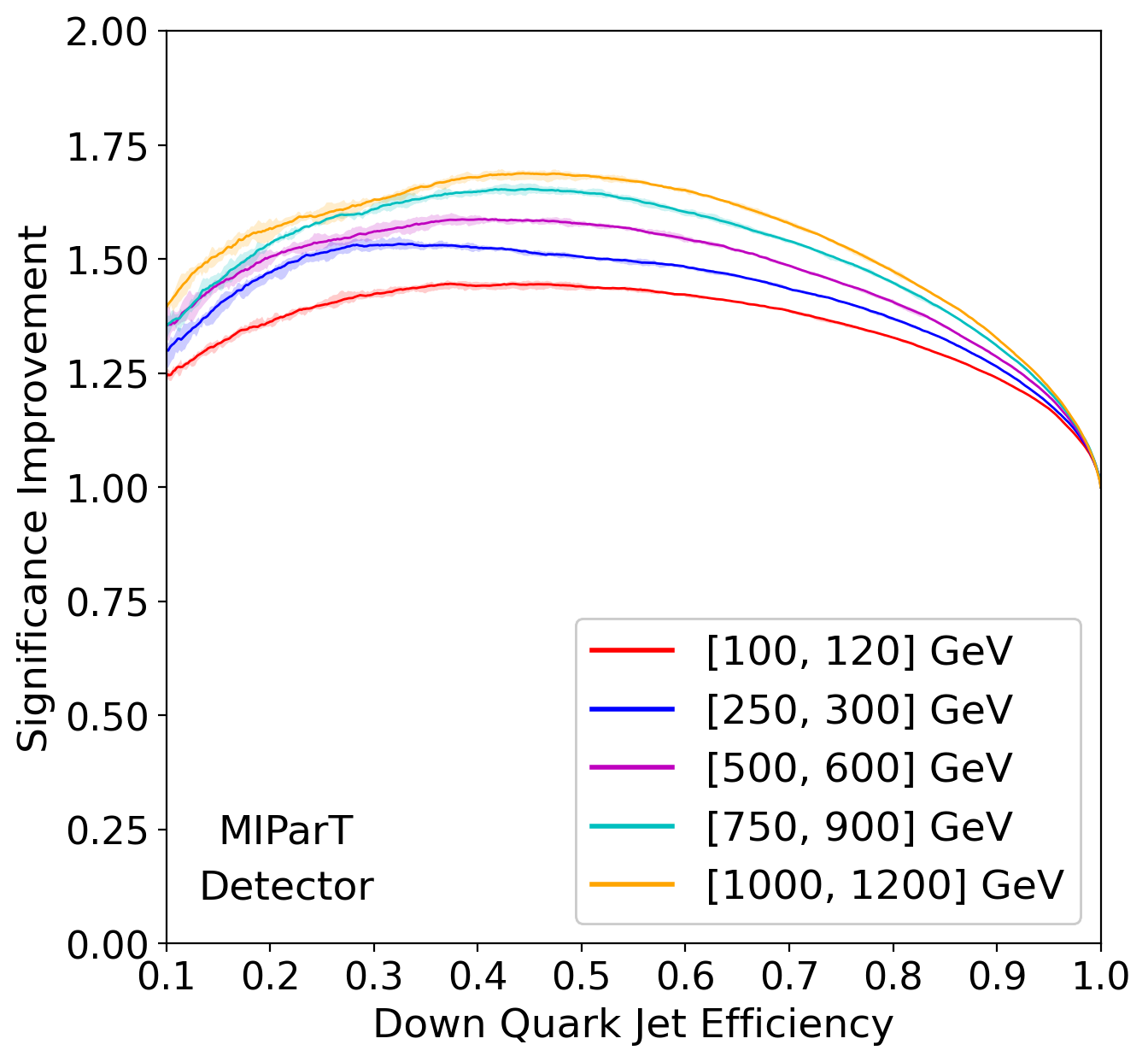}

    \includegraphics[width=0.39\textwidth]{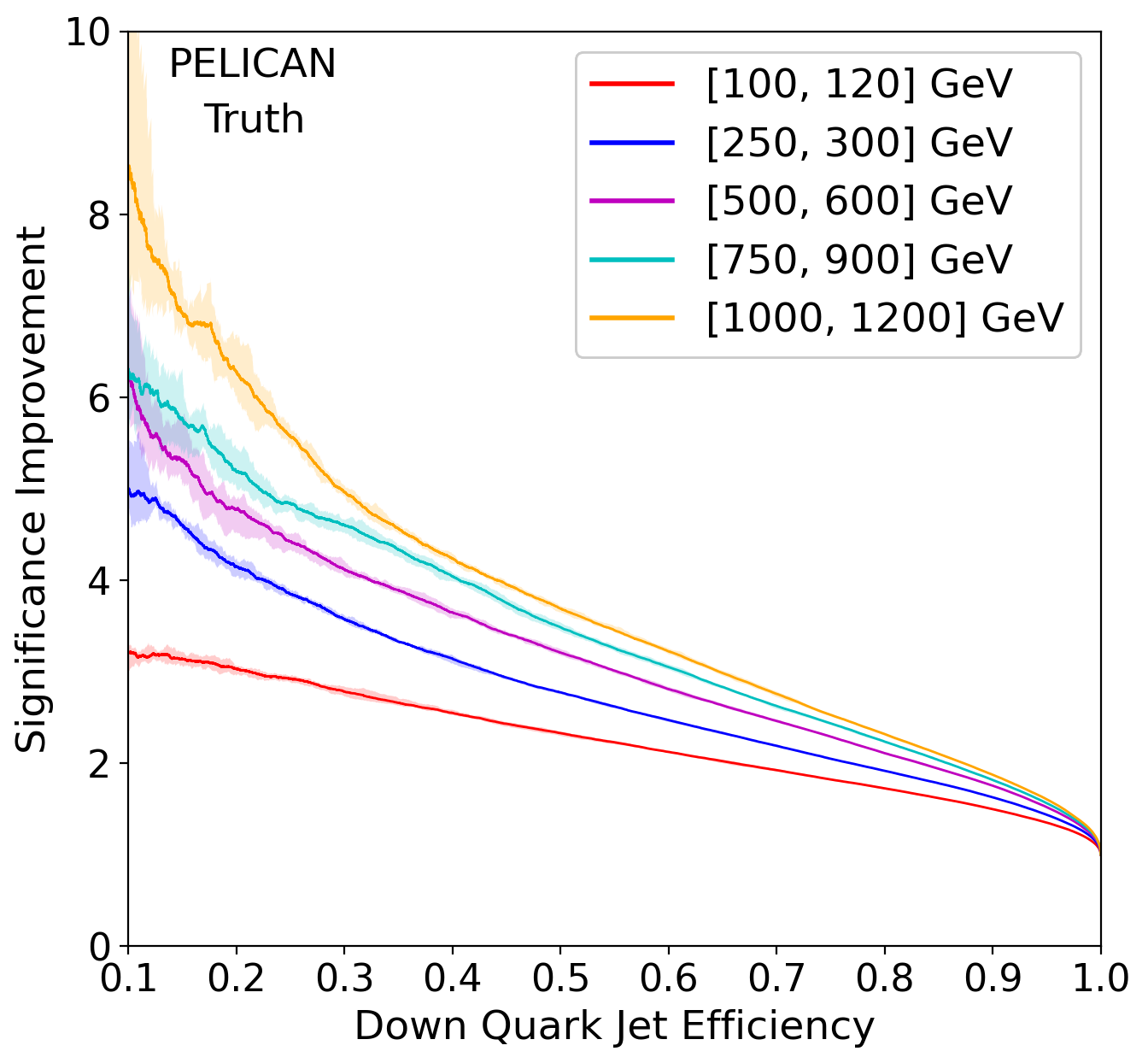}
    \hspace{4mm}
  \includegraphics[width=0.39\textwidth]{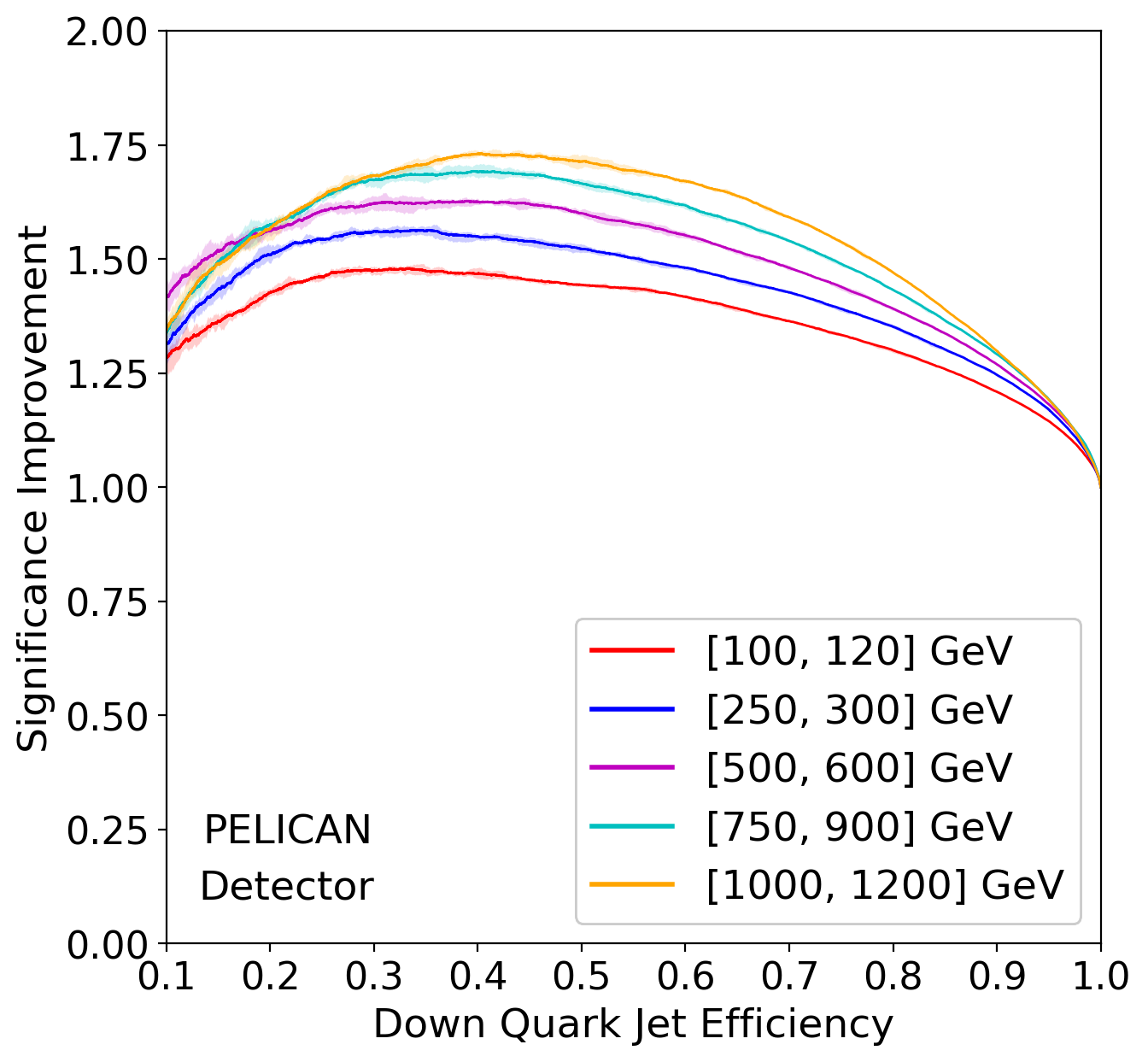}

  \caption{\small{SIC curves for \(u/d\) classification across jet \(p_T\) ranges, extending the LorentzNet comparison in Figure~\ref{fig:top_energy} to ParT, MIParT, and PELICAN. Inputs include kinematics, constituent charges $q_i$, and jet charge $\mathcal{Q}_\kappa(\kappa = 0.3)$ for both MC truth (left) and DELPHES (right), with PID also added for MC truth.}}
  
  \label{fig:top_energy_other}
\end{figure}

This appendix extends our study of the jet \(p_T\) dependence of \(u\)-versus-\(d\) classification to ParT, MIParT, and PELICAN. Figure~\ref{fig:top_energy_other} shows the SIC curves for ParT (top), MIParT (middle), and PELICAN (bottom), with MC truth on the left and DELPHES simulation on the right. Each color corresponds to a different jet \(p_T\) bin. Like LorentzNet (Figure~\ref{fig:top_energy}), all three networks discriminate more effectively at higher jet \(p_T\). This trend persists after detector simulation, although performance remains below the MC truth result in each case.

\clearpage
\newpage

\bibliographystyle{JHEP}
\bibliography{bib}

\end{document}